\documentclass[12pt]{article}
\usepackage{amsfonts}
\usepackage{amsmath}
\usepackage{amssymb}
\usepackage{graphicx}
\usepackage{color}
\usepackage{array}
\usepackage{booktabs}
\usepackage[utf8]{inputenc}
\usepackage{subcaption}
\usepackage{amsthm}
\usepackage{mathtools}
\usepackage{float}
\usepackage[margin=3cm]{geometry}
\usepackage{hyperref}
\newcommand{\iu}{\mathrm{i}}
\newcommand{\dd}{\mathrm{d}}
\newcommand{\id}{I}
\newcommand{\mh}{\widehat m}
\newcommand{\muh}{\widehat\mu}
\newcommand{\nt}{N_t}
\newcommand{\nzero}{n_{\mathrm z}}
\DeclareMathOperator{\diag}{diag}
\DeclareMathOperator{\sn}{sn}

\graphicspath{{figures/}}
\hypersetup{hidelinks,pdfauthor={Chen-Te Ma},pdftitle={Single-Flavor Non-Hermitian Lattice Fermions at Real Chemical Potential}}
\begin{document}
\hypersetup{pageanchor=false}
\begin{titlepage}
\begin{center}

\textbf{\LARGE
Single-Flavor Non-Hermitian Lattice Fermions at Real Chemical Potential
\vskip.3cm
}
\vskip .5in
{\large
Chen-Te Ma$^{a}$ \footnote{e-mail address: yefgst@gmail.com} 
and Hui Zhang$^{b,c}$ \footnote{e-mail address: Mr.zhanghui@m.scnu.edu.cn}
\\
\vskip 1mm
}
{\sl
$^a$
Hetao Institute of  Mathematics and Interdisciplinary Sciences, Shenzhen,\\ 
Guangdong 518017, China.
\\
$^b$
State Key Laboratory of Nuclear Physics and Technology,\\ 
Institute of Quantum Matter, South China Normal University, Guangzhou 510006, Guangdong, China.
\\
$^c$
Guangdong Basic Research Center of Excellence for Structure and Fundamental Interactions of Matter, 
Guangdong Provincial Key Laboratory of Nuclear Science, Guangzhou 510006, Guangdong, China. 
}
\\
\vskip 1mm
\vspace{40pt}
\end{center}
\begin{abstract}
\noindent
One-sided lattice derivatives generally give non-Hermitian fermion matrices.
On a uniform time circle with an even number of sites, either hopping direction gives one flavor a positive determinant at every real chemical potential.
At zero chemical potential, redistributing positive masses permits negative weight precisely when their sum exceeds two in lattice units.
On a two-by-four grid with equal hopping and zero chemical potential, any positive total permits either sign with all masses positive.
Local responses on invertible chains determine masses and link strengths.
We identify fine grids with nonnegative weight, test correlations, and benchmark four algorithms.
\end{abstract}

\end{titlepage}
\hypersetup{pageanchor=true}
\setcounter{tocdepth}{3}
{\hypersetup{linkcolor=black}\linespread{1.00}\small\tableofcontents}
\newpage

\section{Introduction}\label{sec:intro}
\noindent
Can a single fermion species give a positive statistical weight when each site on a time grid reads from just one neighbor?
Fermions include electrons and quarks, and one independent species of the field is called a \emph{flavor}.
A hop connects neighboring sites, and its strength tells us how much of the field at one site enters the equation at the other.
For a given arrangement of masses and hopping strengths, integrating over one flavor gives a single number, its fermion determinant~\cite{Aarts:2015tyj}.
\\

\noindent
The sign of this number matters when sampling configurations, the possible arrangements of fields on the grid.
If all weights are nonnegative and their sum is positive, dividing each weight by that sum gives the probability of drawing its configuration.
A chemical potential changes the relative weights of states carrying different amounts of conserved charge.
For a uniform time circle with an even number of sites, the determinant of one flavor is strictly positive at every real chemical potential for either hopping direction.
\\

\noindent
The Dirac matrix describes what happens to a field pattern on the grid.
At each site, the mass multiplies the field there, while a derivative compares that field with a neighboring value.
Reading just the next site gives a forward difference, and reading just the previous site gives a backward difference.
Either choice generally gives a non-Hermitian matrix, meaning that taking the transpose and complex conjugating its entries changes the matrix.
A field pattern that the matrix simply multiplies by a number is an eigenvector, and that number is its eigenvalue.
Multiplying all eigenvalues, including repetitions, gives the determinant, so even complex eigenvalues can produce a positive weight.
\\

\noindent
On a uniform time circle, the relevant patterns are waves.
At finite temperature, the Euclidean time coordinate forms a circle, and a fermion wave returns with a minus sign after one circuit.
This boundary condition, called antiperiodicity, selects the waves that fit around the circle.
With an even number of sites, every allowed wave has a distinct partner with opposite momentum within the same spin component of the same flavor.
Their eigenvalues have the form $x+\iu y$ and $x-\iu y$, where $x$ and $y$ are real, $y\ne0$, and $\iu^2=-1$.
Each pair therefore contributes $x^2+y^2>0$.
\\

\noindent
When the mass differs between sites, a wave can scatter into another wave, and the same calculation no longer determines the sign.
On two time sites at zero chemical potential, masses $(2,2)$ in lattice units give weight $20$.
Moving $3/2$ units from the first site to the second leaves their sum unchanged and gives weight $-31/16$.
How much total mass must be available before any redistribution can produce a negative weight?
Sec.~\ref{sec:fixedtotal} answers this question for every even time chain, and Sec.~\ref{sec:masswaves} shows how the answer changes when a spatial direction is added.
\\

\noindent
The path integral sums over possible field histories~\cite{Feynman:1948ur}, and a Green function describes the response or correlation between specified insertions~\cite{Schwinger:1951ex}.
Continuing time to imaginary values is called Wick rotation~\cite{Wick:1954eu}. It leads to a Euclidean formulation in which time can be discretized like space~\cite{Schwinger:1958qau}.
Recovering a real-time theory imposes additional conditions on its correlations. One of them is reflection positivity, the condition that gives positive or zero norms to the reconstructed states~\cite{Osterwalder:1974tc}.
The order of this continuation and the limit of vanishing lattice spacing can also matter~\cite{Kosyakov:2026nrs}.
Here, we work on finite Euclidean grids with prescribed masses and hopping amplitudes, so the fermion fields enter quadratically and their integral can be done exactly.
\\

\noindent
Both the Hamiltonian formulation of lattice gauge theory~\cite{Kogut:1974ag} and its Euclidean formulation for quantum chromodynamics, the theory of quarks and gluons~\cite{Gattringer:2010zz}, require a choice of lattice derivative.
On an infinite uniform lattice, for example, a centered derivative gives a plane wave the factor $\iu\sin q/a$, where $a>0$ is the spacing and $q$ is the dimensionless momentum.
This factor vanishes at both $q=0$ and $q=\pi$, allowing waves near different momenta to behave as additional light species, a phenomenon called doubling~\cite{Nielsen:1980rz,Nielsen:1981xu,Karsten:1981gd}.
Here, one flavor means one independent fermion field and one determinant.
The two spin components in our examples specify two entries of the field at each site, much as the components of a vector specify one vector.
Sec.~\ref{sec:spinor} gives the determinant for any allowed spin dimension and shows which momenta can support a zero mode when the mass vanishes.
\\

\noindent
One approach to lattice fermions uses the Ginsparg--Wilson relation~\cite{Ginsparg:1981bj} to retain a lattice form of chiral symmetry, allowing the left- and right-handed components of a massless field to transform differently~\cite{Luscher:1998pqa}.
The massless overlap operator realizes this relation~\cite{Neuberger:1998wv}, with couplings that decay exponentially with distance for sufficiently smooth gauge fields~\cite{Hernandez:1998et}.
One-sided derivatives offer another construction, and earlier work considered averaging over the direction of the derivative~\cite{Stamatescu:1993ga,Stamatescu:1994yj}.
A fixed direction can affect the continuum behavior of correlation functions in lattice electrodynamics~\cite{Sadooghi:1996ip}, and the free propagator, the inverse Dirac matrix, has been used to study the role of Hermiticity~\cite{Guo:2021sjp,Ma:2024zbl}.
We keep the direction fixed in each determinant and derive the result for both choices.
\\

\noindent
Non-Hermitian systems can have real spectra under suitable symmetries~\cite{Bender:2007nj}, and their complex spectra can depend strongly on boundary conditions~\cite{Ashida:2020dkc,Okuma:2022bnb}.
For the determinant, even complex eigenvalues can give a positive product, as the time-circle argument illustrates.
A chemical potential sets the relative weight of states with different conserved charge. It enters the lattice matrix through the factors on time links~\cite{Hasenfratz:1983ba}.
One-sided differences have been simulated for two interacting flavors~\cite{Guo:2024jqt}, and two equal-mass flavors at opposite real chemical potentials can have a nonnegative combined weight~\cite{Ma:2026cke}.
The partners in our positive determinant are waves of one flavor at the same chemical potential, so a second fermion species is unnecessary.
Tracking a fermion phase also matters more generally, for example in the three-dimensional parity anomaly and in topological phases of fermions~\cite{Ma:2018efs,Witten:2015aba}.
\\

\noindent
On our time circle, the same determinant can be found by listing the allowed waves or by counting paths that wind once around the circle.
The distinction between momentum along a compact direction and winding around it is also familiar from string and brane theories~\cite{Giveon:1994fu,Ma:2025zaz}.
Multiplying contributions from allowed waves gives the fermion partition function on our uniform chain, an example of a mode calculation also used for partition functions on compact boundaries~\cite{Ma:2023krt}.
A two-point function asks how a disturbance at one site is felt at another, a question also studied in interacting fermion models~\cite{Ma:2026dcd}.
Here, each complete circuit encounters every temporal link once, so fixing the product of the link weights fixes the determinant at given site masses.
The response to a disturbance samples the part of the circle between its starting and ending points.
By observing how this response changes across one link for each of the two spins, we can recover the mass at that site and the strength of that link, as Sec.~\ref{sec:pointsource} shows.
\\

\noindent
Paths become particularly helpful when the mass varies, and waves no longer propagate independently.
On a one-way ring, the determinant expansion contains an on-site product and a contribution that goes all the way around~\cite{Feinberg:1997mi}.
Closed paths with different winding numbers also organize finite-density lattice determinants~\cite{Danzer:2008xs}, and finite-temperature models illustrate how an integrated temporal field enters a fermion determinant~\cite{Dunne:1996yb}.
To change the mass at selected sites, we use smaller determinants obtained by deleting those sites, a construction also familiar from performing parts of a lattice fermion integral~\cite{Chandrasekharan:2009wc}.
On the time chain, following the closed paths gives the dependence on the total mass and its distribution.
On a grid with space as well as time, deleting a site reveals how the sign responds to a mass placed at that site.
\\

\noindent
If a coarse grid gives negative weight, does the sign persist when a finer grid describes the same physical system?
The importance of specifying the scale is familiar from short-distance electrodynamics~\cite{Gell-Mann:1954yli} and from gauge theories whose coupling weakens at high energy~\cite{Gross:1973id,Politzer:1973fx}.
The way the continuum limit is taken also enters rigorous results on scalar fields above four dimensions~\cite{Aizenman:1981du} and bounds on the four-dimensional coupling~\cite{Luscher:1987ay}.
Here, refinement means reducing the spacings while holding the physical lengths and the prescribed mass and source profiles fixed.
We distinguish this operation from repeating the same time slices at their original spacing, which lengthens the time circle.
\\

\noindent
For the numerical test, we replace the fermion integral by an ordinary integral with the same positive weight.
The integration variable is an auxiliary complex field called a pseudofermion, and hybrid Monte Carlo samples this field using trial trajectories and an acceptance test~\cite{Duane:1987de}.
The field's fluctuations at one site and their correlations with a neighbor can both be predicted exactly.
Generating a trajectory requires the inverse square root of a positive matrix, as in rational hybrid Monte Carlo~\cite{Clark:2006wq}.
One numerical approach builds a small matrix for the chosen input. At the same time, another approximates the inverse square root by a ratio of polynomials~\cite{vandenEshof:2002ms,Chiu:2002eh}.
We also apply each approach to the smaller matrix obtained by eliminating the odd sites, called the Schur complement~\cite{DeGrand:1988vx}.
Sec.~\ref{sec:measure} compares the measured fluctuations with the predictions, and Sec.~\ref{sec:timing} compares the time needed to obtain each specified output on longer chains.

\subsection{Summary of Results}\label{sec:summary}
\noindent
As the mass or the chemical potential varies continuously, a real determinant can change sign only by passing through zero.
A zero of the determinant means that the matrix sends some nonzero field pattern to zero.
Such a pattern is called a zero mode.
We locate these zero modes on finite grids and determine when changing the mass or chemical potential can reverse the weight of one flavor.
\begin{itemize}
\item
\noindent
On a uniform time chain with an even number of sites, the one-flavor determinant is strictly positive at every finite real mass and chemical potential for either hopping direction.
On an odd chain, one wave is its own partner and its contribution fixes the sign.
When the mass varies on an even chain, each spin determinant is the sum of two products.
One uses a local factor at every site, and the other uses every hopping link once to complete a circuit.
Adding the two contributions for each spin and multiplying the spin factors gives the sign test in Eq.~\eqref{eq:profilecriterion}.
For nonnegative masses at zero chemical potential, some allocation gives negative weight if and only if their sum in lattice units exceeds $2$.
For fixed real masses, four exact magnitudes at distinct chemical potentials determine the signed weight by Sec.~\ref{sec:windrecover}.
An invertible chain also admits a local test in either hopping direction.
Eq.~\eqref{eq:localprofileinverse} uses the two spin responses across one link to determine its strength and the mass at its starting site, even when neighboring sites have different masses.
\item
\noindent
With a spatial direction, propagation in space and time can cancel for a particular wave, giving zero weight even on a uniform grid with an even number of time sites.
A grid with two time sites and four spatial sites shows what changes when mass is added to such a wave.
At zero chemical potential and equal hopping strengths, every positive total mass admits distributions of both signs, even when all eight sites carry positive mass.
Eq.~\eqref{eq:eightimbalance} gives the mass division at which the sign changes when the mass is shared between two neighboring time sites.
On a $12\times12$ grid with two zero modes, a smooth modulation of the mass can reverse the sign even while the mass is positive at every site.
\item
\noindent
In two dimensions, bounded physical mass and temporal source profiles that vary only in time give nonnegative weight on sufficiently fine grids at fixed physical volume and fixed positive relative hopping strength.
For the smooth positive mass of Eq.~\eqref{eq:coarseprofile}, forward time hopping gives negative, positive, and negative weights on the $2\times2$, $4\times4$, and $6\times6$ grids.
With backward time hopping, only the $6\times6$ grid in this sequence has a negative weight.
For this profile, every even square grid from $8\times8$ onward has nonnegative weight for all four choices of directions.
\item
\noindent
On the simulated uniform chains, the fluctuations at one site and their correlation with the next site can be predicted exactly for each spin.
Across Figs.~\ref{fig:ck}--\ref{fig:gsz}, the largest absolute differences between the reported means and those predictions are $0.00184$ on the central processing unit (CPU) and $0.00264$ on the graphics processing unit (GPU).
The exact on-site and neighboring-site correlations per spin determine the determinant on a uniform even chain and recover the mass and chemical potential once the hopping direction is specified.
On two sites, both neighboring-site correlations vanish, and the two on-site variances alone determine the answer in Eq.~\eqref{eq:twositeradii}.
\item
\noindent
For the full vector on all time sites, Zolotarev is fastest on the CPU at all four tested sizes.
Writing $\nt$ for the number of time sites, we find that full Krylov is fastest on the GPU through $\nt=8192$ and full Zolotarev is fastest at $\nt=16384$.
For the reduced vector on even sites, Schur--Krylov is fastest on both processors at every tested size.
At $\nt=16384$, the ratios of the fastest CPU time to the fastest GPU time are $1.480$ for the full vector and $5.463$ for the reduced vector in Tabs.~\ref{tab:full} and \ref{tab:schur}.
\end{itemize}

\noindent
Sec.~\ref{sec:chain} derives positivity for a uniform time circle, and Sec.~\ref{sec:mu} determines when varying the mass or chemical potential changes its weight.
In Sec.~\ref{sec:dimensions}, the eight-site example connects three steps in the argument.
We identify the wave that gives zero weight, compute its response to an applied source, and track the sign as mass moves between sites.
Sec.~\ref{sec:return} follows the field around time to locate the chemical potentials at which the determinant changes sign.
Sec.~\ref{sec:spaceuniform} tests which signs survive when successively finer grids describe the same physical system.
Sec.~\ref{sec:measure} compares two measured correlations with their exact values, and Secs.~\ref{sec:methods} and \ref{sec:timing} define and time the corresponding matrix operations on long chains.
Sec.~\ref{sec:discussion} collects the conditions under which a single flavor gives positive weight. 
Appendix~\ref{app:uniform} derives the gap on a uniform time chain, bounds the spatial hopping that preserves positive weight, and identifies two-dimensional grids with a massless zero mode.
Appendix~\ref{app:mass} shows how a nonuniform mass couples zero modes to other waves and why a mass that is positive at every site can give a negative determinant.
Appendix~\ref{app:propagation} compares repeating the same time slices at fixed spacing with sampling a fixed physical mass profile on finer grids.
It also shows how exact magnitudes determine the signed weight, first on one time chain and then on coupled chains.
Appendix~\ref{app:numerics} gives the polynomial error bound for the Krylov method, constructs the coefficients for the rational approximation, and compares the full and reduced outputs wave by wave.

\section{One Dimension}\label{sec:chain}
\noindent
Imagine following a field through equally spaced instants and joining the last instant to the first.
The result is a time circle with $\nt\geq1$ sites, spacing $a>0$, and circumference $L=a\nt$.
Site $j$ lies at $t_j=aj$ for $j=0,\ldots,\nt-1$.
In units where the reduced Planck constant, the speed of light, and the Boltzmann constant equal one, this circle describes a system at temperature $1/L$.
A fermion field acquires a minus sign when it crosses the link that closes the circle.
\\

\noindent
At each site, the field has two entries labeled by a spin index $s=1,2$, and the same real mass $m$ multiplies both.
In one Euclidean dimension, the time spin matrix squares to one, so either $+1$ or $-1$ alone is a possible representation.
We retain one component with each sign so that the same field can also describe chains coupled in space, using the spin matrices of Eq.~\eqref{eq:weakgamma}.
One flavor therefore contributes one determinant containing both components.
To isolate the effect of the boundary, we first set the chemical potential to zero and calculate the weight using either neighbor to take the derivative.

\subsection{Time Shift and Fourier Modes}\label{sec:shift}
\noindent
Write the spin matrix as $\gamma=\diag(1,-1)$ and its two entries as $g_1=1$, $g_2=-1$.
The forward shift $T$ reads the value at $j+1$ when forming its output at $j$, with a minus sign on the link crossing the end of the lattice.
In components, for any site vector $v$,
\begin{equation}
(Tv)_j=
\begin{cases}
v_{j+1},&0\leq j<\nt-1,\\
-v_0,&j=\nt-1 .
\end{cases}
\qquad T^{\nt}=-\id .
\label{eq:shift}
\end{equation}
The identity matrix $\id$ acts on the space indicated by the surrounding matrix.
Every row and column of the signed shift has one nonzero entry of modulus one, so shifting preserves the Euclidean length of a vector.
The inverse shift $T^{-1}=T^\dagger$ moves one step back, with $(T^{-1}v)_0=-v_{\nt-1}$ and $(T^{-1}v)_j=v_{j-1}$ for $1\leq j<\nt$.
The two differences approximate the change along increasing time using opposite neighbors,
\begin{equation}
\partial_+=\frac{T-\id}{a},\qquad
\partial_-=\frac{\id-T^{-1}}{a}=-\partial_+^\dagger .
\label{eq:backzero}
\end{equation}
For a smooth component $f(t)$, the Taylor expansions at $t+a$ and $t-a$ give the signs and the leading error of the two differences,
\begin{align}
\frac{f(t+a)-f(t)}{a}&=f'(t)+\frac a2 f''(t)+O(a^2),\nonumber\\
\frac{f(t)-f(t-a)}{a}&=f'(t)-\frac a2 f''(t)+O(a^2).
\label{eq:twosidederivatives}
\end{align}
Here, primes denote time derivatives and $O(a^2)$ denotes a remainder bounded by a constant times $a^2$ as $a\to0^+$ at fixed $t$.
Thus, both choices approximate the same continuum derivative, and each has an error linear in the spacing where $f''(t)\ne0$.
At the link joining the first and last sites, either direction must include the minus sign acquired by a fermion on going once around the circle.
\\

\noindent
The action collects the mass and hopping terms in one expression by summing over the spin and site indices.
For independent anticommuting variables $\psi_{j,s}$ and $\bar\psi_{j,s}$, the free Euclidean action is
\begin{equation}
S_{\mathrm F}
=a\sum_{j=0}^{\nt-1}\sum_{s=1}^{2}
\bar\psi_{j,s}\left[m\psi_{j,s}
+g_s\,\frac{(T\psi_s)_j-\psi_{j,s}}{a}\right].
\label{eq:sf}
\end{equation}
This sum discretizes $\int_0^L\dd t\,\bar\psi(t)(\gamma\partial_t+m)\psi(t)$, since the forward difference of a smooth field tends to its time derivative as $a\to 0$.
In spin block order, the dimensionful matrix is $B_0=\diag(m\id+\partial_+,m\id-\partial_+)$.
The Grassmann Gaussian integral gives $\det(aB_0)=a^{2\nt}\det B_0$ in the site normalization of Eq.~\eqref{eq:sf}.
The factor $a^{2\nt}$ contains one power of $a$ for each row and is positive, so both matrix normalizations give the same sign.
\\

\noindent
Integrating the action in Eq.~\eqref{eq:sf} produces a determinant because exchanging two fermion variables changes their sign.
Write $\mathcal N=2\nt$ and collect the site and spin into one integer $u=j+1+(s-1)\nt$, so $u=1,\ldots,\mathcal N$.
A Grassmann variable anticommutes with every other such variable and has square zero.
Its integral extracts the coefficient of the variable being integrated; the order of the measure is fixed here by $\int\dd\bar\eta\,\dd\eta\,\exp(-\bar\eta x\eta)=x$ for a single pair and scalar $x$.
In the exponential of the action with matrix $K=aB_0$, only terms containing each $\bar\psi_u$ and each $\psi_u$ once survive integration.
Pairing row $u$ with column $\sigma(u)$ therefore gives
\begin{equation}
\int\!\left(\prod_{u=1}^{\mathcal N}\dd\bar\psi_u\,\dd\psi_u\right)
\exp(-\bar\psi K\psi)
=
\sum_{\sigma\in\mathfrak S_{\mathcal N}}\operatorname{sgn}(\sigma)
\prod_{u=1}^{\mathcal N} K_{u,\sigma(u)}
=\det K .
\label{eq:grass}
\end{equation}
Here, $\mathfrak S_{\mathcal N}$ is the set of all permutations of $1,\ldots,\mathcal N$, and $\operatorname{sgn}(\sigma)$ is $+1$ or $-1$ according to whether an even or odd number of exchanges is needed to order the columns.
\\

\noindent
For a two-by-two matrix $K$, the integral keeps just two pairings of rows and columns.
The pairings give the products $K_{11}K_{22}$ and $K_{12}K_{21}$, since choosing the same column twice would square a Grassmann variable and give zero.
Exchanging the two column variables reverses the sign of the second pairing, leaving $K_{11}K_{22}-K_{12}K_{21}$.
Each product is generated in two orders by the quadratic term of the exponential series, which cancels the factor $1/2$ in that term.
Eq.~\eqref{eq:grass} counts these exchanges for any number of sites and spin components.
\\

\noindent
The eigenvalue equation $Tu=zu$ determines each component of a wave from the one preceding it.
Every interior link gives $u(j)=z^ju(0)$, and the last link requires $z^{\nt}=-1$.
With $\iu^2=-1$, the $\nt$ roots and their associated normalized waves are
\begin{equation}
q_k=\frac{(2k+1)\pi}{\nt},\qquad
u_k(j)=\frac{\exp(\iu q_k j)}{\sqrt{\nt}},\qquad
Tu_k=\exp(\iu q_k)u_k,\qquad k=0,\ldots,\nt-1 .
\label{eq:mom1}
\end{equation}
After one circuit, $\exp(\iu q_k\nt)=-1$ gives exactly the required boundary sign.
For four sites, the allowed momenta are $\pi/4$, $3\pi/4$, $5\pi/4$, and $7\pi/4$.
The first and last are opposites modulo $2\pi$, as are the middle two, so every wave in this example has a distinct partner.
The forward difference already has a generally complex eigenvalue $d_k$ at zero chemical potential.
The two massive eigenvalues follow by acting with $B_0$ on the same wave,
\begin{equation}
d_k=\frac{\exp(\iu q_k)-1}{a},\qquad
\lambda_{k,s}=m+g_s d_k,\qquad s=1,2 .
\label{eq:eig0}
\end{equation}
The eigenvalues have units of inverse length.
For the backward derivative, the same wave has eigenvalue $(1-\exp(-\iu q_k))/a=-d_k^*$.
Since $g_{3-s}=-g_s$, its massive eigenvalue is $\lambda_{k,3-s}^*$ for the same real mass.
Conjugating and relabeling the two spin components therefore leaves the product over all modes unchanged at zero chemical potential.
\\

\noindent
To compute a determinant, we need to count every eigenvalue with its multiplicity.
The phases in Eq.~\eqref{eq:mom1} are the $\nt$ distinct roots of $z^{\nt}=-1$.
For mode indices $k,l=0,\ldots,\nt-1$, the inner product of the corresponding waves is
\begin{equation}
\sum_{j=0}^{\nt-1}u_l(j)^*u_k(j)
=\frac{1}{\nt}\sum_{j=0}^{\nt-1}\exp[2\pi\iu(k-l)j/\nt]
=\delta_{kl}.
\label{eq:orthogonal}
\end{equation}
For $k=l$, every summand equals one before division by $\nt$.
For $k\ne l$, the geometric series has numerator zero and a denominator different from zero.
The $\nt$ orthonormal waves thus span the $\nt$-dimensional site space, and multiplying their eigenvalues gives the full determinant.
\\

\noindent
Eq.~\eqref{eq:twosidederivatives} shows what either difference does to a smooth field as the spacing shrinks.
For a wave on the actual grid, the calculation is exact at any spacing.
Let $\epsilon=1$ denote the forward difference and $\epsilon=-1$ the backward difference, so $\partial_\epsilon=\epsilon(T^\epsilon-\id)/a$.
Since $T^\epsilon u_k=\exp(\iu\epsilon q_k)u_k$, separating the cosine and sine gives
\begin{equation}
a\,\partial_\epsilon u_k=
\big[\epsilon(\cos q_k-1)+\iu\sin q_k\big]u_k,
\qquad k=0,\ldots,\nt-1,\qquad \epsilon\in\{-1,1\}.
\label{eq:orientedwave}
\end{equation}
Changing the neighbor reverses the real part of the derivative eigenvalue and leaves its imaginary part fixed.
Adding a real mass shifts the eigenvalue horizontally in the complex plane, so a wave with $\sin q_k\ne0$ cannot be moved to zero by changing the mass.
The waves still form an orthonormal eigenbasis, a property called normality and equivalent to the matrix commuting with its conjugate transpose.
\\

\noindent
A single fermionic level gives a physical reason for the minus sign on the closing time link.
Let its empty state have energy zero and its occupied state energy $E$, where $E$ is real and has units of inverse length.
The occupation number $n$ can be only $0$ or $1$, so on a thermal circle of circumference $L$ the sum over the two states is $\sum_{n=0}^{1}\exp(-LEn)=1+\exp(-LE)$.
Let $\rho=\exp(-aE)$ be the weight acquired by the occupied level in one time step.
The roots in Eq.~\eqref{eq:mom1} obey $\prod_{k=0}^{\nt-1}(y-\exp(\iu q_k))=y^{\nt}+1$ for every complex $y$, and substituting $y=1/\rho$ gives
\begin{equation}
\det(\id-\rho T)=\prod_{k=0}^{\nt-1}\big[1-\rho\exp(\iu q_k)\big]
=1+\rho^{\nt}=1+\exp(-LE).
\label{eq:thermallevel}
\end{equation}
The first term is the weight of the empty state, and the term $\rho^{\nt}$ is the weight of an occupied level propagated once around time.
The antiperiodic shift thus gives the positive occupied-state contribution in the ordinary thermal trace, the sum of the diagonal weights of these two states.

\subsection{Momentum Pairing and Exact Determinant}\label{sec:det0}
\noindent
The momentum with index $\nt-1-k$ is $2\pi-q_k$, so its derivative eigenvalue is $d_k^*$, where a star denotes complex conjugation.
For an even $\nt$, the partners are distinct because $2k=\nt-1$ has no integer solution.
Equivalently, a wave can coincide with its conjugate only when its one-step phase is $+1$ or $-1$.
The positive phase cannot give a minus sign in one circuit, and the negative phase does so only after an odd number of steps.
Since the mass and spin entry are real, both waves still have conjugate eigenvalues after adding the mass.
Choosing $k=0,\ldots,\nt/2-1$ as representatives yields
\begin{align}
\det B_0
&=\prod_{k=0}^{\nt/2-1}\prod_{s=1}^{2}|\lambda_{k,s}|^2 ,
\label{eq:pair0}\\
|\lambda_{k,s}|^2
&=\left(m+g_s\frac{\cos q_k-1}{a}\right)^2
+\frac{\sin^2 q_k}{a^2}>0 .
\label{eq:strict0}
\end{align}
Every representative has $0<q_k<\pi$, which makes the second term strictly positive even at $m=0$.
In physical terms, tuning a real mass changes only the real part of each eigenvalue.
The boundary condition excludes waves with a zero imaginary part so that no real mass can drive a member of a pair through the origin on the even-time circle.
\\

\noindent
The same pairing holds for entirely real field patterns.
For a fixed spin $s=1,2$ and $0\leq k<\nt/2$, let $u_k^{\rm c}(j)=\sqrt{2/\nt}\cos(q_kj)$ and $u_k^{\rm s}(j)=\sqrt{2/\nt}\sin(q_kj)$ for $j=0,\ldots,\nt-1$.
They form an orthonormal pair by Eq.~\eqref{eq:orthogonal}, and the complex wave is $u_k=(u_k^{\rm c}+\iu u_k^{\rm s})/\sqrt2$.
Write its eigenvalue as $\lambda_{k,s}=x+\iu y$ with real $x,y$ and denote this spin block of $B_0$ by $B_{0,s}$.
Taking the real and imaginary parts of $B_{0,s}u_k=(x+\iu y)u_k$ gives the two columns of the matrix on this real pair,
\begin{equation}
B_{0,s}u_k^{\rm c}=x u_k^{\rm c}-y u_k^{\rm s},\qquad
B_{0,s}u_k^{\rm s}=y u_k^{\rm c}+x u_k^{\rm s},\qquad
\det\begin{pmatrix}x&y\\-y&x\end{pmatrix}=x^2+y^2 .
\label{eq:realwavepair}
\end{equation}
The determinant of a real two-dimensional map is its signed area factor.
Here, $y=g_s\sin(q_k)/a$ is nonzero, so this map preserves orientation and scales area by a positive factor even when $x=0$.
Both real patterns are components of waves in one spin sector of the original flavor.
Multiplying the real matrix in Eq.~\eqref{eq:realwavepair} by its transpose gives $(x^2+y^2)\id$ on this plane.
Its positive square root is $\sqrt{x^2+y^2}\,\id$, so it assigns the same magnitude to both real patterns.
For the dimensionless matrix $aB_0$ used at zero chemical potential, the corresponding magnitude is $a\sqrt{x^2+y^2}$, which becomes the auxiliary-field variance of each wave in Sec.~\ref{sec:measurepar}.
\\

\noindent
A second calculation gives the magnitude and also covers odd $\nt$.
Set $z_k=\exp(\iu q_k)$, so that $\prod_{k=0}^{\nt-1}(x-z_k)=x^{\nt}+1$ for any complex $x$.
In the upper block, $a\lambda_{k,1}=-(1-am-z_k)$, while the lower block has $a\lambda_{k,2}=1+am-z_k$.
Multiplying each block separately therefore gives
\begin{align}
\det(m\id+\partial_+)&=(-1)^{\nt}a^{-\nt}\big[(1-am)^{\nt}+1\big],
\nonumber\\
\det(m\id-\partial_+)&=a^{-\nt}\big[(1+am)^{\nt}+1\big].
\label{eq:blocks0}
\end{align}
The single overall sign in the first line comes from taking one minus sign for each of the $\nt$ roots.
\\

\noindent
Multiplying the two spin blocks gives the finite-lattice answer
\begin{equation}
\boxed{\displaystyle
\det B_0=\frac{(-1)^{\nt}}{a^{2\nt}}
\big[(1-am)^{\nt}+1\big]\big[(1+am)^{\nt}+1\big].}
\label{eq:ex0}
\end{equation}
For even $\nt$, both brackets are at least one for every real mass.
For odd $\nt$, $q_{(\nt-1)/2}=\pi$ is unpaired, and its two eigenvalues multiply to $m^2-4/a^2$.
All remaining factors come from distinct conjugate pairs and are strictly positive.
Thus, the determinant on an odd chain is negative for $|am|<2$, zero for $|am|=2$, and positive for $|am|>2$.
For the backward difference, Eq.~\eqref{eq:backzero} interchanges which spin has which eigenvalue at the unpaired momentum, and the same sign rule follows.
\\

\noindent
Four time sites illustrate why conjugate pairing protects the massless determinant.
In lattice units and at $\mu=0$, one representative from each pair has $q=\pi/4$ or $3\pi/4$, and the squared modulus is $|\exp(\iu q)-1|^2=2-2\cos q$.
The two values are $2-\sqrt2$ and $2+\sqrt2$, whose product is $2$ in each spin sector, so the determinant of the entire four-site matrix $aB_0$ is $4$.
For three sites, the paired waves have $q=\pi/3,5\pi/3$ and unit modulus, while the unpaired wave has $q=\pi$ and spin eigenvalues $-2$ and $2$ in lattice units.
Its product makes $\det(aB_0)=-4$, although the action uses precisely the same difference and the same two spin components.

\section{Real Chemical Potential}\label{sec:mu}
\noindent
A chemical potential $\mu$ controls the weight assigned to states carrying a conserved charge, and on the lattice it changes the factors for motion in time.
In our convention, one forward step of length $a$ carries the factor $\exp(-a\mu)$ and one backward step carries its reciprocal.
On a uniform chain, both factors are real and positive, so the opposite waves still have complex conjugate eigenvalues.
If the mass varies, waves can mix.
We can still calculate the determinant by following closed paths on the chain.
This description also explains how a measurement between two sites can distinguish profiles that have the same total weight.
\\

\noindent
For a uniform even chain, Appendix~\ref{app:chaingap} gives the smallest eigenvalue magnitude at finite spacing and in the limit of a continuum circle of fixed length.
For fixed site masses on an even chain, the determinant is a quadratic function of the weight for one trip around the time circle.
Appendix~\ref{app:chainmagnitudes} uses this dependence to recover the sign from exact determinant magnitudes at four distinct real chemical potentials.

\subsection{Uniform Temporal Hopping}\label{sec:uniformmu}
\noindent
We introduce a chemical potential $\mu$ by multiplying the forward temporal hop by $r=\exp(-a\mu)$.
The sign in this exponent sets our convention for $\mu$ throughout the paper.
Both $m$ and $\mu$ have units of inverse length in the units used here, so $am$ and $a\mu$ are dimensionless.
The one-dimensional massive matrix $B_\mu$ follows from $B_0$ by replacing $\partial_+$ with
\begin{equation}
\partial_+(\mu)=\frac{rT-\id}{a},\qquad
\lambda_{k,s}(\mu)=m+g_s\frac{r\exp(\iu q_k)-1}{a}.
\label{eq:hopmu}
\end{equation}
For a smooth field at fixed $\mu$, we have $r=1-a\mu+O(a^2)$ and $\psi(t+a)=\psi(t)+a\partial_t\psi(t)+O(a^2)$.
Multiplication and division by $a$ give $\partial_+(\mu)\psi=\partial_t\psi-\mu\psi+O(a)$, where the remainder is of order $a$ as $a$ tends to zero through positive values.
Antiperiodicity still fixes the same $q_k$ in Eq.~\eqref{eq:mom1}, because the boundary condition is imposed on the field itself.
\\

\noindent
For the backward difference, a hop from $j$ to $j-1$ traverses the same link in the opposite direction. It therefore carries the reciprocal factor $r^{-1}=\exp(a\mu)$.
For a smooth field, $r^{-1}\psi(t-a)=\psi(t)+a[\mu\psi(t)-\partial_t\psi(t)]+O(a^2)$, so subtracting it from $\psi(t)$ gives the same continuum derivative $\partial_t-\mu$ after division by $a$.
Let $B_{\rm f}(m,\mu)=B_\mu$ denote the forward matrix and $B_{\rm b}(m,\mu)$ the backward matrix obtained from the same action by replacing its difference.
For real $\mu$, unitarity of $T$ in Eq.~\eqref{eq:shift} gives the adjoint relation used for one-sided fermions~\cite{Ma:2026cke},
\begin{equation}
\partial_-(\mu)=\frac{\id-r^{-1}T^{-1}}{a}
=-\partial_+(-\mu)^\dagger .
\label{eq:backhop}
\end{equation}
On wave $k$ and spin $s$, the backward eigenvalue is $m+g_s[1-r^{-1}\exp(-\iu q_k)]/a=\lambda_{k,3-s}(-\mu)^*$, with $k=0,\ldots,\nt-1$ and $s=1,2$.
Here, $3-s$ is the other spin of the same field.
Multiplying over both spins and all waves gives
\begin{equation}
\det B_{\rm b}(m,\mu)=\big[\det B_{\rm f}(m,-\mu)\big]^*
=\det B_{\rm f}(m,-\mu) .
\label{eq:backuniform}
\end{equation}
The last equality follows because the forward matrix has real entries.
For either orientation considered on its own, complex conjugation at fixed $\mu$ pairs $k$ with $\nt-1-k$ within the same spin.
\\

\noindent
For a finite real $\mu$, the factor $r$ is real and strictly positive.
Conjugating $\lambda_{k,s}(\mu)$ therefore gives $\lambda_{\nt-1-k,s}(\mu)$ at the same $\mu$ and the same spin.
Each pair lies entirely within one spin block of the original flavor.
For every representative on an even chain,
\begin{equation}
|\lambda_{k,s}(\mu)|^2
=\left(m+g_s\frac{r\cos q_k-1}{a}\right)^2
+\frac{r^2\sin^2 q_k}{a^2}>0 .
\label{eq:strictmu}
\end{equation}
Their product gives $\det B_\mu>0$ for one flavor without introducing a companion flavor at $-\mu$.
\\

\noindent
On a uniform chain, the waves and spin components form an orthonormal basis, so the smallest singular value, the least length of the output for a unit input, equals the smallest eigenvalue magnitude.
For spin $s=1,2$, set $c_{s,\epsilon}=am-\epsilon g_s$ and $r_\epsilon=\exp(-\epsilon a\mu)$, where $\epsilon=1$ denotes forward hopping and $\epsilon=-1$ denotes backward hopping.
In lattice units, the eigenvalue on wave $k=0,\ldots,\nt-1$ is $c_{s,\epsilon}+\epsilon g_s r_\epsilon\exp(\iu\epsilon q_k)$.
Since $g_s=\pm1$ and $|\sin q_k|\geq\sin(\pi/\nt)$ on an even chain, the imaginary part in physical units has magnitude at least $r_\epsilon\sin(\pi/\nt)/a$.
At fixed circumference $L=a\nt$ and fixed real $m,\mu$, minimizing over the allowed waves and both spins and then taking $a$ to zero through even chains gives $\sqrt{(|m|-|\mu|)^2+(\pi/L)^2}$.
Appendix~\ref{app:chaingap} derives the finite-spacing minimum and shows why the lowest antiperiodic frequency keeps the limiting gap open even at $|m|=|\mu|$.
\\

\noindent
The polynomial behind Eq.~\eqref{eq:blocks0} also incorporates the temporal hop.
Indeed, $\prod_{k=0}^{\nt-1}(x-rz_k)=r^{\nt}[(x/r)^{\nt}+1]=x^{\nt}+r^{\nt}$.
Substituting $x=1-am$ and $x=1+am$ into the two spin blocks yields
\begin{equation}
\boxed{\displaystyle
\det B_\mu=\frac{(-1)^{\nt}}{a^{2\nt}}
\big[(1-am)^{\nt}+\exp(-\mu L)\big]
\big[(1+am)^{\nt}+\exp(-\mu L)\big].}
\label{eq:exmu}
\end{equation}
The combination $r^{\nt}=\exp(-\mu L)$ is the product of hopping factors for one winding around the time circle.
Setting $\mu=0$ recovers Eq.~\eqref{eq:ex0}.
\\

\noindent
One can see why only the product of the hopping factors enters Eq.~\eqref{eq:exmu} without evaluating a determinant.
Extend $\psi_{j,s}$ by $\psi_{j+\nt,s}=-\psi_{j,s}$ for every integer $j$, and define $\chi_{j,s}=r^j\psi_{j,s}$.
The interior difference and the boundary condition then read
\begin{equation}
r\psi_{j+1,s}-\psi_{j,s}
=r^{-j}(\chi_{j+1,s}-\chi_{j,s}),\qquad
\chi_{j+\nt,s}=-\exp(-\mu L)\chi_{j,s},\quad s=1,2 .
\label{eq:twist}
\end{equation}
Rescaling $\bar\chi_{j,s}=r^{-j}\bar\psi_{j,s}$ cancels the prefactor in the action, including in its mass term.
The finite matrix transformation is an invertible diagonal change of basis.
It moves the effect of $\mu$ from each interior hop to the boundary condition for one full circuit.
\\

\noindent
The shortest even circle makes the positivity mechanism visible as a real two-by-two matrix.
For $\nt=2$, the signed shift and the determinant in either spin sector are
\begin{equation}
T=\begin{pmatrix}0&1\\-1&0\end{pmatrix},\qquad
\det\big[(am-g_s)\id+g_s rT\big]=(am-g_s)^2+r^2,\quad s=1,2 .
\label{eq:two}
\end{equation}
Indeed, $T$ has eigenvalues $+\iu$ and $-\iu$, so multiplying the two spin-$s$ eigenvalues gives exactly the sum of squares in Eq.~\eqref{eq:two}.
The positive term $r^2$ survives even if $am=g_s$.
Multiplying the two spin determinants and dividing by $a^4$ reproduces Eq.~\eqref{eq:exmu} at $\nt=2$.
\\

\noindent
For even $\nt$, both mass factors in Eq.~\eqref{eq:exmu} are raised to an even power, and each bracket also contains the strictly positive winding weight $\exp(-\mu L)$.
For odd $\nt$, the unpaired mode at $q=\pi$ now contributes $m^2-(1+r)^2/a^2$.
It fixes the forward sign on either side of $|am|=1+r$, with a zero at equality.
For the backward choice, the same argument places the threshold at $|am|=1+r^{-1}$.
The reality of $r$ matters in both proofs.
An imaginary $\mu$ generally makes the winding term complex, so the real-source positivity proof no longer applies.

\subsection{Mass and Hopping Profiles}\label{sec:profiles}
\noindent
When neighboring sites have different masses, a wave of definite momentum generally changes shape as it propagates.
The determinant can still be found in the site basis, where each row either stays at its site or moves to its neighbor.
Let $m_j$ be a prescribed real mass at site $j$, and let $h_j=\exp(-a\mu_j)>0$ multiply the link from $j$ to $j+1$, for $j=0,\ldots,\nt-1$.
The real numbers $\mu_j$ describe an external temporal source whose uniform value is the chemical potential of Sec.~\ref{sec:uniformmu}.
In this section, $M_s$ and $M[m,\mu]$ without an orientation label denote the forward matrices.
For $\nt\geq2$, the two dimensionless spin blocks of the same flavor are
\begin{equation}
\big(M_s v\big)_j=(a m_j-g_s)v_j+g_s h_j(Tv)_j,\qquad
M[m,\mu]=\diag(M_1,M_2),\qquad s=1,2 .
\label{eq:profileblock}
\end{equation}
The notation $M[m,\mu]$ includes all site and link values.
Fixing these profiles leaves the fermion action quadratic in the fields.
For constant profiles, it reduces to $aB_\mu$, the dimensionless form of Eq.~\eqref{eq:hopmu}.
\\

\noindent
Each row of $M_s$ offers just two possible columns in the determinant expansion of Eq.~\eqref{eq:grass}.
If row $j$ uses column $j+1$ modulo $\nt$, then the next row must use its own forward link because column $j+1$ is already occupied.
Continuing around the circle, we find only two possible permutations.
Either every row stays at its site, or every row takes one forward step.
The first contribution is the product of the diagonal entries.
For the second contribution, the cycle of $\nt$ columns has permutation sign $(-1)^{\nt-1}$, and antiperiodicity contributes one further minus sign on the last link.
Consequently, the determinant of one spin block is
\begin{equation}
\det M_s=\prod_{j=0}^{\nt-1}(a m_j-g_s)
+(-1)^{\nt}g_s^{\nt}\,\mathcal W,\qquad
\mathcal W=\prod_{j=0}^{\nt-1}h_j
=\exp\!\left(-a\sum_{j=0}^{\nt-1}\mu_j\right)>0 .
\label{eq:cycle}
\end{equation}
The factor $\mathcal W$ measures the weight accumulated on one complete trip around the circle.
For $\nt=1$, the closing link and the diagonal share a matrix entry, so the two possible terms already add within the scalar $am_0-g_s(1+h_0)$.
There is no separate neighbor on a one-site circle, and adding the two terms in that entry reproduces Eq.~\eqref{eq:cycle}.
The two-permutation structure is also familiar from the characteristic polynomial of a one-way hopping ring~\cite{Feinberg:1997mi}.
\\

\noindent
Define $P_-=\prod_{j=0}^{\nt-1}(1-a m_j)$ and $P_+=\prod_{j=0}^{\nt-1}(1+a m_j)$.
For spin $1$, pulling one minus sign out of each diagonal factor gives $\det M_1=(-1)^{\nt}(P_-+\mathcal W)$.
For spin $2$, the factor $g_2^{\nt}=(-1)^{\nt}$ cancels the cycle sign and gives $\det M_2=P_++\mathcal W$.
The product for the single flavor is therefore
\begin{equation}
\boxed{\displaystyle
\det M[m,\mu]=(-1)^{\nt}(P_-+\mathcal W)(P_++\mathcal W).}
\label{eq:profiledet}
\end{equation}
For constant $m$ and $\mu$, the products are $(1\pm am)^{\nt}$ and the winding weight is $\exp(-\mu L)$, which recovers $a^{2\nt}\det B_\mu$ from Eq.~\eqref{eq:exmu}.
Only the product of the link weights enters the determinant, even when no plane wave diagonalizes the mass profile.
\\

\noindent
For fixed real masses and even $\nt$, the range of real uniform chemical potentials corresponds to all $\mathcal W>0$.
Eq.~\eqref{eq:profiledet} yields the equivalence
\begin{equation}
\boxed{\displaystyle
\det M[m,\mu]>0\ \text{for every }\mathcal W>0
\quad\Longleftrightarrow\quad P_-\geq0\ \text{and}\ P_+\geq0 .}
\label{eq:profilecriterion}
\end{equation}
If both products are nonnegative, adding $\mathcal W>0$ makes both factors strictly positive.
Conversely, if either product is negative, choosing $\mathcal W$ equal to its absolute value makes the determinant zero.
Every positive $\mathcal W$ is attainable already with the uniform choice $\mu=-\ln(\mathcal W)/L$, where $\ln$ denotes the natural logarithm.
At a specified $\mathcal W>0$, the determinant is negative precisely when $\mathcal W$ lies strictly between $-P_-$ and $-P_+$.
\\

\noindent
The test in Eq.~\eqref{eq:profilecriterion} can be read directly from the masses.
Away from the thresholds $am_j=\pm1$, the sign of $P_-$ counts the parity of the number of sites with $am_j>1$, and the sign of $P_+$ counts the parity of the number with $am_j<-1$.
At a threshold, the corresponding product vanishes, and its factor in Eq.~\eqref{eq:profiledet} is exactly $\mathcal W$.
In particular, $|am_j|\leq1$ at every site guarantees strict positivity on an even chain for every real link profile.
For a two-site example beyond this region, take $(am_0,am_1)=(0,3)$ and $h_0=h_1=1$.
For these values, $P_-=-2$, $P_+=4$, and $\det M=(-2+1)(4+1)=-5$, although the uniform-mass two-site determinant in Eq.~\eqref{eq:two} is positive for every real mass.
\\

\noindent
At a zero of one spin determinant, a nonzero field pattern returns with the required minus sign after one circuit.
To find the pattern, extend its values by $v_{j+\nt}=-v_j$ for every integer $j$.
With $s=1,2$, setting row $j$ of Eq.~\eqref{eq:profileblock} to zero gives $h_jv_{j+1}=(1-g_sa m_j)v_j$ for $0\leq j<\nt$.
Starting with $v_0$ and applying this step successively gives
\begin{align}
v_j&=v_0\prod_{\ell=0}^{j-1}\frac{1-g_sa m_\ell}{h_\ell},
\qquad 0\leq j\leq\nt,\nonumber\\
v_{\nt}=-v_0&\quad\Longleftrightarrow\quad
\prod_{\ell=0}^{\nt-1}(1-g_sa m_\ell)=-\mathcal W,\qquad v_0\ne0 .
\label{eq:zerowalk}
\end{align}
The product for $j=0$ is one.
If $v_0=0$, every subsequent component vanishes because the links are positive.
For example, with $(am_0,am_1)=(0,3)$ and $(h_0,h_1)=(1,2)$, spin $1$ takes the successive values $1,1,-1$, so $(1,1)$ is a null vector on the two stored sites.
This calculation identifies the actual mode at the factor $P_-+\mathcal W=0$ in Eq.~\eqref{eq:profiledet}.
\\

\noindent
A zero can also occur without a change of sign.
For two sites with $(am_0,am_1)=(2,-2)$, both mass products are $-3$, and the determinant is $(\mathcal W-3)^2$.
At $\mathcal W=3$, both spin blocks have zero determinant, and the full weight is positive on either side.
More generally, for even $\nt$, there is only one possibility beyond Eq.~\eqref{eq:profilecriterion} in which the weight stays nonnegative at every $\mathcal W>0$.
If one mass product is negative and $P_-\ne P_+$, the two roots are distinct and at least one is positive, so some positive $\mathcal W$ lies between them and gives a negative weight.
If $P_-=P_+<0$, the weight is a perfect square with one positive double root.
At that root, the matrix is singular, and the inverse used in the sampling force is undefined.
\\

\noindent
For a varying mass and source, the backward hop from site $j$ uses the inverse of the link that starts at $j-1$, with site indices understood modulo $\nt$.
Let $D_m=\diag(am_0,\ldots,am_{\nt-1})$ and $H=\diag(h_0,\ldots,h_{\nt-1})$.
The forward block in Eq.~\eqref{eq:profileblock} is $M_{{\rm f},s}=D_m+g_s(HT-\id)$.
To select the link ending at site $j$, the backward block must instead use $T^{-1}H^{-1}$, giving
\begin{align}
M_{{\rm b},s}[m,\mu]
&=D_m+g_s(\id-T^{-1}H^{-1})
=\big(M_{{\rm f},3-s}[m,-\mu]\big)^{\mathsf T},\qquad s=1,2 ,
\nonumber\\
\det M_{\rm b}[m,\mu]
&=(-1)^{\nt}(P_-+\mathcal W^{-1})(P_++\mathcal W^{-1}) .
\label{eq:backprofile}
\end{align}
The superscript $\mathsf T$ denotes ordinary transpose, and $-\mu$ reverses every source value while leaving every mass fixed.
Transposition leaves a determinant unchanged, so exchanging the two spin labels and using Eq.~\eqref{eq:profiledet} proves the second line.
The backward zero-mode equation gives $v_{j-1}=h_{j-1}(1+g_sam_j)v_j$ for $0\leq j<\nt$, with antiperiodic extension of $v$ and periodic extension of $h$.
Following the field backward around time gives $\mathcal W\prod_{j=0}^{\nt-1}(1+g_sam_j)=-1$, so the zero occurs at the reciprocal winding factor in Eq.~\eqref{eq:backprofile}.
As $\mathcal W$ ranges over all positive numbers, its reciprocal does too, and Eq.~\eqref{eq:profilecriterion} is the same test for strict positivity at every real source in either orientation.
\\

\noindent
On a time chain, requiring each distinct mass to occur an even number of times gives a simple family with a strictly positive determinant.
Each distinct factor $1\pm am_j$ then occurs to an even power in $P_\pm$, regardless of the order of the sites.
For example, the four-site mass profile $(0,3,0,3)$ in lattice units gives $P_-=4$ and $P_+=16$, so unit links give a weight of $85$.
Rearranging these four masses leaves the weight unchanged, and Eqs.~\eqref{eq:profiledet} and \eqref{eq:backprofile} show that any positive link weights preserve their sign in both orientations.
Once spatial hopping is present, where the masses are placed can matter, as Sec.~\ref{sec:masswaves} shows explicitly.
\\

\noindent
The way link weights enter the result also appears directly in the site variables.
Define their positive geometric mean $h_*=\mathcal W^{1/\nt}$, choose $w_0=1$, and set $w_{j+1}=h_*w_j/h_j$ for $j=0,\ldots,\nt-1$.
After one circuit, $w_{\nt}=w_0$ because $h_*^{\nt}=\mathcal W$, so this rescaling respects the original antiperiodic sign.
With $D_h=\diag(w_0,\ldots,w_{\nt-1})$, the positive link amplitude in $D_h^{-1}HTD_h$ is $w_j^{-1}h_jw_{j+1}=h_*$ at every site, and the final link retains its boundary minus sign.
Since the diagonal mass matrix commutes with $D_h$, we obtain
\begin{equation}
D_h^{-1}M_{{\rm f},s}[m,\mu]D_h
=D_m+g_s(h_* T-\id),\qquad s=1,2 .
\label{eq:linksimilar}
\end{equation}
This invertible change of basis preserves every eigenvalue for a fixed mass profile, so redistributing positive link weights while holding their product fixed preserves the whole Dirac spectrum.
The rescaling generally changes vector lengths, which explains why the sampled covariance in Sec.~\ref{sec:measurepar} can distinguish such link profiles.
\\

\noindent
Reordering the masses has an equally simple consequence for the individual eigenvalues.
For a complex number $\lambda$, the characteristic polynomial of a block $M$ is $\det(\lambda\id-M)$, whose roots are its eigenvalues counted with multiplicity.
Use $\epsilon=1$ for the forward spin block $M_{\epsilon,s}=M_{{\rm f},s}$ and $\epsilon=-1$ for the backward block $M_{\epsilon,s}=M_{{\rm b},s}$, with $s=1,2$.
For the forward block, subtracting it from $\lambda\id$ gives the diagonal entries $\lambda-am_j+g_s$ and a hopping coefficient $-g_s h_j$ on each signed link.
As in Eq.~\eqref{eq:cycle}, the cyclic permutation has sign $(-1)^{\nt-1}$ and crosses the antiperiodic boundary once, so the hopping term contributes $g_s^{\nt}\mathcal W$.
For the backward block, the transpose relation in Eq.~\eqref{eq:backprofile} reverses $g_s$ and replaces $\mathcal W$ by its reciprocal.
The result for both directions is
\begin{equation}
\det(\lambda\id-M_{\epsilon,s})=
\prod_{j=0}^{\nt-1}(\lambda-am_j+\epsilon g_s)
+(\epsilon g_s)^{\nt}\mathcal W^\epsilon ,
\qquad \epsilon\in\{-1,1\}.
\label{eq:profilepoly}
\end{equation}
Each site appears once in an ordinary product, so at fixed winding weight any permutation of the masses leaves the entire polynomial unchanged.
The eigenvalues are therefore insensitive to the order of the masses. At the same time, the response between two specified sites retains that information, as Sec.~\ref{sec:pointsource} illustrates.
\\

\noindent
At a specified nonzero source, reversing a hop can change the sign for a nonuniform mass.
For $(am_0,am_1)=(0,3)$, set $\mathcal W=3$, so that $P_-=-2$ and $P_+=4$.
The forward determinant is $(-2+3)(4+3)=7$, while the backward determinant at the same source is $(-2+1/3)(4+1/3)=-65/9$.
The two orientations cross the same links in opposite directions, so their circuit weights are reciprocals.
Here, one circuit weight lies between the two roots of the determinant and the other lies outside that interval.
\\

\noindent
The same winding factors tell us how strongly the weight reacts to a change on a time link.
Take an even chain with fixed masses satisfying $P_-\geq0$ and $P_+\geq0$, and put $W_\epsilon=\mathcal W^\epsilon$ for the global orientation $\epsilon\in\{-1,1\}$.
In each of the two factors $P_\pm+W_\epsilon$, the term $P_\pm$ represents staying on all sites and $W_\epsilon$ represents one complete circuit.
Both terms are nonnegative, so dividing them by their sum defines two probabilities for this counting problem.
The probability of taking the circuit in that factor is $p_\pm=W_\epsilon/(P_\pm+W_\epsilon)$.
The factors multiply, so in this expansion the two circuit choices are independent.
\\

\noindent
Let $u=\ln W_\epsilon=-\epsilon a\sum_{j=0}^{\nt-1}\mu_j$ and denote the dimensionless determinant by $D=(P_-+W_\epsilon)(P_++W_\epsilon)$.
Differentiating one logarithmic factor with respect to $u$ gives $p_\pm$, since $\partial_u W_\epsilon=W_\epsilon$.
A second differentiation gives $\partial_u p_\pm=p_\pm(1-p_\pm)$, yielding
\begin{align}
\frac{\partial\ln D}{\partial u}
&=p_-+p_+,\qquad
\frac{\partial^2\ln D}{\partial u^2}
=p_-(1-p_-)+p_+(1-p_+),\nonumber\\
\frac{\partial\ln D}{\partial\mu_j}
&=-\epsilon a(p_-+p_+),\qquad 0\leq j<\nt .
\label{eq:windingresponse}
\end{align}
The first two quantities are the mean and variance of the number of spin factors that take a complete circuit.
The last equality follows from $\partial u/\partial\mu_j=-\epsilon a$. It shows why the response of the determinant to a change in the link source is identical at all sites.
For a massless chain at zero source, both probabilities are $1/2$, so the mean count is one, and its variance is $1/2$.
These counts refer to the terms in the determinant for the fixed lattice.

\subsubsection{Determinant Sign from Winding Weights}\label{sec:windrecover}
\noindent
Consider an even time chain whose masses are held fixed while the chemical potential is varied.
Suppose we know the determinant magnitudes and the corresponding winding weights, while the masses themselves are unknown.
At one chemical potential, a positive magnitude such as $5$ is compatible with either sign of the weight.
Across several chemical potentials, the weights are linked because both mass products stay fixed while only the weight of a complete trip around time changes.
Write $w=\mathcal W^\epsilon>0$ for that winding weight, with $\epsilon=1$ for forward and $-1$ for backward hopping.
Eqs.~\eqref{eq:profiledet} and \eqref{eq:backprofile} then give the real polynomial
\begin{equation}
D(w)=(w+P_-)(w+P_+)=w^2+s_1w+s_0,\qquad
s_1=P_-+P_+,\qquad s_0=P_-P_+ .
\label{eq:monicchain}
\end{equation}
The coefficient of $w^2$ is one because each spin can go around time once, and choosing this path for both spins uses no site masses.
A polynomial with highest coefficient one is called monic.
\\

\noindent
Four exact magnitudes at distinct positive winding weights determine the signed quadratic in Eq.~\eqref{eq:monicchain}.
Subtracting $w^4$ from $D(w)^2$ leaves a polynomial of degree at most three, uniquely determined by its values at four distinct points.
Its coefficients of $w^3$ and $w^2$ are $2s_1$ and $s_1^2+2s_0$, so the four magnitudes fix $s_1$ and $s_0$ and hence the sign at every $w>0$.
With unrestricted real masses, three magnitudes can agree for two chains whose signs differ.
When the masses are all nonnegative or all nonpositive, $s_1\geq0$ makes the quadratic strictly increasing for $w>0$, and measurements at three distinct winding weights suffice.
Appendix~\ref{app:chainmagnitudes} proves both statements and gives the two-point reconstruction when both inputs lie in a known positive range.

\subsubsection{Sign at Fixed Total Mass}\label{sec:fixedtotal}
\noindent
Can redistributing the same amount of positive mass change the sign of a single flavor?
Consider two sites at zero chemical potential, with the masses expressed in lattice units.
The uniform pair $(2,2)$ gives mass products $P_-=1$ and $P_+=9$, so the winding weight $w=1$ gives determinant $(1+1)(9+1)=20$.
The pair $(1/2,7/2)$ has the same sum, but $P_-=-5/4$ and $P_+=27/4$, giving $(1-5/4)(1+27/4)=-31/16$.
The sign changes because one of the two on-site products is now negative and larger in magnitude than the positive contribution from a circuit.
\\

\noindent
This example raises a question for any even chain of length $\nt\geq2$.
Let $x_j=am_j\geq0$ for $0\leq j<\nt$, let $S_m=\sum_{j=0}^{\nt-1}x_j$ be their dimensionless sum, and hold the winding weight $w=\mathcal W^\epsilon>0$ fixed for either orientation $\epsilon\in\{-1,1\}$.
The factor $P_++w$ is positive for every allocation of $S_m$, so the sign depends only on whether $P_-+w$ crosses zero.
For $P_-$ to be negative, an odd number $r$ of sites must have $x_j>1$, and no site can have $x_j=1$.
Call the set of these $r$ sites $H$.
For sites outside $H$, the factors $1-x_j$ are between zero and one, so they can only reduce the magnitude of a negative product.
For sites in $H$, the product of the $r$ positive numbers $x_j-1$ is largest at fixed sum when all are equal, by the arithmetic--geometric mean inequality.
It follows that
\begin{equation}
|P_-|\leq\prod_{j\in H}(x_j-1)
\leq\left(\frac{1}{r}\sum_{j\in H}x_j-1\right)^r
\leq\left(\frac{S_m}{r}-1\right)^r ,
\qquad P_-<0,\quad r=|H| .
\label{eq:massallocationbound}
\end{equation}
The bound is attained whenever $S_m>r$ by putting the entire mass equally on those $r$ sites and zero on all remaining sites.
\\

\noindent
For a particular odd $r$, the extremal allocation first has $P_-=-w$ at $S_m=r(1+w^{1/r})$.
The earliest possible zero over all allocations therefore occurs at
\begin{equation}
S_*(w,\nt)=
\min_{r\in\{1,3,\ldots,\nt-1\}} r\big(1+w^{1/r}\big),
\qquad \nt\geq2\ \text{even},\qquad w>0 .
\label{eq:massallocationthreshold}
\end{equation}
Below $S_*$, every nonnegative mass profile has positive weight.
At $S_m=S_*$, a minimizing allocation reaches zero, and all profiles have nonnegative weight.
Above $S_*$, dividing the larger total equally among those same sites makes the weight negative. In contrast, a uniform allocation at the same total still gives positive weight.
The site masses can all be made strictly positive while keeping their sum fixed.
Transferring a sufficiently small amount from the occupied sites to the empty ones preserves the negative sign by continuity.
\\

\noindent
At zero chemical potential, $w=1$, so the minimum is $2$ at $r=1$, independently of the even chain length.
Concentrating the mass on one site reaches the first zero, and concentrating slightly more makes the fermion weight negative.
For $w=27$ on four sites, the two candidates are $28$ for one site and $12$ for three sites.
For the allocation $(4,4,4,0)$, the on-site product is $(-3)^3=-27$ and precisely cancels the circuit weight $27$.
These thresholds concern redistributing mass on a fixed grid, while Sec.~\ref{sec:profilelimit} instead refines a prescribed bounded physical profile.

\subsection{Continuum Limit at Fixed Circumference}\label{sec:profilelimit}
\noindent
Refinement places more sites on the same time circle.
Keeping $L$ fixed lets us ask which details of the mass and source remain visible in the determinant as the spacing shrinks.
Let $m(t)$ and $\mu(t)$ be fixed, bounded, Riemann-integrable real functions on $0\leq t\leq L$, meaning that their fine-mesh sums converge to their integrals.
Set $m_j=m(ja)$ and $\mu_j=\mu(ja)$, with $a=L/\nt$ and $j=0,\ldots,\nt-1$.
At the same temporal source, divide the determinant by its massless value so that the lattice normalization cancels.
For even $\nt$, the resulting ratio is
\begin{equation}
\mathcal R_{\nt}[m,\mu]
=\frac{\det M[m,\mu]}{\det M[0,\mu]}
=\frac{(P_-+\mathcal W)(P_++\mathcal W)}{(1+\mathcal W)^2}.
\label{eq:profileratio}
\end{equation}
The reference determinant is always positive because $\mathcal W>0$.
\\

\noindent
Write $m_*=\sup_{0\leq t\leq L}|m(t)|$, the least upper bound on the absolute mass.
For $a m_*\leq1/2$, every factor $1\pm a m_j$ is positive and the bound $|\ln(1+x)-x|\leq x^2$ applies for $|x|\leq1/2$.
Integrating $(1+u)^{-1}-1=-u/(1+u)$ between $0$ and $x$ proves this bound.
Adding the errors over all time sites gives
\begin{equation}
\left|\ln P_\pm\mp a\sum_{j=0}^{\nt-1}m_j\right|
\leq a^2\sum_{j=0}^{\nt-1}m_j^2
\leq L a m_*^2 .
\label{eq:profilebound}
\end{equation}
The right side tends to zero at fixed $L$, while the sum $a\sum_{j=0}^{\nt-1}m_j$ tends to $\mathcal M_L=\int_0^L m(t)\,\dd t$.
The same Riemann-sum argument gives $\mathcal W\to\exp(-\mathcal U_L)$, with $\mathcal U_L=\int_0^L\mu(t)\,\dd t$.
\\

\noindent
Substituting these limits in Eq.~\eqref{eq:profileratio} replaces $P_\pm$ by $\exp(\pm\mathcal M_L)$.
The limiting numerator is $1+2\exp(-\mathcal U_L)\cosh(\mathcal M_L)+\exp(-2\mathcal U_L)$, where $\cosh x=[\exp(x)+\exp(-x)]/2$ is the hyperbolic cosine.
In the denominator, the same expression has $\mathcal M_L=0$.
Using $1+\exp(-2\mathcal U_L)=2\exp(-\mathcal U_L)\cosh(\mathcal U_L)$ and canceling the common factor $2\exp(-\mathcal U_L)$ gives
\begin{equation}
\boxed{\displaystyle
\lim_{\substack{n\to\infty\\ n\in\mathbb N}}
\mathcal R_{2n}[m,\mu]
=\frac{\cosh(\mathcal U_L)+\cosh(\mathcal M_L)}
{\cosh(\mathcal U_L)+1},\qquad a=\frac{L}{2n}.}
\label{eq:profilecontinuum}
\end{equation}
Here, $\mathbb N=\{1,2,\ldots\}$, so the sequence approaches the continuum through even temporal sizes.
For a constant mass and zero source, the ratio reduces to $[1+\cosh(mL)]/2=\cosh^2(mL/2)$.
A mass profile with zero integral consequently gives a limiting ratio of one, even when the mass is nonzero on much of the circle.
At finite spacing, the products in Eq.~\eqref{eq:profileratio} retain more information than the integral.
In particular, concentrating a fixed dimensionless total onto one shrinking site as in Sec.~\ref{sec:fixedtotal} requires a physical mass that grows as $1/a$.
Sampling a fixed bounded profile instead keeps the physical mass finite and makes every individual $am_j$ small.
\\

\noindent
The continuum ratio has a useful interpretation when the physical mass and chemical potential are constant.
First take the continuum limit at fixed circumference $L$ as in Eq.~\eqref{eq:profilecontinuum}, and call the result $\mathcal R_{\rm cont}(L)$.
To compare the two scales, subtract one from that equation and use $\cosh x-1=2\sinh^2(x/2)$ and $\cosh x+1=2\cosh^2(x/2)$.
Here, $\sinh x=[\exp(x)-\exp(-x)]/2$ is the hyperbolic sine.
The result and its limit at low temperature are
\begin{align}
\mathcal R_{\rm cont}(L)
&=1+\frac{\sinh^2(mL/2)}{\cosh^2(\mu L/2)},\nonumber\\
\lim_{L\to+\infty}\frac{\ln\mathcal R_{\rm cont}(L)}{L}
&=\max\{|m|-|\mu|,\,0\},\qquad L>0,\quad m,\mu\in\mathbb R\ \text{fixed}.
\label{eq:longcircle}
\end{align}
To obtain the second line, note that $\tfrac12\exp(L|b|)\leq\cosh(Lb)\leq\exp(L|b|)$ for real $b$.
The largest exponential in the numerator of Eq.~\eqref{eq:profilecontinuum} has rate $\max\{|m|,|\mu|\}$, and the corresponding rate in the denominator is $|\mu|$.
Taking a logarithm, dividing by $L$, and subtracting the two rates gives Eq.~\eqref{eq:longcircle}.
If $|\mu|>|m|$, the ratio itself approaches one. In contrast, for $|\mu|=|m|>0$ it approaches two even though its logarithm per unit time tends to zero.
At $m=\mu=0$, the ratio equals one for every $L$.

\subsection{Difference between Orientations at Finite Spacing}\label{sec:orientdiff}
\noindent
Forward and backward hopping approximate the same time derivative, but on a finite grid they use different neighbors.
To compare how they respond to a mass, take an even number $\nt$ of time sites and divide each determinant by its own massless value at the same temporal source.
For forward hopping, that reference is $(1+\mathcal W)^2$, where $\mathcal W=\exp(-a\sum_{j=0}^{\nt-1}\mu_j)$ is the weight for one circuit.
For backward hopping, it is $(1+\mathcal W^{-1})^2$ because every link in the circuit is traversed in the opposite direction.
Let $\mathcal R_{\rm f}$ and $\mathcal R_{\rm b}$ denote the resulting dimensionless ratios.
Using the mass products $P_\pm=\prod_{j=0}^{\nt-1}(1\pm am_j)$ from Sec.~\ref{sec:profiles} and multiplying the backward numerator and denominator by $\mathcal W^2$ gives
\begin{align}
\mathcal R_{\rm f}
&=\frac{P_-P_++\mathcal W(P_-+P_+)+\mathcal W^2}{(1+\mathcal W)^2},
\nonumber\\
\mathcal R_{\rm b}
&=\frac{(1+\mathcal W P_-)(1+\mathcal W P_+)}{(1+\mathcal W)^2}
=\frac{1+\mathcal W(P_-+P_+)+\mathcal W^2 P_-P_+}{(1+\mathcal W)^2}.
\label{eq:orientratios}
\end{align}
Both ratios equal one when all masses vanish, even if the two massless determinants differ.
\\

\noindent
The terms proportional to the sum $P_-+P_+$ cancel when we subtract the two lines of Eq.~\eqref{eq:orientratios}.
The remaining numerator is $(P_-P_+-1)(1-\mathcal W^2)$, and one factor $1+\mathcal W$ cancels against the denominator.
At each site, multiplying the two local mass factors gives $(1-am_j)(1+am_j)=1-a^2m_j^2$.
Writing $\mathcal U_a=a\sum_{j=0}^{\nt-1}\mu_j$ and using $(1-\mathcal W)/(1+\mathcal W)=\tanh(\mathcal U_a/2)$ yields
\begin{equation}
\boxed{\displaystyle
\mathcal R_{\rm f}-\mathcal R_{\rm b}
=\left[\prod_{j=0}^{\nt-1}(1-a^2m_j^2)-1\right]
\tanh\!\left(\frac{\mathcal U_a}{2}\right).}
\label{eq:orientdiff}
\end{equation}
Here, the hyperbolic tangent is $\tanh x=[\exp(x)-\exp(-x)]/[\exp(x)+\exp(-x)]$.
A source whose sum vanishes therefore gives identical ratios at any spacing, even if its value varies along the chain.
If $|am_j|\leq1$ at every site and at least one mass is nonzero, the product $\prod_{j=0}^{\nt-1}(1-a^2m_j^2)$ lies in $[0,1)$.
The forward ratio is then smaller than the backward ratio for $\mathcal U_a>0$ and larger for $\mathcal U_a<0$.
\\

\noindent
To see how fast the difference disappears, hold the circumference $L=a\nt$ and the bounded, Riemann-integrable profiles of Sec.~\ref{sec:profilelimit} fixed.
Write $z_j=a^2m_j^2$, $Z_a=\sum_{j=0}^{\nt-1}z_j$, and $m_*=\sup_{0\leq t\leq L}|m(t)|$.
For sufficiently fine spacing, $am_*\leq1/2$, so all factors $1-z_j$ lie between zero and one.
Let $D_j=\prod_{\ell=0}^{j-1}(1-z_\ell)$ for $0\leq j\leq\nt$, with the empty product $D_0=1$.
Each new site reduces the product by $D_j-D_{j+1}=z_jD_j$, so adding the changes gives $1-D_{\nt}=\sum_{j=0}^{\nt-1}z_jD_j\leq Z_a$.
For the upper bound, multiplying $1-z_j\leq\exp(-z_j)$ gives $D_{\nt}\leq\exp(-Z_a)$, and together these bounds give
\begin{equation}
1-Z_a\ \leq\ \prod_{j=0}^{\nt-1}(1-z_j)
\leq\ \exp(-Z_a)\ \leq\ 1-Z_a+\tfrac12 Z_a^2 .
\label{eq:orientbound}
\end{equation}
The last inequality follows by expanding $\exp(-x)$ through its linear term and bounding its second derivative by one for $x\geq0$.
Each $z_j$ is of order $a^2$, but there are $L/a$ sites, so their total satisfies $Z_a\leq aL m_*^2$.
After division by $a$, the possible error $Z_a^2/(2a)$ tends to zero, and $Z_a/a=a\sum_{j=0}^{\nt-1}m_j^2$ tends to $\int_0^L m(t)^2\,\dd t$.
Since $\mathcal U_a$ tends to $\mathcal U_L=\int_0^L\mu(t)\,\dd t$, Eq.~\eqref{eq:orientdiff} gives
\begin{equation}
\boxed{\displaystyle
\lim_{\substack{n\to\infty\\n\in\mathbb N}}
\frac{\mathcal R_{\rm f}-\mathcal R_{\rm b}}{a}
=-\tanh\!\left(\frac{\mathcal U_L}{2}\right)
\int_0^L m(t)^2\,\dd t,\qquad a=\frac L{2n}.}
\label{eq:orientcoefficient}
\end{equation}
The common continuum ratio in Eq.~\eqref{eq:profilecontinuum} depends on the integral of the mass, whereas this first difference depends on the integral of its square.
\\

\noindent
A profile with positive mass on one half of the circle and negative mass on the other separates these two effects.
Take $\nt=2n$ with $n\in\mathbb N$, set $m_j=m_0>0$ for $0\leq j<n$ and $m_j=-m_0$ for $n\leq j<2n$, and use a constant chemical potential $\mu$.
Every positive-mass factor is paired with a negative-mass factor, so $P_-=P_+=p_a=(1-a^2m_0^2)^n$ and $\mathcal W=\exp(-\mu L)$.
The mass has zero integral, so the continuum ratio equals one.
The integral of the squared mass is $Lm_0^2$, which sets the size of the orientation difference in Eq.~\eqref{eq:orientcoefficient} at a given integrated source.
On two sites with $am_0=1/2$ and $\mathcal W=1/2$, one has $p_a=3/4$.
The forward ratio is then $[(3/4+1/2)/(1+1/2)]^2=25/36$, and the backward ratio is $[(1+3/8)/(1+1/2)]^2=121/144$, giving the difference $-7/48$.
\\

\noindent
This profile also shows what happens when the two estimates are averaged before extrapolation.
Keep $L$, $m_0$, and $\mu$ fixed as $a=L/(2n)$ tends to zero through $n\in\mathbb N$.
For sufficiently fine spacing, expanding $\ln(1-x)=-x+O(x^2)$ at $x=a^2m_0^2$ gives an error of order $a^4$ per pair of sites.
There are $n=L/(2a)$ pairs, so $\ln p_a=n\ln(1-a^2m_0^2)=-aLm_0^2/2+O(a^3)$.
Exponentiating gives $p_a=1-aLm_0^2/2+O(a^2)$, with the term of order $a^2$ arising from squaring the linear term in the exponential.
Substitution into the two exact ratios gives
\begin{align}
\mathcal R_{\rm f}&=\left(\frac{p_a+\mathcal W}{1+\mathcal W}\right)^2
=1-\frac{aLm_0^2}{1+\mathcal W}+O(a^2),\nonumber\\
\mathcal R_{\rm b}&=\left(\frac{1+\mathcal W p_a}{1+\mathcal W}\right)^2
=1-\frac{aLm_0^2\mathcal W}{1+\mathcal W}+O(a^2),\nonumber\\
\frac{\mathcal R_{\rm f}+\mathcal R_{\rm b}}{2}
&=1-\frac{aLm_0^2}{2}+O(a^2),\qquad a=L/(2n),\quad n\to\infty,\quad n\in\mathbb N .
\label{eq:halfmassaverage}
\end{align}
The two ratios approach one from below for sufficiently fine spacing.
For this profile, their arithmetic mean retains a correction linear in $a$, with a coefficient independent of the chemical potential.

\subsection{Fermion Response to Local Sources}\label{sec:pointsource}
\noindent
A determinant gives one number for the whole circle. In contrast, a local disturbance has a starting site and an observation site.
The temporal source $\mu_j$ specifies a link in the matrix itself. In contrast, a localized fermion source adds a forcing term to its field equation.
To describe the latter, choose a spin $s\in\{1,2\}$ and add one unit on the right-hand side of its field equation at site $k$.
The forcing vector is $e_k$, whose entry $(e_k)_j=\delta_{jk}$ is one at $j=k$ and zero at all other sites, with $0\leq j,k<\nt$.
When the dimensionless spin matrix $M_s$ is invertible, the induced field solves $M_s v=e_k$, and the response at $j$ is $v_j=(M_s^{-1})_{jk}$.
This entry of the inverse is the fermion propagator in the field normalization of Eq.~\eqref{eq:sf}.
\\

\noindent
The same response can be obtained as a correlation between a fermion at $j$ and its conjugate field at $k$ in the field integral.
In the Grassmann integral of Eq.~\eqref{eq:grass}, differentiating with respect to the matrix entry $(M_s)_{kj}$ inserts $-\bar\psi_{k,s}\psi_{j,s}=\psi_{j,s}\bar\psi_{k,s}$.
On the determinant side, the derivative is the signed minor of that entry, equal to $\det M_s\,(M_s^{-1})_{jk}$ by the cofactor formula for the inverse.
Dividing by $\det M_s$ gives $\langle\psi_{j,s}\bar\psi_{k,s}\rangle=(M_s^{-1})_{jk}$ in the normalized integral over that spin.
When both spin blocks are invertible, the same expression holds in the complete one-flavor integral because the other spin determinant cancels between numerator and denominator.
\\

\noindent
To compute the forward response when the masses and links vary, set $p_j=1-g_sam_j$ and $P_s=\prod_{j=0}^{\nt-1}p_j$ for this spin, so $P_1=P_-$ and $P_2=P_+$.
Extend $p_j$ and $h_j$ periodically to integer $j$, and extend $v$ and the source antiperiodically.
In the source row, Eq.~\eqref{eq:profileblock} gives $h_kv_{k+1}=p_kv_k+g_s$.
On the following $\nt-1$ links, the source is zero, so each step multiplies the field by $p_j/h_j$.
After $r$ steps from $k$, the solution therefore obeys
\begin{equation}
v_{k+r}=v_{k+1}\prod_{t=1}^{r-1}\frac{p_{k+t}}{h_{k+t}},
\qquad 1\leq r\leq\nt,\qquad v_{k+\nt}=-v_k .
\label{eq:responsepath}
\end{equation}
At $r=1$, the product is empty and equals one.
At $r=\nt$, substituting the returned field for $v_k$ in the source row gives $v_{k+1}[1+P_s/\mathcal W]=g_s/h_k$, with $\mathcal W=\prod_{j=0}^{\nt-1}h_j$.
The factor $\mathcal W+P_s$ can vanish precisely when this spin has a zero mode, as in Eq.~\eqref{eq:zerowalk}.
\\

\noindent
For two stored sites $j,k$, there is a unique $r\in\{1,\ldots,\nt\}$ such that $j=(k+r)\bmod\nt$.
Let $w=0$ when $k+r<\nt$ and $w=1$ otherwise, so $v_{k+r}=(-1)^w v_j$.
Solving the source row for $v_{k+1}$ and using Eq.~\eqref{eq:responsepath} now yields
\begin{equation}
(M_{{\rm f},s}^{-1})_{jk}
=(-1)^w\,\frac{g_s\mathcal W}{h_k(\mathcal W+P_s)}
\prod_{t=1}^{r-1}\frac{p_{k+t}}{h_{k+t}},
\qquad \mathcal W+P_s\ne0 .
\label{eq:chainresponse}
\end{equation}
The numerator follows the links between the source and the observer. At the same time, the denominator enforces the minus sign after a full circuit.
Only the positive link factors appear as individual divisors, so the formula also applies when some $p_j=0$.
For backward hopping, Eq.~\eqref{eq:backprofile} transposes the forward matrix, interchanges the spin labels, and reverses the temporal source.
Taking its inverse therefore gives $(M_{{\rm b},s}^{-1}[m,\mu])_{jk}=(M_{{\rm f},3-s}^{-1}[m,-\mu])_{kj}$ wherever that spin block is invertible.
\\

\noindent
For a two-site example, take zero mass at both sites, forward hopping, and spin $1$.
The link choices $(h_0,h_1)=(1,2)$ and $(2,1)$ both give $\mathcal W=2$, so the determinant of the full one-flavor matrix is $(1+2)^2=9$ in either case.
For a unit source at $k=0$, Eq.~\eqref{eq:chainresponse} gives $v_1=2/(3h_0)$, which is $2/3$ for the first chain and $1/3$ for the second.
For these two chains, the determinant fixes the product of the two link weights.
The response to a source at site $0$ also identifies which of the two links is next to the source.
\\

\noindent
Can these local responses tell us which part of the chain has been changed?
Fix the known hopping direction $\epsilon=1$ for forward or $\epsilon=-1$ for backward, and take an invertible chain with $\nt\geq2$ and positive link weights.
At site $j=0,\ldots,\nt-1$, let $x_j=am_j$ and let $\ell_{j,\epsilon}$ be the factor for the hop from $j$ to $j+\epsilon$.
This factor is $h_j$ for a forward hop and $1/h_{(j-1)\bmod\nt}$ for a backward hop.
Use a unit source of each spin at the preceding site $k=(j-\epsilon)\bmod\nt$ and write $v_{n,s}$ for its field, extended by $v_{n+\nt,s}=-v_{n,s}$ for integer $n$.
\\

\noindent
At $j$, the right-hand side of the field equation is zero because the source is one step behind.
The row of the Dirac matrix therefore gives $\ell_{j,\epsilon}v_{j+\epsilon,s}=(1-\epsilon g_s x_j)v_{j,s}$, with $g_1=1$ and $g_2=-1$.
The denominator $v_{j,s}$ is always nonzero in this construction.
If it vanished, successive source-free rows would force every value around the circle, including the one at $k$, to vanish, contradicting the unit source in row $k$.
Define the signed ratios $r_{j,s}=v_{j+\epsilon,s}/v_{j,s}$, using the extended field on a boundary-crossing step.
Adding the two row equations after division by $v_{j,s}$ isolates the link factor, while subtracting the first from the second isolates the mass,
\begin{equation}
\boxed{\displaystyle
\ell_{j,\epsilon}=\frac{2}{r_{j,1}+r_{j,2}},\qquad
x_j=\epsilon\,\frac{r_{j,2}-r_{j,1}}{r_{j,1}+r_{j,2}} ,\qquad
0\leq j<\nt,\quad\epsilon\in\{-1,1\}.}
\label{eq:localprofileinverse}
\end{equation}
The sum of the ratios is positive because it is $2/\ell_{j,\epsilon}$, even when one outgoing response is zero.
Repeating the construction at every site determines each $m_j=x_j/a$ and each temporal source $\mu_j=-\ln(h_j)/a$.
\\

\noindent
On two sites, take forward hopping, masses $(x_0,x_1)=(0,1/2)$, and link factors $(h_0,h_1)=(1/2,2)$.
For a unit source at site zero, Eq.~\eqref{eq:chainresponse} gives the stored response $(v_{0,1},v_{1,1})=(-1/3,4/3)$ for spin one and $(v_{0,2},v_{1,2})=(3/5,-4/5)$ for spin two.
The forward step from site one to site two uses $v_{2,s}=-v_{0,s}$, so its signed ratios are $1/4$ and $3/4$, respectively.
Their sum gives $h_1=2$, and their difference divided by their sum gives $x_1=1/2$.
These signed responses solve the fermion equation for a specified source.
In Sec.~\ref{sec:measure}, the plotted correlations describe fluctuations of an auxiliary field with covariance given by Eq.~\eqref{eq:gauss}.
\\

\noindent
The order of the masses can also be detected by a local source.
On four sites with all $h_j=1$, compare the ordered lists of masses in lattice units $(0,0,1/2,1/2)$ and $(0,1/2,0,1/2)$, starting at site $0$.
Both have $P_-=1/4$, $P_+=9/4$, and determinant $65/16$, and Eq.~\eqref{eq:profilepoly} gives identical eigenvalues for each spin in the two chains.
For a forward spin-$1$ source at site $0$ and an observation at site $2$, Eq.~\eqref{eq:chainresponse} has $r=2$ and no boundary crossing.
Only the intermediate factor $p_1=1-am_1$ occurs in its path product, so the response is $p_1/(1+P_-)$.
It equals $4/5$ for the first arrangement and $2/5$ for the second.
\\

\noindent
The response measured at the source site itself has a direct meaning for the weight.
Take an even chain, hold all links fixed, and change the dimensionless mass $x_j=am_j$ only at site $j$.
This changes one diagonal entry by the same amount in each spin block.
The derivative of a determinant with respect to such an entry is its cofactor. Hence, dividing by the nonzero determinant gives the corresponding diagonal entry of the inverse.
Writing $M_\epsilon$ for the full dimensionless matrix with temporal orientation $\epsilon\in\{-1,1\}$, we obtain
\begin{align}
P_\pm^{(j)}&=\prod_{\substack{0\leq\ell<\nt\\ \ell\ne j}}(1\pm x_\ell),
\qquad W_\epsilon=\mathcal W^\epsilon,\qquad 0\leq j<\nt,\nonumber\\
\frac{\partial}{\partial x_j}\ln|\det M_\epsilon|
&=\sum_{s=1}^{2}(M_{\epsilon,s}^{-1})_{jj}
=-\frac{P_-^{(j)}}{P_-+W_\epsilon}
+\frac{P_+^{(j)}}{P_++W_\epsilon}.
\label{eq:localmassresponse}
\end{align}
The last expression follows by differentiating the two winding factors in Eqs.~\eqref{eq:profiledet} and \eqref{eq:backprofile}.
The logarithm of the magnitude has derivative $(\partial\det M_\epsilon)/\det M_\epsilon$ on either side of a zero, wherever the determinant is nonzero.
Omitting site $j$ from the products also keeps the expression valid at $x_j=\pm1$ if the matrix is invertible.
\\

\noindent
For example, take two sites, forward hopping, unit links, and masses $(x_0,x_1)=(0,u)$.
The two winding factors are $2-u$ and $2+u$, so the determinant is $4-u^2$.
At $u=3$, the determinant is $-5$ and its derivative is $-6$, giving a logarithmic derivative $6/5$.
At the source site $j=1$, the two diagonal spin responses in Eq.~\eqref{eq:localmassresponse} are $1$ and $1/5$, whose sum is the same $6/5$.
Thus, a response to a mass change can be defined even in a region of negative weight where the determinant itself cannot serve as a probability.
\\

\noindent
What does a localized disturbance measure after the chain becomes a continuous time circle?
Integrating the mass over the full circle fixes its contribution to the determinant in Eq.~\eqref{eq:profilecontinuum}.
A source and an observation point also specify an arc between them, and the response depends on the mass along that arc.
To see this, take bounded, piecewise continuous real profiles $m(t),\mu(t)$, extend them periodically with period $L$, and define $b_s(t)=\mu(t)-g_s m(t)$ and $H_s=\int_0^L b_s(t)\,\dd t=\mathcal U_L-g_s\mathcal M_L$ for $s=1,2$.
For distinct times $t,t_0\in[0,L)$, let $\ell\in(0,L)$ be the forward distance from the source $t_0$ to $t$, and let $w\in\{0,1\}$ satisfy $t=t_0+\ell-wL$.
\\

\noindent
A lattice source $M_s v=e_k$ is a source of height $1/a$ on one time site for the dimensional operator $M_s/a$, so its integral over time is one.
As $a=L/(2n)\to0^+$ through $n\in\mathbb N$, take the source and observation sites to approach $t_0$ and $t$.
In Eq.~\eqref{eq:chainresponse}, each interior link has $\ln(p_j/h_j)=a b_s(ja)+O(a^2)$, with a bound on the remainder independent of $j=0,\ldots,\nt-1$ for sufficiently small $a$.
Summing over the arc makes the remainder $O(a)$, and including or omitting either endpoint changes the sum by at most $O(a)$.
For one full circuit, Eq.~\eqref{eq:profilebound} gives $P_s/\mathcal W\to\exp(H_s)$, and the single link $h_k$ at the source tends to one.
Thus, the continuum response to the unit source is
\begin{equation}
G_s(t,t_0)=(-1)^w\,g_s\,
\frac{\exp\!\left[\int_{t_0}^{t_0+\ell} b_s(v)\,\dd v\right]}
{1+\exp(H_s)},\qquad 0<\ell<L,\quad s=1,2 .
\label{eq:arcpropagator}
\end{equation}
The integral in the numerator is over the arc from source to observer. Meanwhile, the denominator depends only on the full circuit.
At any continuity point of $m$ and $\mu$ away from the source, the logarithmic slope $b_s(t)=\partial_t\ln|G_s(t,t_0)|$ follows by differentiating the upper endpoint of this arc.
The two slopes give $\mu(t)=[b_1(t)+b_2(t)]/2$ and $m(t)=[b_2(t)-b_1(t)]/2$ because $g_1=1$ and $g_2=-1$.
This gives a continuum interpretation of the local link, and mass recovered in Eq.~\eqref{eq:localprofileinverse}.
\\

\noindent
At the source, approaching from just before or just after insertion gives two different values.
On the antiperiodically extended line, write them as $G_s^-$ and $G_s^+$, respectively, with the source held fixed.
Away from the source, the continuum equation $[m+g_s(\partial_t-\mu)]G_s=0$ gives $\partial_tG_s=b_sG_s$.
Propagating once around the circle therefore gives $G_s^-=-\exp(H_s)G_s^+$, including the sign from the boundary.
Integrating the equation across the unit source gives $g_s(G_s^+-G_s^-)=1$ because the bounded mass and source coefficients contribute a vanishing integral over a shrinking interval.
Solving these two equations yields
\begin{equation}
G_s^+=\frac{g_s}{1+\exp(H_s)},\qquad
G_s^-=-\frac{g_s\exp(H_s)}{1+\exp(H_s)},\qquad
G_s^+-G_s^-=g_s .
\label{eq:sourcejump}
\end{equation}
For forward hopping, the diagonal lattice inverse uses $r=\nt$ in Eq.~\eqref{eq:chainresponse}, so it tends to $G_s^-$.
For backward hopping, transposing the forward inverse with $g_s$ and $\mu$ both reversed gives $G_s^+$ on the diagonal and the same Eq.~\eqref{eq:arcpropagator} at distinct times.
\\

\noindent
The two spin jumps cancel because $g_1+g_2=0$, so changing the mass has an unambiguous effect on the weight.
For a bounded, piecewise continuous mass variation $f(t)$ and real dimensionless amplitude $\epsilon$, let $\mathcal R_{\rm cont}[m+\epsilon f,\mu]$ denote the fixed-$L$ ratio in Eq.~\eqref{eq:profilecontinuum}.
Adding the two expressions for $G_s^+$ in Eq.~\eqref{eq:sourcejump} and putting the fractions over a common denominator gives
\begin{align}
\sum_{s=1}^2 G_s^+=\sum_{s=1}^2 G_s^-
&=\frac{1}{1+\exp(\mathcal U_L-\mathcal M_L)}
-\frac{1}{1+\exp(\mathcal U_L+\mathcal M_L)}\nonumber\\
&=\frac{\sinh(\mathcal M_L)}{\cosh(\mathcal U_L)+\cosh(\mathcal M_L)} .
\label{eq:spinjumpcancel}
\end{align}
Directly differentiating $\ln\mathcal R_{\rm cont}[m+\epsilon f,\mu]$ at $\epsilon=0$ multiplies the last expression by $\int_0^L f(t)\,\dd t$.
In particular, redistributing mass while keeping its integral fixed preserves the continuum weight. However, a source whose arc crosses the redistributed mass can detect the change.

\section{Higher Dimensions}\label{sec:dimensions}
\noindent
Adding a spatial direction lets a fermion hop from one time chain to another.
With uniform coefficients, every wave still has a definite momentum along each axis.
However, a spatial hop can mix its spin components.
For this reason, the factor contributed by one wave is now the determinant of a small spin matrix.
The opposite wave supplies its complex conjugate, so their product is nonnegative on a grid with an even number of time sites.
The product vanishes if the temporal and spatial contributions cancel in the spin determinant of one wave.
\\

\noindent
Two time sites and four spatial sites suffice to see the difference between zero and negative weight.
With equal spacings, equal hopping strengths, and zero chemical potential, Sec.~\ref{sec:spinor} identifies a wave for which the temporal and spatial terms cancel.
Secs.~\ref{sec:eight} and \ref{sec:masswaves} follow the sign as mass is placed on one site and then shared between sites at fixed total mass.
At full spatial hopping on this grid, color the sites like a checkerboard and scale a fixed nonzero mass pattern to sufficiently small amplitude.
Equal total mass on the two colors then gives positive weight, while unequal totals give negative weight.
\\

\noindent
Sec.~\ref{sec:return} holds the mass profile fixed and changes the chemical potential, which changes the weight acquired over one trip around time.
Sec.~\ref{sec:spaceuniform} holds the physical lengths and the mass and chemical potential profiles fixed while reducing the lattice spacings.
For the smooth mass profile of Eq.~\eqref{eq:coarseprofile} at the specified chemical potential, every even square grid from $8\times8$ onward gives nonnegative weight for all four hopping orientations.
\\

\noindent
Appendix~\ref{app:uniform} identifies grids with a massless zero mode and gives a bound on spatial hopping that guarantees positive weight for initially positive chains.
Appendix~\ref{app:mass} derives the checkerboard sign test from the coupling between a zero mode and other waves.
Appendix~\ref{app:propagation} follows the constant and alternating spatial waves around the time circle on four sites and compares repetition at fixed spacing with refinement at fixed physical size.

\subsection{Momentum Blocks, Conjugate Pairs, and Zero Modes}\label{sec:spinor}\label{sec:higherpair}
\noindent
Let $d\geq2$ be the number of Euclidean spacetime dimensions and label the directions by $\nu=0,\ldots,d-1$, with $\nu=0$ denoting time.
Direction $\nu$ has spacing $a_\nu>0$, $N_\nu$ sites, and site indices $n_\nu=0,\ldots,N_\nu-1$.
We write $N_0=\nt$ for the number of sites along time, so the physical length in that direction is $a_0\nt$.
For antiperiodic time and periodic space, the dimensionless momenta are
\begin{align}
q_0&=\frac{(2k_0+1)\pi}{\nt},\quad 0\leq k_0<\nt,
&q_j&=\frac{2\pi k_j}{N_j},\quad 0\leq k_j<N_j,\quad j=1,\ldots,d-1 .
\label{eq:gridd}
\end{align}
The $k_\nu$ are integers, and the physical momenta are $q_\nu/a_\nu$.
\\

\noindent
Let $\gamma_\nu$ be Hermitian Euclidean spin matrices of even size $N_s$ obeying $\gamma_\nu\gamma_\rho+\gamma_\rho\gamma_\nu=2\delta_{\nu\rho}\id$, where $\delta_{\nu\rho}$ is one for equal indices and zero otherwise.
There are $N_s$ entries in the field at each site, and each $\gamma_\nu$ acts on the spin components of this one flavor.
For a wave with a specified momentum, translating by one site changes its phase but preserves its shape.
On the wave $\exp(\iu\sum_{\nu=0}^{d-1}q_\nu n_\nu)$, the forward differences therefore have scalar eigenvalues
\begin{equation}
d_0(q)=\frac{\exp(-a_0\mu+\iu q_0)-1}{a_0},\qquad
d_j(q)=\frac{\exp(\iu q_j)-1}{a_j},\qquad j=1,\ldots,d-1 .
\label{eq:components}
\end{equation}
The massless and massive momentum blocks are respectively
\begin{equation}
\Gamma(q)=\sum_{\nu=0}^{d-1}\gamma_\nu d_\nu(q),\qquad
B_\mu(q)=m\id+\Gamma(q).
\label{eq:blockd}
\end{equation}
For the full matrix, a Fourier change of basis separates the spin blocks at different momenta.
Its determinant is the product of the determinants of the blocks because the change of basis is invertible and the transformed matrix is block diagonal.
\\

\noindent
The scalars $d_\nu$ commute, so terms with interchanged indices have identical coefficients in $\Gamma^2$.
Averaging those terms gives the anticommutator of the spin matrices, so
\begin{equation}
\Gamma(q)^2
=\frac12\sum_{\nu=0}^{d-1}\sum_{\rho=0}^{d-1}
(\gamma_\nu\gamma_\rho+\gamma_\rho\gamma_\nu)d_\nu(q)d_\rho(q)
=\Delta(q)\id,\qquad
\Delta(q)=\sum_{\nu=0}^{d-1}d_\nu(q)^2 .
\label{eq:cliff}
\end{equation}
A cross term involving time and space occurs twice with the two spin matrices in opposite orders, and anticommutation makes the two terms cancel.
What survives from each direction is an ordinary complex square $d_\nu(q)^2$, since the same matrix was applied twice.
These squares can cancel one another even when every individual difference is nonzero.
\\

\noindent
For every $\nu=0,\ldots,d-1$, choose a different $\rho$ in the same range.
The Clifford relations give $\gamma_\rho^{-1}=\gamma_\rho$ and $\gamma_\rho^{-1}\gamma_\nu\gamma_\rho=-\gamma_\nu$.
Invariance of the trace under a change of basis then gives $\operatorname{tr}\gamma_\nu=0$.
Linearity of the trace gives $\operatorname{tr}\Gamma=0$ as well.
For $\Delta\ne0$, the polynomial $x^2-\Delta$ has distinct roots, so Eq.~\eqref{eq:cliff} makes $\Gamma$ diagonalizable with possible eigenvalues $\pm\sqrt{\Delta}$.
If $n_+$ and $n_-$ are their multiplicities, then $n_++n_-=N_s$ and $(n_+-n_-)\sqrt{\Delta}=0$, so $n_+=n_-=N_s/2$.
If $\Delta=0$, then $\Gamma^2=0$ and every eigenvalue is zero, so $m\id+\Gamma$ has determinant $m^{N_s}$ even if $\Gamma$ cannot be diagonalized.
In both cases,
\begin{equation}
\det B_\mu(q)=\big[m^2-\Delta(q)\big]^{N_s/2}.
\label{eq:detspin}
\end{equation}
The product removes any choice of sign for the complex square root.
\\

\noindent
On a uniform grid, each coordinate can use its own fixed choice of neighboring site.
Let $\epsilon_\nu=+1$ denote a forward difference and $\epsilon_\nu=-1$ a backward difference in direction $\nu=0,\ldots,d-1$.
Set $b_0=\mu$ and $b_j=0$ for $j=1,\ldots,d-1$, so only time hopping carries a chemical potential.
For $\boldsymbol\epsilon=(\epsilon_0,\ldots,\epsilon_{d-1})$, the symbols of all these differences have one expression,
\begin{equation}
d_{\nu,\boldsymbol\epsilon}(q;\mu)
=\frac{\epsilon_\nu}{a_\nu}
\left\{\exp[-\epsilon_\nu a_\nu b_\nu+\iu\epsilon_\nu q_\nu]-1\right\},
\qquad 0\leq\nu<d .
\label{eq:directions}
\end{equation}
For $\epsilon_\nu=-1$, the outer minus sign makes the backward difference approximate the derivative in the same coordinate direction as the forward difference.
Let $\boldsymbol{+}$ denote the all-forward choice, and let $q'_\nu=\epsilon_\nu q_\nu$ modulo $2\pi$.
Define $\Delta_{\boldsymbol\epsilon}(q;\mu)=\sum_{\nu=0}^{d-1}d_{\nu,\boldsymbol\epsilon}(q;\mu)^2$.
The outer signs disappear on squaring, so Eq.~\eqref{eq:detspin} relates the squared derivatives and hence the full determinants for the two grids,
\begin{equation}
\Delta_{\boldsymbol\epsilon}(q;\mu)=\Delta_{\boldsymbol{+}}(q';\epsilon_0\mu),
\qquad
\det B_{\boldsymbol\epsilon}(m,\mu)=\det B_{\boldsymbol{+}}(m,\epsilon_0\mu) .
\label{eq:directiondet}
\end{equation}
To obtain the second identity, multiply the spin determinants over the whole momentum grid.
Reversing the time coordinate relabels $k_0$ as $\nt-1-k_0$, and reversing spatial coordinate $j$ relabels $k_j$ as $(-k_j)\bmod N_j$.
Each relabeling is a permutation of the allowed indices, so the identity holds at either parity of $\nt$.
In particular, reversing any spatial difference preserves the determinant at fixed $\mu$, and reversing the time difference gives its all-forward value at $-\mu$.
\\

\noindent
The wave with momentum $-q$ is the complex conjugate of the wave with momentum $q$ at every lattice site.
Components of momentum that differ by $2\pi$ describe the same wave, so we compare them modulo $2\pi$ along each axis.
For real $\mu$, the components in Eq.~\eqref{eq:components} obey $d_\nu(-q)=d_\nu(q)^*$.
It follows that $\det B_\mu(-q)=[\det B_\mu(q)]^*$ for real $m$, independently of the chosen representation of the spin matrices.
A momentum can equal its own partner only if each of its components is $0$ or $\pi$ modulo $2\pi$.
\\

\noindent
Antiperiodic time excludes $q_0=0$, and an even $\nt$ excludes $q_0=\pi$.
The set $\mathcal P_+$ consisting of all allowed spatial momenta and the temporal indices $k_0=0,\ldots,\nt/2-1$ therefore contains exactly one representative of every pair.
Multiplication of the two spin determinants in each pair gives
\begin{equation}
\boxed{\displaystyle
\det B_\mu
=\prod_{q\in\mathcal P_+}|m^2-\Delta(q)|^{N_s}\geq0 ,
\qquad \nt\ \text{even}.}
\label{eq:detd}
\end{equation}
For the forward convention, the determinant is strictly positive precisely when $m^2\ne\Delta(q)$ for every allowed momentum.
For any fixed set of orientations, the same criterion uses $\Delta_{\boldsymbol\epsilon}$ from Eq.~\eqref{eq:directiondet}.
No parity restriction on the spatial sizes $N_j$ is needed for this result.
\\

\noindent
The zero condition has a direct test in real arithmetic.
For each allowed $q$, write $d_\nu(q)=x_\nu+\iu y_\nu$ with $x_\nu$ and $y_\nu$ real for $\nu=0,\ldots,d-1$.
Expanding each square and equating the real and imaginary parts of $\Delta(q)=m^2$ gives the two simultaneous conditions
\begin{equation}
\sum_{\nu=0}^{d-1}(x_\nu^2-y_\nu^2)=m^2,\qquad
\sum_{\nu=0}^{d-1}x_\nu y_\nu=0 .
\label{eq:zerotest}
\end{equation}
The second condition allows a nonzero $x_\nu y_\nu$ from one direction to cancel a contribution from another.
Distinct conjugate partners thus guarantee a nonnegative product, while Eq.~\eqref{eq:zerotest} determines whether that product is positive.
\\

\noindent
For an odd temporal extent, the same argument identifies every momentum that must be handled individually.
Its temporal component is $q_0=\pi$, and each spatial component is zero or, when $N_j$ is even, $\pi$.
Let $J$ be the subset of $\{j\in\{1,\ldots,d-1\}:N_j\ {\rm even}\}$ for which $q_j=\pi$, and let $q_J$ denote this complete momentum.
All $d_\nu(q_J)$ are real, so its factor before any pairing is
\begin{equation}
\det B_\mu(q_J)=
\left[m^2-\frac{(1+\exp(-a_0\mu))^2}{a_0^2}
-\sum_{j\in J}\frac{4}{a_j^2}\right]^{N_s/2}.
\label{eq:oddhigher}
\end{equation}
The sum is zero when $J$ is empty.
For a backward temporal difference, the exponential in Eq.~\eqref{eq:oddhigher} becomes $\exp(a_0\mu)$, and the spatial terms are unchanged for either choice of spatial neighbor.
Multiplying these real factors over all such subsets and including the nonnegative products for the remaining pairs gives the determinant on the odd grid.
On a time chain, only the empty subset remains, recovering the sign threshold of Sec.~\ref{sec:mu} for the two-component choice.
\\

\noindent
On a grid with two time sites and four spatial sites, the cancellation can be seen with two complex numbers.
Take equal spacings $a$, unit hopping strength, forward differences along both axes, and $\mu=m=0$.
The permitted momentum $q_*=(\pi/2,3\pi/2)$ gives $ad_0=-1+\iu$ and $ad_1=-1-\iu=\iu a d_0$.
Squaring the two contributions gives $a^2d_0^2=-2\iu$ and $a^2d_1^2=2\iu$, so their sum is exactly zero.
The spin block $\Gamma$ is nonzero because $\gamma_0\Gamma+\Gamma\gamma_0=2d_0\id$ with $d_0\ne0$, yet $\Gamma^2=0$ by Eq.~\eqref{eq:cliff}.
Such a matrix is called nilpotent, meaning that some positive integer power of it vanishes.
Both this wave and its opposite give zero determinant.
At equal spacings and hopping strengths with $\mu=m=0$, these waves fit exactly when $\nt$ leaves remainder two on division by four and $N_1$ is divisible by four.
This follows by substituting the two angles into Eq.~\eqref{eq:gridd}, and Appendix~\ref{sec:gridsizes} gives the corresponding condition at other spatial hopping strengths.
With other orientations at $\mu=0$, the same cancellation occurs at $q_0=\epsilon_0\pi/2$ and $q_1=3\epsilon_1\pi/2$ modulo $2\pi$, by Eq.~\eqref{eq:directiondet}.
\\

\noindent
To calculate the response to a source with momentum $q_*$, choose two real spin matrices in two dimensions,
\begin{equation}
\gamma_0=\begin{pmatrix}1&0\\0&-1\end{pmatrix},\qquad
\gamma_1=\begin{pmatrix}0&1\\1&0\end{pmatrix}.
\label{eq:weakgamma}
\end{equation}
They square to the identity and anticommute, as required by Eq.~\eqref{eq:cliff}.
In this basis, take the unit vectors $s_+=(1,\iu)^{\mathsf T}/\sqrt2$ and $s_-=(1,-\iu)^{\mathsf T}/\sqrt2$, where $\mathsf T$ denotes transpose.
At $q_*$, the kinetic block is $\Gamma=d_0(\gamma_0+\iu\gamma_1)$ because $d_1=\iu d_0$, so multiplying by the two spin matrices gives $\Gamma s_+=0$ and $\Gamma s_-=2d_0s_+$.
Both eigenvalues of $\Gamma$ vanish, and the vectors sent to zero after one application are precisely the multiples of $s_+$.
For a real uniform mass $m\ne0$, the response to a source $s$ is the solution $\psi$ of $(m\id+\Gamma)\psi=s$ at this same momentum.
Since $\Gamma^2=0$, multiplying $m\id+\Gamma$ by $m\id-\Gamma$ gives $m^2\id$, and the two responses are
\begin{equation}
(m\id+\Gamma)^{-1}s_+=\frac{s_+}{m},\qquad
(m\id+\Gamma)^{-1}s_-=\frac{s_-}{m}-\frac{2d_0}{m^2}s_+ .
\label{eq:nilsource}
\end{equation}
For a source along $s_-$, the magnitude induced along $s_+$ is exactly $2\sqrt2/(am^2)$ because $|d_0|=\sqrt2/a$.
Both eigenvalues of $m\id+\Gamma$ equal $m$, yet the largest possible response to a unit source grows as $1/m^2$ at fixed spacing, as the singular values in Appendix~\ref{app:stretch} show.
The two spin directions belong to the same flavor, and the response depends on which direction the source excites.

\subsection{Spatial Hopping and Sign Change on Eight Sites}\label{sec:eight}\label{sec:weak}\label{sec:localmass}
\noindent
At zero spatial hopping, the determinant of independent time chains is the product of their determinants.
Suppose each chain has positive weight, and let $\sigma_{\rm t}>0$ be the smallest singular value of their combined dimensionless matrix.
Write the spatial hopping as $\xi V$, where $0\leq\xi\leq1$ and $\|V\|_2$ is the largest length of $Vv$ for a unit input $v$.
The triangle inequality gives a minimum output length of at least $\sigma_{\rm t}-\xi\|V\|_2$, so the real determinant stays positive as long as $\xi\|V\|_2<\sigma_{\rm t}$.
On the massless $2\times4$ grid at $\mu=0$ and equal spacings, this bound guarantees positivity for $\xi<1/\sqrt2$, while the first exact zero occurs at $\xi=1$.
Appendix~\ref{app:weakchains} evaluates the spatial norm for either hopping direction and locates this first zero from the allowed waves.
\\

\noindent
For a massless field, there is a second way to determine the sign that applies at any spatial coupling $\xi$.
It uses the two real spin matrices in Eq.~\eqref{eq:weakgamma} and allows real hopping weights to vary from site to site.
It also explains why placing a mass at just one site can change the sign.
\\

\noindent
Let $N_{\rm site}=\nt N_1$ count all spacetime sites, and number them by $r=j+\nt x$ with $j=0,\ldots,\nt-1$ and $x=0,\ldots,N_1-1$.
In units of $a_0$, let $L_t$ and $L_x$ be the real $N_{\rm site}$ by $N_{\rm site}$ matrices for the temporal and spatial differences, including the link weights and the spatial strength $\xi$.
In spin order, the massless Dirac matrix and a complex matrix acting on sites only are
\begin{equation}
\mathcal D_{\rm kin}(\xi)=
\begin{pmatrix}L_t&L_x\\L_x&-L_t\end{pmatrix},
\qquad \mathcal K=L_t+\iu L_x .
\label{eq:masslesssite}
\end{equation}
To calculate the determinant of this real matrix, write a test vector with real spin components $v_1,v_2$ as $w=v_1+\iu v_2$.
Its image in the same notation is $(L_t v_1+L_x v_2)+\iu(L_xv_1-L_t v_2)=\mathcal K\overline w$, where the bar means elementwise complex conjugation.
Conjugating $w$ reverses the sign of each of its $N_{\rm site}$ imaginary components.
Multiplication by $\mathcal K$ has real determinant $\det\mathcal K\,\overline{\det\mathcal K}$ because, in the complexified coordinates $(w,\overline w)$, it acts by $\mathcal K$ and $\overline{\mathcal K}$ on the respective components.
Composition of the two operations gives
\begin{equation}
\det\mathcal D_{\rm kin}(\xi)=(-1)^{N_{\rm site}}|\det\mathcal K|^2 .
\label{eq:masslessfactor}
\end{equation}
For even $\nt$, the site count is even, so the massless weight is nonnegative and is positive exactly when $\mathcal K$ is invertible.
The proof requires only real matrix entries for the two differences and therefore also covers cases in which $L_tL_x\ne L_xL_t$.
\\

\noindent
Choose one site $p\in\{0,\ldots,N_{\rm site}-1\}$, put the dimensionless mass $u=a_0 m_p$ there, and keep the remaining sites massless.
Let $e_p$ be the unit vector on this site and $E_p=e_pe_p^{\mathsf T}$ its projector.
The massive operator is $\mathcal D^{(p)}(u,\xi)=\mathcal D_{\rm kin}(\xi)+u\,\diag(E_p,E_p)$ because the same mass acts on both spins.
Only two diagonal entries contain $u$, so multilinearity of the determinant in its rows makes it a polynomial of degree at most two in $u$.
Multiplication by $\iu$ on $w$ corresponds to $J(v_1,v_2)=(-v_2,v_1)$, which anticommutes with the map $w\mapsto\mathcal K\overline w$ and commutes with the mass term.
Consequently, $J^{-1}\mathcal D^{(p)}(u,\xi)J=-\mathcal D^{(p)}(-u,\xi)$.
The matrix has even dimension $2N_{\rm site}$, so taking determinants proves that the coefficient of $u$ vanishes.
\\

\noindent
The coefficient of $u^2$ is obtained by selecting both mass entries and deleting their rows and columns in the remaining determinant.
What remains is a massless matrix of the form in Eq.~\eqref{eq:masslesssite} on $N_{\rm site}-1$ sites.
Writing $\mathcal K_{\widehat p}$ for $\mathcal K$ with row and column $p$ deleted, Eq.~\eqref{eq:masslessfactor} therefore gives
\begin{equation}
\boxed{\displaystyle
\det\mathcal D^{(p)}(u,\xi)
=|\det\mathcal K|^2-u^2|\det\mathcal K_{\widehat p}|^2 ,
\qquad N_{\rm site}\ \text{even}.}
\label{eq:localdet}
\end{equation}
At each remaining site, complex conjugation sends $(x,y)$ to $(x,-y)$ on the real and imaginary axes. It contributes one minus sign to the real determinant.
Removing a site leaves an odd number of these reflections, which explains the minus sign multiplying $u^2$.
Determinants with sites removed also arise after local Grassmann integration in other lattice formulations~\cite{Chandrasekharan:2009wc}.
If $\mathcal K$ is invertible, the diagonal cofactor identity gives $(\mathcal K^{-1})_{pp}=\det\mathcal K_{\widehat p}/\det\mathcal K$.
Hence, the determinant is positive for $|u|\,|(\mathcal K^{-1})_{pp}|<1$, vanishes at equality, and is negative when the product exceeds one.
If $\mathcal K$ is singular, the first term in Eq.~\eqref{eq:localdet} vanishes.
A nonzero deleted determinant then makes every nonzero local mass give a negative weight. At the same time, a zero deleted determinant leaves the weight zero.
\\

\noindent
On two time slices and four spatial sites, we can follow a sign change by hand.
One wave of the massless site matrix has a zero eigenvalue at full spatial hopping.
The other seven waves determine how a mass placed at one site changes the determinant in Eq.~\eqref{eq:localdet}.
Take $\nt=2$, $N_1=4$, $a_0=a_1=a$, zero chemical potential, unit link weights, and forward differences in both directions.
Write $\mathcal P$ for the eight allowed momenta, with $q_0=\pi/2,3\pi/2$ and $q_1=0,\pi/2,\pi,3\pi/2$.
On wave $q=(q_0,q_1)\in\mathcal P$, the dimensionless site matrix $\mathcal K$ has eigenvalue
\begin{equation}
z(q;\xi)=\exp(\iu q_0)-1+\iu\xi[\exp(\iu q_1)-1] .
\label{eq:eightsymbol}
\end{equation}
At full spatial hopping $\xi=1$, its only zero is $q_*=(\pi/2,3\pi/2)$.
In the stated spatial order, the squared moduli $|z(q;1)|^2$ are $(2,4,2,0)$ at $q_0=\pi/2$ and $(2,8,10,4)$ at $q_0=3\pi/2$.
\\

\noindent
The diagonal cofactors are equal at all eight sites because spatial and signed temporal translations permute the sites and leave $\mathcal K$ invariant.
The signs on the time boundary occur in matching rows and columns and cancel in a principal minor.
To evaluate one cofactor, add a common scalar $y$ to every diagonal entry of $\mathcal K$ and differentiate the determinant at $y=0$.
In the site basis, the derivative is the sum of the eight diagonal cofactors, and in the wave basis it is the derivative of the mode product, giving
\begin{equation}
\det\mathcal K_{\widehat p}
=\frac18\left.\frac{\dd}{\dd y}\prod_{q\in\mathcal P}[z(q;\xi)+y]\right|_{y=0}
=\frac18\sum_{q\in\mathcal P}
\prod_{\substack{q'\in\mathcal P\\q'\ne q}} z(q';\xi) .
\label{eq:eightminor}
\end{equation}
At $\xi=1$, only the term omitting $q_*$ survives.
Thus, $|\det\mathcal K_{\widehat p}|^2=(2\cdot4\cdot2)(2\cdot8\cdot10\cdot4)/8^2=160$.
With the same one-site mass $u$ as in Eq.~\eqref{eq:localdet}, the two endpoints in spatial hopping are
\begin{equation}
\boxed{\displaystyle
\det\mathcal D^{(p)}(u,0)=4^3(4-u^2),\qquad
\det\mathcal D^{(p)}(u,1)=-160u^2 .}
\label{eq:eightendpoints}
\end{equation}
At $\xi=0$, the three massless time chains contribute $4$ each, and the chain with masses $(0,u)$ in lattice units contributes $(2-u)(2+u)$ by Eq.~\eqref{eq:profiledet}.
For $0<|u|<2$, every isolated chain therefore has positive weight even though the full lattice has negative weight at $\xi=1$.
\\

\noindent
For $0<|u|<2$, the opposite endpoint signs require a first crossing at some spatial hopping strength $0<\xi_{\rm c}(u)<1$.
For small $|u|$, that crossing lies close to the hopping strength at which the massless wave first has zero weight.
The shift is $1-\xi_{\rm c}(u)=|u|/(8\sqrt2)+O(u^2)$ as real $u$ tends to zero, from the slope of the vanishing wave factor and the cofactor in Eq.~\eqref{eq:eightminor}.
Appendix~\ref{sec:gridsizes} derives this shift and shows why it is the first crossing.
\\

\noindent
The same sign change occurs for all four fixed choices of time and space orientation on this grid.
After the momentum relabeling in Eq.~\eqref{eq:directiondet}, the temporal and spatial terms in Eq.~\eqref{eq:eightsymbol} acquire the signs $\epsilon_0$ and $\epsilon_1$, respectively.
Equal signs multiply every $z$ by the same sign, while opposite signs give $\epsilon_0\overline{z(-q;\xi)}$ because both site differences have real entries.
These operations preserve the absolute values of the complete product and the cofactor sum in Eq.~\eqref{eq:eightminor}.
Thus, Eqs.~\eqref{eq:eightendpoints} and \eqref{eq:eightonset} apply to backward and forward hopping at zero chemical potential.

\subsection{Mass Redistribution near One Zero Mode}\label{sec:masswaves}
\noindent
At full spatial hopping and zero chemical potential on the eight-site grid of Sec.~\ref{sec:eight}, a nonzero mass at just one site gives a negative determinant.
Sharing the mass equally between the two time slices gives a strictly positive weight, as the two-site calculation below shows.
To see what distinguishes the two placements, follow the wave that the massless site matrix sends to zero.
The added masses can connect this wave directly to its conjugate, or they can connect it through other waves.
The first nonzero term in the determinant depends on which route is available.
\\

\noindent
We first hold the lattice, the hopping coefficients, and the shape of the mass profile fixed and vary only its amplitude away from zero.
Take a translation-invariant massless site matrix $\mathcal K$ on a two-dimensional grid with an even number $\nt$ of time sites.
Write $\mathcal P_{\rm grid}$ for all momenta $q=((2k_0+1)\pi/\nt,2\pi k_1/N_1)$ with integer indices $0\leq k_0<\nt$ and $0\leq k_1<N_1$.
Translation invariance makes the orthonormal waves simultaneous eigenvectors of the signed time shift, the periodic space shift, and $\mathcal K$.
Suppose that exactly one wave $q_*$ has zero eigenvalue $z(q_*)=0$ in $\mathcal K$, and write $Z_*=\prod_{q\in\mathcal P_{\rm grid}\setminus\{q_*\}}z(q)$ for the product of the other eigenvalues.
Let $f_{j,x}$ specify a fixed real dimensionless mass profile and $\eta$ its real amplitude, so the mass in lattice units is $a_0m_{j,x}=\eta f_{j,x}$.
We denote by $F$ the diagonal matrix of these $f_{j,x}$ in the site order $j+\nt x$ of Sec.~\ref{sec:localmass}.
\\

\noindent
To isolate this wave, start with the two real spin components $v_1,v_2$ of Eq.~\eqref{eq:masslesssite} and form $w_\pm=v_1\pm\iu v_2$.
On real inputs, $w_-=\overline{w_+}$, and the massive operator sends $w_+$ to $\eta F w_+ +\mathcal K w_-$ and $w_-$ to $\overline{\mathcal K}w_+ +\eta Fw_-$.
To calculate the determinant of this real matrix, we allow complex coordinates and use $(w_+,w_-)$ as a new basis of its complexified spin space.
The change of basis is invertible because $v_1=(w_++w_-)/2$ and $v_2=(w_+-w_-)/(2\iu)$.
In this basis, the diagonal blocks contain the mass, and the off-diagonal blocks contain the differences $\mathcal K$ and $\overline{\mathcal K}$.
Exchanging the two groups of input columns moves $N_{\rm site}$ columns past $N_{\rm site}$ others, giving permutation sign $(-1)^{N_{\rm site}^2}=1$ since $N_{\rm site}=\nt N_1$ is even.
The dimensionless one-flavor operator $\mathcal D(\eta F)$ therefore has the same determinant as
\begin{equation}
\mathcal H(\eta)=
\begin{pmatrix}\mathcal K&\eta F\\ \eta F&\overline{\mathcal K}\end{pmatrix}.
\label{eq:masswaveblocks}
\end{equation}
The column exchange serves here to compute the determinant, so the following mode decomposition refers to the displayed matrix $\mathcal H(\eta)$.
At $\eta=0$, the upper block has normalized null wave $v_*(j,x)=\exp[\iu(q_{*,0}j+q_{*,1}x)]/\sqrt{N_{\rm site}}$, and the lower block has its complex conjugate $\overline v_*$.
The mass connects these two waves through the amplitude
\begin{equation}
b_* = v_*^\dagger F\overline v_*
=\frac{1}{N_{\rm site}}\sum_{j=0}^{\nt-1}\sum_{x=0}^{N_1-1}
f_{j,x}\exp[-2\iu(q_{*,0}j+q_{*,1}x)] .
\label{eq:masswaveamp}
\end{equation}
Both factors in this matrix element carry the conjugated wave phase, one from the row $v_*^\dagger$ and the other from the column $\overline v_*$.
The phases multiply, so $b_*$ selects the Fourier component of the mass profile at momentum $2q_*$.
The squared wave phase is periodic in time because $\exp(-2\iu q_{*,0}\nt)=1$, as required for a component of the site mass.
The null wave of $\mathcal K$ and its conjugate in the lower block account for the two real directions associated with a single complex zero mode of the site matrix.
\\

\noindent
In the wave basis, place the two null waves first and all remaining waves after them.
The first two rows and columns of $\mathcal H(0)$ vanish, and the remaining diagonal block has determinant $|Z_*|^2$.
To obtain a term of order $\eta^2$ in the determinant, each of the two null rows must use one mass entry, and these entries must also fill both null columns.
Sending either row to another column would require at least one further mass entry to fill the missing null column.
The two-by-two block on the null waves has zero diagonal and off-diagonal entries $\eta b_*$ and $\eta\overline b_*$, so its determinant is $-\eta^2|b_*|^2$.
Multiplying one of the two coordinate groups by $-1$ on both input and output changes $\mathcal H(\eta)$ to $\mathcal H(-\eta)$, so the full determinant has only even powers of $\eta$.
We obtain
\begin{equation}
\det\mathcal D(\eta F)=-\eta^2|Z_*|^2|b_*|^2+O(\eta^4),
\qquad \eta\to0,\quad\eta\in\mathbb R .
\label{eq:masswavesign}
\end{equation}
The remainder is bounded by a constant times $|\eta|^4$ at fixed grid and profile.
Whenever $b_*\ne0$, every sufficiently small nonzero $\eta$ gives a negative determinant.
When $b_*=0$, the first possible term has degree four and comes from propagation through intermediate waves.
\\

\noindent
On the eight-site grid at full spatial hopping, the phase in Eq.~\eqref{eq:masswaveamp} is $(-1)^{j+x}$ and Eq.~\eqref{eq:eightminor} gives $|Z_*|^2/8^2=160$.
Writing $f_{\rm alt}$ for the alternating sum of the profile on this grid, Eq.~\eqref{eq:masswavesign} becomes
\begin{align}
f_{\rm alt}&=\sum_{j=0}^{1}\sum_{x=0}^{3}(-1)^{j+x}f_{j,x},\nonumber\\
\det\mathcal D(\eta F)&=-160\eta^2f_{\rm alt}^2+O(\eta^4),
\qquad \eta\to0,\quad\eta\in\mathbb R .
\label{eq:massalternating}
\end{align}
Across the four spatial sites of the first time slice, the signs in $f_{\rm alt}$ are $+,-,+,-$, and on the second slice all four signs are reversed.
If the sites are colored like a checkerboard, this alternating sum is the total profile on one color minus the total on the other.
Adding equally to the two colors cancels the direct coupling of the zero wave to its conjugate.
Unequal totals on the two colors therefore give negative weight at sufficiently small nonzero mass amplitude.
For equal totals, Appendix~\ref{sec:balanced} shows that every fixed nonzero profile on this grid has a positive fourth-order term.
The same sign rule holds for either hopping orientation on each axis on every grid with two time sites and a multiple of four spatial sites, at zero chemical potential and equal spacings and hopping strengths.
\\

\noindent
When masses are placed at just two sites, the full determinant can be found at any amplitude.
Keep the hopping matrix uniform with the single zero mode described above, and label the two sites $p$ and $r$.
Their coordinates are $(j_p,x_p)$ and $(j_r,x_r)$, with $0\leq j_p,j_r<\nt$ and $0\leq x_p,x_r<N_1$.
Put dimensionless masses $\eta u$ and $\eta v$ at these sites, respectively, with $u,v$ fixed and real.
In Eq.~\eqref{eq:masswaveamp}, only the two terms from $p$ and $r$ survive.
Their relative phase angle is $\theta=2q_{*,0}(j_r-j_p)+2q_{*,1}(x_r-x_p)$ modulo $2\pi$.
Taking the squared modulus gives $N_{\rm site}^2|b_*|^2=|u+v\exp(-\iu\theta)|^2=u^2+v^2+2uv\cos\theta$.
\\

\noindent
Each site mass occurs on two spin diagonals of the real Dirac matrix, so its determinant is a polynomial of degree at most four in $\eta$.
The constant term vanishes because the massless operator is singular, and changing the sign of $\eta$ leaves the determinant unchanged by Eq.~\eqref{eq:masswaveblocks}.
The quadratic coefficient is therefore the one in Eq.~\eqref{eq:masswavesign}, and the only remaining coefficient comes from selecting all four mass entries.
This selection contributes $u^2v^2$ times the massless determinant with both sites removed from both spins.
Let $\mathcal K_{\widehat{\{p,r\}}}$ denote the site matrix with rows and columns $p,r$ deleted.
Since the remaining $N_{\rm site}-2$ sites are even in number, Eq.~\eqref{eq:masslessfactor} gives a nonnegative squared modulus for that determinant.
Denote the full Dirac matrix with masses $u,v$ at $p,r$ and zero mass elsewhere by $\mathcal D_{\{p,r\}}(u,v)$.
Setting $\eta=1$ gives its determinant at any real $u,v$,
\begin{equation}
\det\mathcal D_{\{p,r\}}(u,v)
=-\frac{|Z_*|^2}{N_{\rm site}^{\,2}}
\bigl(u^2+v^2+2uv\cos\theta\bigr)
+u^2v^2\left|\det\mathcal K_{\widehat{\{p,r\}}}\right|^2 .
\label{eq:twositephase}
\end{equation}
The relative wave phase on the massive sites fixes the magnitude of the nonpositive quadratic term.
When the two contributions to $b_*$ cancel, only the fourth-order term remains, so nonzero masses give strictly positive weight precisely when the deleted determinant is nonzero.
\\

\noindent
For the eight-site example, place $u$ and $v$ on the neighboring time sites $(j,x)=(0,0)$ and $(1,0)$ and leave the other six sites massless.
For forward hopping, $q_*=(\pi/2,3\pi/2)$ gives $\theta=\pi$, so the squared wave amplitude in Eq.~\eqref{eq:twositephase} is proportional to $(u-v)^2$.
With $|Z_*|^2/N_{\rm site}^2=160$, the quadratic term is $-160(u-v)^2$.
The fourth-order coefficient comes from the six sites outside that spatial column.
\\

\noindent
Removing spatial column $x=0$ opens the spatial circle into a chain of three columns.
For forward differences, the remaining site matrix couples each column only to itself and the next column, so it is block triangular.
Its three identical time blocks are $T-(1+\iu)\id$, with $T$ from Eq.~\eqref{eq:two}, and each has determinant $1+(1+\iu)^2=1+2\iu$.
For orientations $\epsilon_0,\epsilon_1\in\{-1,1\}$, $T^{-1}=-T$ on the two-site time circle, so the diagonal time block becomes $T-(\epsilon_0+\iu\epsilon_1)\id$ and its determinant becomes $1+2\iu\epsilon_0\epsilon_1$.
The squared modulus of the three-block product is therefore $5^3=125$ in every orientation.
The zero wave can move under orientation reversal. However, its doubled components are still $\pi$ modulo $2\pi$ and the squared modulus of $Z_*$ is unchanged, as in Sec.~\ref{sec:eight}.
At full spatial hopping and $\mu=0$, the exact result for all four choices is
\begin{equation}
\boxed{\displaystyle
\det\mathcal D(u,v)=125u^2v^2-160(u-v)^2 ,
\qquad \nt=2,\quad N_1=4 .}
\label{eq:twomasses}
\end{equation}
With $v=0$, this recovers the negative weight for one nonzero mass.
With $v=u\ne0$, the quadratic term vanishes and the weight is $125u^4>0$.
\\

\noindent
How much mass can be moved from one time slice to the other before the sign changes?
With real $u,v$, Eq.~\eqref{eq:twomasses} gives positive weight precisely when $|u-v|<5|uv|/(4\sqrt2)$, since both sides are the nonnegative square roots of the competing terms after division by $160$.
Equality gives zero, and reversing the inequality gives negative weight.
For example, along $v=2u$, the determinant is $u^2(500u^2-160)$, and changes sign at $|u|=2\sqrt2/5$ away from the origin.
\\

\noindent
For nonnegative masses with a prescribed sum $U=u+v>0$, define the fractional imbalance $\rho=|u-v|/U$, where $0\leq\rho\leq1$.
Equal sharing gives $\rho=0$, and placing everything on one slice gives $\rho=1$.
Substituting $uv=U^2(1-\rho^2)/4$ in the sign condition gives $5U(1-\rho^2)>16\sqrt2\,\rho$ for positive weight.
The left side decreases, and the right side increases on this interval, so there is exactly one crossing.
Solving the quadratic at equality and rationalizing the root gives
\begin{equation}
\rho_{\rm c}(U)=\frac{5U}{\sqrt{25U^2+128}+8\sqrt2},\qquad
\begin{cases}
\det\mathcal D(u,v)>0 & 0\leq\rho<\rho_{\rm c}(U),\\
\det\mathcal D(u,v)=0 & \rho=\rho_{\rm c}(U),\\
\det\mathcal D(u,v)<0 & \rho_{\rm c}(U)<\rho\leq1 .
\end{cases}
\label{eq:eightimbalance}
\end{equation}
For $U=1$, the crossing is at $\rho_{\rm c}\simeq0.211$, so positive weight requires each slice to carry between about $39.4\%$ and $60.6\%$ of the total.
As $U$ tends to zero from above, the ratio $\rho_{\rm c}(U)/U$ tends to $5/(16\sqrt2)$.
Thus, an arbitrarily weak addition can have either sign, and the relative tolerance for unequal sharing shrinks with the total mass.
\\

\noindent
Both signs are also possible when all eight site masses are strictly positive, and their sum is the same prescribed $U>0$.
Start with all the mass on one site, giving $-160U^2$, or share it equally between the two time sites of that column, giving $125U^4/16$.
For either allocation, write $x_p$ for the mass in lattice units at site $p=0,\ldots,7$ and replace it by $(1-\tau)x_p+\tau U/8$ with $0<\tau<1$.
This operation keeps the total equal to $U$ and gives every site at least $\tau U/8$.
The determinant is a polynomial in the eight masses, so both strict signs persist for sufficiently small $\tau$ at each fixed $U$.
The argument holds for all four hopping orientations at zero chemical potential because Eq.~\eqref{eq:twomasses} holds for each orientation.
On the even time chain at zero chemical potential, Sec.~\ref{sec:fixedtotal} instead gives a minimum total of two to reach the first zero.
\\

\noindent
The relative phase can also be changed by moving a mass while keeping its value fixed.
On the same forward eight-site grid, put equal dimensionless masses $u$ at $(0,0)$ and $(0,2)$, two spatial steps apart.
Both sites have even $j+x$, so their wave phases add and Eq.~\eqref{eq:massalternating} gives a determinant $-160(2u)^2+O(u^4)=-640u^2+O(u^4)$ as real $u$ tends to zero.
This placement gives negative weight for sufficiently small nonzero $u$.
Putting the second mass at $(1,0)$ instead reverses its wave phase, cancels the quadratic term, and gives the exact positive weight $125u^4$ from Eq.~\eqref{eq:twomasses} for every nonzero $u$.
\\

\noindent
On larger grids, more than one independent wave can have zero eigenvalue before the mass is added.
If a combination of zero waves vanishes at every site carrying mass, it survives at any mass amplitude, as shown in Appendix~\ref{sec:multizero}.
A mass variation can also couple one pair of waves directly while a second pair communicates only through intermediate waves.
On the forward $12\times12$ grid with equal spacings $a$, equal hopping strengths, and $\exp(-a\mu)=2\sin(\pi/12)$, a sufficiently small positive uniform mass gives positive weight.
At sites $(j,x)$ with $0\leq j,x<12$, multiply that mass by $1+\delta\cos(\pi j/6-\pi x/3)$.
For every fixed $0<|\delta|<1$, all site masses are positive, yet the determinant is negative once the mean mass is sufficiently small.
Appendix~\ref{sec:positivemod} derives the threshold when the relative amplitude decreases together with the mean mass.

\subsection{Temporal Propagation and Chemical-Potential Zeros}\label{sec:return}
\noindent
Suppose the mass and hopping are specified everywhere on a two-dimensional grid, and we vary the chemical potential by the same amount at every site.
The weight can pass through zero only when some nonzero field solves the source-free equation on the whole grid.
On a single time chain, we followed one number for each spin and asked whether it returned with a minus sign after one trip around the circle.
With spatial hopping, the same construction advances all the field values on a spatial slice together.
The matrix that carries them around one complete trip is the return matrix, and a zero occurs when it takes some nonzero initial slice $v$ into $-v$.
Reduction to fewer time slices also occurs in winding expansions for Wilson fermions~\cite{Danzer:2008xs}.
Here, one temporal neighbor per row makes the next slice an explicit function of the preceding one.
\\

\noindent
Take $\nt\geq2$ even, use the two real spin matrices of Eq.~\eqref{eq:weakgamma}, and fix one time orientation $\epsilon\in\{-1,1\}$ throughout the grid.
Keep the real spatial hopping within each time slice and take all temporal link weights to be positive.
Let $h_{j,x}=\exp(-a_0\mu_{j,x})$ denote the prescribed forward weight at time $j=0,\ldots,\nt-1$ and space site $x=0,\ldots,N_1-1$.
Starting at time zero, visit the slices in the direction of the hop and denote their field vectors by $v_\ell=\psi_{\epsilon\ell}$ for $\ell=0,\ldots,\nt$, using the antiperiodic extension $\psi_{j+\nt}=-\psi_j$ on integer $j$.
Thus, each $v_\ell$ has $d_{\rm sl}=2N_1$ entries, and the last value satisfies $v_{\nt}=-v_0$.
For backward hopping, this ordering permutes the stored slices. It multiplies the appropriate ones by $-1$ on both input and output, leaving the determinant unchanged.
\\

\noindent
Let $B_\ell$ be the dimensionless real matrix of terms acting within slice $\ell$, including the mass, the on-site part of the time derivative, and the spatial difference.
At physical time $j=\epsilon\ell\bmod\nt$, define $w_{\ell,x}=h_{j,x}$ for $\epsilon=1$ and $w_{\ell,x}=1/h_{(j-1)\bmod\nt,x}$ for $\epsilon=-1$.
The matrix $C_\ell$ multiplying the next slice acts at each spatial site $x$ by the two-by-two block $\epsilon w_{\ell,x}\gamma_0$.
Each $C_\ell$ is invertible because its link weights are positive and $\gamma_0^2=\id$.
With the temporal links held fixed, a zero of the determinant requires a nonzero solution of the homogeneous field equation $\mathcal Dv=0$.
In this ordering, one row and its update for the next slice are
\begin{align}
(\mathcal D v)_\ell&=B_\ell v_\ell+C_\ell v_{\ell+1},
&R_\ell&=-C_\ell^{-1}B_\ell,\qquad 0\leq\ell<\nt,\nonumber\\
(\mathcal D v)_\ell=0&\ \Longrightarrow\ v_{\ell+1}=R_\ell v_\ell,
&v_{\nt}&=\mathcal T v_0,\qquad
\mathcal T=R_{\nt-1}\cdots R_1R_0 .
\label{eq:returnmap}
\end{align}
The last equality for $v_{\nt}$ follows when the homogeneous equation is propagated through every slice.
The product $\mathcal T$ maps the initial slice to the field obtained after one full circuit.
Antiperiodicity therefore permits a nonzero solution precisely when $\mathcal T$ has eigenvalue $-1$.
\\

\noindent
The same elimination gives the magnitude and sign of the determinant, including when one of the matrices $R_\ell$ is singular.
Multiply row $\ell$ by $C_\ell^{-1}$, so its output is $y_\ell=v_{\ell+1}-R_\ell v_\ell$ for $0\leq\ell<\nt-1$.
Use $v_0,y_0,\ldots,y_{\nt-2}$ as input coordinates in place of the original slices.
This triangular change has identity diagonal blocks because each new $y_\ell$ contains $v_{\ell+1}$ with coefficient one.
Solving successively for the slices in the last output $y_{\nt-1}=-v_0-R_{\nt-1}v_{\nt-1}$ leaves coefficient $-(\id+\mathcal T)$ on $v_0$.
The other contributions are linear combinations of the earlier outputs and can be removed by row subtraction.
Moving the final block of rows to the front and removing its overall minus sign both cost sign $+1$ because $d_{\rm sl}$ is even.
Restoring the factors $\det C_\ell$ gives
\begin{align}
\det\mathcal D&=K_{\rm hop}\det(\id+\mathcal T),\nonumber\\
K_{\rm hop}&=\prod_{\ell=0}^{\nt-1}\det C_\ell
=\prod_{\ell=0}^{\nt-1}\prod_{x=0}^{N_1-1} w_{\ell,x}^{\,2}>0 .
\label{eq:returndet}
\end{align}
In the last step, each site contributes $\det(\epsilon w_{\ell,x}\gamma_0)=-w_{\ell,x}^2$ and the total number $\nt N_1$ of sites is even.
\\

\noindent
Now add the same real chemical potential $\delta\mu$ to every prescribed $\mu_{j,x}$, holding the masses and spatial hopping fixed.
Write $\mathcal D(\delta\mu)$ for the shifted operator and $\mathcal T_0,K_{\rm hop}^{(0)}$ for the product and prefactor at $\delta\mu=0$.
Each $C_\ell$ gains the scalar factor $\exp(-\epsilon a_0\delta\mu)$, while $B_\ell$ stays fixed.
Each $R_\ell$ therefore gains the inverse factor, so over the time circumference $L=a_0\nt$ the product becomes $\mathcal T_0/z$, with $z=\exp(-\epsilon L\delta\mu)>0$.
The prefactor gains $z^{d_{\rm sl}}$, and moving this scalar power inside the determinant gives
\begin{equation}
\boxed{\displaystyle
\det\mathcal D(\delta\mu)
=K_{\rm hop}^{(0)}\,\det(z\id+\mathcal T_0),\qquad
z=\exp(-\epsilon L\delta\mu).}
\label{eq:returnshift}
\end{equation}
As $\delta\mu$ ranges over the real line, $z$ takes every positive value.
Thus, one real matrix of size $2N_1$ determines the sign for all uniform shifts of this particular background.
\\

\noindent
On one isolated chain with forward hopping, we can read the two return factors directly from Eq.~\eqref{eq:zerowalk}.
In spin sector $s$, a step contributes $(1-g_sa_0m_j)/h_j$, so the two factors for a complete circuit are $P_-/\mathcal W$ and $P_+/\mathcal W$ in the notation of Sec.~\ref{sec:profiles}.
The prefactor for that chain is $\mathcal W^2$, and Eq.~\eqref{eq:returnshift} gives $(P_-+z\mathcal W)(P_++z\mathcal W)$.
The uniform shift has multiplied the weight of a winding path by $z$.
With spatial hopping, the return factors describe field patterns spread over several chains.
\\

\noindent
For an eigenvalue $\lambda$ of $\mathcal T_0$, the corresponding factor in Eq.~\eqref{eq:returnshift} is $z+\lambda$.
Since $\mathcal T_0$ is real, a nonreal eigenvalue and its conjugate contribute $|z+\lambda|^2>0$.
A real eigenvalue contributes zero at $\lambda=-z$ and a negative factor for $\lambda<-z$.
In the absence of a zero, the determinant is therefore negative exactly when the number of real eigenvalues below $-z$, counted with their multiplicities as polynomial roots, is odd.
It is strictly positive for every real uniform shift precisely when $\mathcal T_0$ has no negative real eigenvalue.
Nonnegativity for every shift also allows negative real eigenvalues if each distinct one has even multiplicity, since the polynomial starts positive at large $z$ and changes sign only at a root of odd multiplicity.
For a pattern repeated in the two time halves, $\mathcal T_0=V^2$ with $V=R_{\nt/2-1}\cdots R_0$ real.
The product $(V+\iu\sqrt z\,\id)(V-\iu\sqrt z\,\id)=V^2+z\id$ gives a squared modulus for the determinant, which proves nonnegativity for two identical halves.
\\

\noindent
The same matrix tells us the distance in chemical potential from a given background to the nearest zero.
For each distinct negative real eigenvalue $\lambda$ of $\mathcal T_0$, the zero condition in Eq.~\eqref{eq:returnshift} is $\exp(-\epsilon L\delta\mu)=-\lambda$.
Taking the real logarithm gives the shift $\delta\mu_\lambda=-\ln(-\lambda)/(\epsilon L)$, which has units of inverse length.
The smallest $|\ln(-\lambda)|/L$ among these eigenvalues is the distance to a zero, with distance zero when $\lambda=-1$ and infinite distance when there is no negative real eigenvalue.
To locate an actual sign reversal, one takes only roots of odd multiplicity, since an even power touches zero with the same sign on both sides.
\\

\noindent
A grid with two time sites and two space sites illustrates a finite interval of negative weight.
Use forward differences, equal spacings $a_0=a_1$, unit link weights before the uniform shift, and spatial strength $\xi=1/2$.
Set the dimensionless mass to $\widehat m_0=0$ on the first time slice and $\widehat m_1=3$ on the second, constant in space on each slice.
The two allowed spatial waves have $q_1=0,\pi$ and spatial differences $(\exp(\iu q_1)-1)/2=0,-1$, respectively.
At unit temporal links, the eigenvalues for one circuit are $-2,4$ on the constant spatial wave and $-\sqrt{14},\sqrt{14}$ on the alternating wave.
Appendix~\ref{sec:repeated} obtains these values by multiplying the two slice matrices.
Each eigenvalue $\lambda$ gives a factor $z+\lambda$ in Eq.~\eqref{eq:returnshift}.
Since $K_{\rm hop}^{(0)}=1$, the full result is
\begin{equation}
\det\mathcal D(\delta\mu)=(z-2)(z+4)(z^2-14),\qquad
z=\exp(-2a_0\delta\mu) .
\label{eq:foursign}
\end{equation}
At zero shift, $z=1$ and the two spatial waves contribute $(-1)(5)=-5$ and $1-14=-13$, so their product is $65$.
As $z$ increases past $2$, the constant wave becomes positive, while the alternating wave still contributes a negative factor.
Only for $2<z<\sqrt{14}$ is the total weight negative, and it vanishes at both endpoints.
Above $\sqrt{14}$, both factors are positive.
Since $\delta\mu=-\ln(z)/(2a_0)$ decreases as $z$ increases, the negative interval in physical units is $-\ln(14)/(4a_0)<\delta\mu<-\ln(2)/(2a_0)$.
At $z=3$, for example, the same four sites with the same masses give weight $-35$.
\\

\noindent
Repeating these two time slices lengthens the time circle at fixed lattice spacing.
For an even number of copies, the circle consists of two identical halves, so its determinant is nonnegative.
For this four-site pattern, every odd number of copies has the same negative interval in the physical chemical potential as a single copy.
Appendix~\ref{sec:repeated} derives the result for repeated patterns, and Appendix~\ref{sec:slicemagnitudes} shows how exact magnitudes at several chemical potentials determine the signed weight.

\subsection{Refinement at Fixed Physical Volume}\label{sec:spaceuniform}
\noindent
The eight-site construction redistributes mass on a fixed-size grid.
For a continuum limit, we prescribe a physical mass and source and reduce both spacings while keeping the physical lengths fixed.
A fixed total in lattice units by itself places no bound on how large the physical mass can become at an individual site in this operation.
We now consider bounded physical masses and temporal sources that vary with time and have the same value at every spatial site of a given slice.
\\

\noindent
For uniform hopping at fixed spacings, a different bound allows the mass to vary in space as well as time.
As the momenta vary, the temporal and spatial sides of the massless zero condition trace two circles in the complex plane.
When the circles are separated, the determinant stays positive if the absolute value of every site mass in lattice units is smaller than the distance between them, as Appendix~\ref{sec:realgap} shows.
At fixed physical chemical potential and fixed positive relative spatial hopping strength, the circles intersect on sufficiently fine grids, so this bound alone does not decide the refinement question.
\\

\noindent
With uniform spatial hopping, the spatial waves are independent even though time-dependent masses mix different time momenta.
Each pair of opposite spatial waves contributes a squared magnitude to the determinant.
Only a wave that is constant in space or alternates in sign at each spatial step can coincide with its opposite.
On a sufficiently fine grid, bounded physical masses are small in lattice units. At the same time, the alternating wave retains a finite separation from zero in those units at fixed positive relative hopping strength.
The following derivation uses this separation and the exact result for the constant wave to exclude negative weight.
\\

\noindent
Take an even number $\nt\geq2$ of time slices, $N_1\geq2$ periodic spatial sites, and a dimensionless spatial hopping coefficient $\kappa=\xi a_0/a_1>0$.
At every spatial site on time slice $j=0,\ldots,\nt-1$, use the same real mass $m_j$ and the same positive forward time link $h_j=\exp(-a_0\mu_j)$.
Let $\epsilon_0,\epsilon_1\in\{-1,1\}$ denote the time and space orientations, respectively, and put $u_j=a_0m_j$.
The link profile enters the determinant only through its product, even with this spatial hopping.
Indeed, set $\bar\mu=\nt^{-1}\sum_{j=0}^{\nt-1}\mu_j$ and $\bar h=\exp(-a_0\bar\mu)$, and choose positive factors $\alpha_0=1$ and $\alpha_{j+1}=\bar h \alpha_j/h_j$ for $0\leq j<\nt$.
Multiplying the recursion factors gives $\alpha_{\nt}/\alpha_0=\bar h^{\nt}/\prod_{j=0}^{\nt-1}h_j=1$.
Thus, a change of basis that multiplies every spin and space component at time $j$ by $\alpha_j$ preserves the closing boundary condition.
In this basis, the forward link is $h_j\alpha_{j+1}/\alpha_j=\bar h$, the backward link is $h_{j-1}^{-1}\alpha_{j-1}/\alpha_j=\bar h^{-1}$ with indices taken modulo $\nt$, and terms within a time slice stay fixed.
Thus, we can compute the determinant with temporal link magnitude $h_{\epsilon_0}=\exp(-\epsilon_0 a_0\bar\mu)$ in the direction of the hop.
\\

\noindent
For spatial momentum $q=2\pi k/N_1$ with $0\leq k<N_1$, let $\mathcal D(q)$ denote the dimensionless matrix acting on the two spin components at all time slices of that wave.
The spatial difference multiplies this wave by $b(q)=\epsilon_1\kappa[\exp(\iu\epsilon_1q)-1]$, the coefficient of $\gamma_1$.
The spin matrices of Eq.~\eqref{eq:weakgamma}, the time links, and the masses are real, so $\mathcal D(-q)=\overline{\mathcal D(q)}$.
Pairing opposite momenta gives
\begin{align}
\det\mathcal D&=\det\mathcal D(0)\,E_{N_1}
\prod_{k=1}^{\lfloor(N_1-1)/2\rfloor}
\big|\det\mathcal D(2\pi k/N_1)\big|^2,\nonumber\\
E_{N_1}&=\begin{cases}
1,& N_1\ \text{odd},\\
\det\mathcal D(\pi),&N_1\ \text{even}.
\end{cases}
\label{eq:spacepair}
\end{align}
The constant spatial wave has $b(0)=0$, so its matrix is the time-chain matrix of Sec.~\ref{sec:profiles}.
When $u_{\max}=\max_{0\leq j<\nt}|u_j|\leq1$, both mass products $\prod_{j=0}^{\nt-1}(1\pm u_j)$ are nonnegative, and the strictly positive winding term makes $\det\mathcal D(0)>0$ for either time orientation.
On an odd spatial grid, this already establishes nonnegative weight at any real temporal source.
\\

\noindent
An even spatial grid also supports the wave that changes sign at every step in space, with $q=\pi$ and $b(\pi)=-2\epsilon_1\kappa$.
First, set the mass to zero and use the constant temporal link obtained above.
In the real spin representation of Eq.~\eqref{eq:masslesssite}, the kinetic operator on this wave acts as complex conjugation followed by a time matrix whose Fourier symbols are
\begin{align}
z_\pi(q_{0,k})&=\epsilon_0[h_{\epsilon_0}\exp(\iu\epsilon_0 q_{0,k})-1]-2\iu\epsilon_1\kappa,
&q_{0,k}&=(2k+1)\pi/\nt,\quad 0\leq k<\nt,\nonumber\\
|z_\pi(q_{0,k})|&\geq g_\pi, &
g_\pi&=\left|\sqrt{1+4\kappa^2}-h_{\epsilon_0}\right| .
\label{eq:spaceedgegap}
\end{align}
To see the bound, multiply the symbol by $\epsilon_0$ and take the distance from the point $1+2\iu\epsilon_0\epsilon_1\kappa$ to a point on the circle of radius $h_{\epsilon_0}$.
That distance is at least the difference of their distances from the origin in absolute value.
Complex conjugation preserves lengths, and the time waves are orthonormal, so the same $g_\pi$ bounds the smallest singular value from below.
For $g_\pi>0$, the massless determinant of this alternating spatial wave is strictly positive by Eq.~\eqref{eq:masslessfactor}, since $\nt$ is even.
\\

\noindent
Turning on the diagonal masses continuously changes the alternating-wave matrix by at most $u_{\max}$ in operator norm.
If $u_{\max}<g_\pi$, the smallest stretch at any fraction $0\leq\tau\leq1$ of the applied mass is at least $g_\pi-\tau u_{\max}>0$, so this real matrix stays invertible and its determinant stays positive.
Together with Eq.~\eqref{eq:spacepair}, this gives the sufficient condition
\begin{equation}
\left.
\begin{aligned}
&u_{\max}\leq1,\\[-1pt]
&N_1\ \text{odd}\quad\text{or}\quad u_{\max}<g_\pi
\end{aligned}
\right\}\quad\Longrightarrow\quad \det\mathcal D\geq0 .
\label{eq:spacefine}
\end{equation}
The bound ensures a nonnegative determinant because the constant and alternating spatial waves are under control and all other spatial momenta come in conjugate pairs.
One of those pairs can still have zero weight, as happens on the massless grid of Sec.~\ref{sec:higherpair}.
For refinement at fixed physical lengths $L_0=a_0\nt$ and $L_1=a_1N_1$, keep $\kappa>0$ fixed and take $a_0,a_1\to0^+$ through grids with even $\nt$.
For bounded physical profiles $m(t),\mu(t)$ sampled at $t=ja_0$, one has $u_{\max}\to0$ and $h_{\epsilon_0}\to1$, while $g_\pi\to\sqrt{1+4\kappa^2}-1>0$.
Hence, negative weight is excluded on every sufficiently fine grid for all four fixed hopping orientations, even if the mass changes sign in time.
\\

\noindent
For an example where refinement removes an actual negative sign, take equal physical time and space lengths $L>0$, equal spacings, and spatial hopping strength $\xi=1/2$.
Choose forward differences in both directions, the constant chemical potential $\mu=\ln(2)/L$, and the smooth positive mass
\begin{equation}
m(t)=\frac{5-3\cos(2\pi t/L)}{L},\qquad 0\leq t<L .
\label{eq:coarseprofile}
\end{equation}
On the $2\times2$ grid, $a_0=a_1=L/2$ gives the two dimensionless masses $u_0=1$, $u_1=4$ and the forward time link $h=\exp(-a_0\mu)=1/\sqrt2$.
The constant spatial wave contributes $21/4$ and the alternating wave contributes $-39/4$, giving the exact negative weight $-819/16$.
Appendix~\ref{app:refinement} obtains both factors by following the two spin components through the two time slices.
\\

\noindent
For this smooth mass profile, the return matrix of Sec.~\ref{sec:return} also determines the signs on the coarser grids.
With forward time hopping, the weights on the $2\times2$, $4\times4$, and $6\times6$ grids are negative, positive, and negative, respectively.
With backward time hopping, only the $6\times6$ grid in that sequence has negative weight.
For every even $N\geq8$, the constant and alternating spatial waves both have positive determinants and every other wave belongs to a conjugate pair, so the weight is nonnegative for all four hopping orientations.
Appendix~\ref{app:refinement} gives the wave products and the bound that establishes this threshold.
The proof uses the fact that masses and temporal links have the same value at every spatial site on a given slice.

\section{Monte Carlo Measurements on Time Chains}\label{sec:measure}
\noindent
On a uniform even time chain, the determinant of one flavor is positive and known exactly.
The simulation uses a fluctuating complex field to represent this weight, with the forward difference, mass $\mh=am$, and chemical potential $\muh=a\mu$ in lattice units.
The auxiliary field averages to zero, but the size of its fluctuations and their correlation between neighboring sites can both be measured.
At one site, its variance is the average squared magnitude of the field.
For two neighbors, we take the real part of one stored field times the complex conjugate of the other and average over all starting sites.
The pair joining the last and first stored sites has a covariance with the opposite sign because of the time boundary, an effect visible in the plots at different chain lengths.

\subsection{Gaussian Measure and Sampling Parameters}\label{sec:measurepar}
\noindent
Define the dimensionless Dirac matrix $M=aB_\mu$, with $\mathcal N=2\nt$ rows.
Let $A=MM^\dagger$, where the dagger denotes conjugate transpose, and let $Q=A^{1/2}$ denote its positive Hermitian square root.
For even $\nt$ in one dimension, Eq.~\eqref{eq:strictmu} makes $M$ invertible, so every eigenvalue of $A$ and of $Q$ is positive.
Their determinants satisfy $\det Q=\sqrt{\det A}=|\det M|=\det M$.
\\

\noindent
To see why the square root matters, take one wave with dimensionless eigenvalue $\lambda$.
Its contribution to $MM^\dagger$ is $|\lambda|^2$ on this uniform chain, so taking the positive square root gives $|\lambda|$ for that wave.
Multiplying over the waves gives exactly the magnitude of one fermion determinant.
For a matrix and an independent flavor with the conjugate weight, the product would be $\det A=|\det M|^2$.
For the positive one-flavor chain of Sec.~\ref{sec:uniformmu}, one factor $\det Q=|\det M|$ gives precisely the required weight.
For the two-site mass profile with $\det M=-5$ in Sec.~\ref{sec:profiles}, the square root instead gives the positive normalization $5$.
Sec.~\ref{sec:windrecover} shows how exact normalizations at several winding weights determine which sign belongs to this fixed mass profile.
\\

\noindent
The physical response in Sec.~\ref{sec:pointsource} uses $M^{-1}$. In contrast, the simulation uses the positive matrix $Q$, so we first ask how the two are related.
Set $U=Q^{-1}M$ and multiply it by its conjugate transpose.
Because $MM^\dagger=Q^2$, we have $UU^\dagger=\id$, so $U$ is unitary, meaning it preserves the length of every vector.
Factoring $M$ into a positive matrix and a unitary matrix in this order is called its left polar decomposition.
It gives
\begin{equation}
M=QU,\qquad
M^{-1}=U^\dagger Q^{-1},\qquad
\det U=\frac{\det M}{|\det M|}.
\label{eq:polarresponse}
\end{equation}
On a uniform chain, a wave with Dirac eigenvalue $\lambda$ has $Q$ eigenvalue $|\lambda|$ and $U$ eigenvalue $\lambda/|\lambda|$.
Applying $Q^{-1}$ divides its amplitude by $|\lambda|$, while the additional action of $U^\dagger$ restores the phase needed for the physical response $1/\lambda$.
For a real invertible matrix, $\det U$ is its determinant sign, which is $-1$ in the two-site mass example of Sec.~\ref{sec:pointsource}.
\\

\noindent
A pseudofermion $\phi$ is a complex commuting vector with one entry for each spin and time site.
Diagonalizing $Q$ reduces its Gaussian integral to $\mathcal N$ ordinary complex integrals, each with variance equal to one eigenvalue of $Q$.
With $\dd^2 z=\dd\operatorname{Re}z\,\dd\operatorname{Im}z$ the plane measure for a complex variable $z$, this gives
\begin{equation}
\int_{\mathbb C^{\mathcal N}}
\left(\prod_{u=1}^{\mathcal N}\frac{\dd^2\phi_u}{\pi}\right)
\exp(-\phi^\dagger Q^{-1}\phi)=\det Q,\qquad
\langle\phi\phi^\dagger\rangle=Q .
\label{eq:gauss}
\end{equation}
Angle brackets denote the average with the normalized Gaussian weight.
A Fourier mode of dimensionless Dirac eigenvalue $\lambda$ contributes $|\lambda|$ to this covariance on a uniform chain.
For a specified pair of stored sites, the average of their field product is one covariance entry.
The plotted point averages over all starting sites, including pairs that cross the boundary and have the opposite covariance, as Eq.~\eqref{eq:covwrap} shows.
During each run, the mass and hopping are fixed, and successive configurations give different values of the auxiliary field.
The determinant sets the integral over those configurations, while the measured variance records how much the field fluctuates under the normalized probability distribution.
\\

\noindent
One complex integration variable suffices to see why the normalization and the variance are both set by the same number.
Let $\omega>0$ be one eigenvalue of $Q$ and write its field coordinate as $z=\rho\exp(\iu\theta)$ with $0\leq\rho<\infty$ and $0\leq\theta<2\pi$.
The substitution $v=\rho^2/\omega$ in the radial integral gives
\begin{equation}
\int_{\mathbb C}\frac{\dd^2z}{\pi}\exp(-|z|^2/\omega)=\omega,\qquad
\int_{\mathbb C}\frac{\dd^2z}{\pi}|z|^2\exp(-|z|^2/\omega)=\omega^2 .
\label{eq:onegauss}
\end{equation}
The two radial integrals reduce to $\int_0^\infty\exp(-v)\dd v=1$ and $\int_0^\infty v\exp(-v)\dd v=1$, respectively.
Dividing the second result by the first gives the variance $\omega$, and uniform angular integration makes the mean of $z$ zero.
Different eigenmodes have independent angles, so their cross correlations vanish.
Returning to the site basis then gives the full covariance in Eq.~\eqref{eq:gauss}.
\\

\noindent
A field pattern that the Dirac matrix almost annihilates gives a particularly clear distinction between the two observables.
Let $\sigma>0$ be a singular value of an invertible matrix $M$, and choose unit right and left vectors $v$ and $w$ satisfying $Mv=\sigma w$ and $M^\dagger w=\sigma v$.
Then $MM^\dagger w=\sigma^2w$, so the positive square root obeys $Qw=\sigma w$.
A fermion source pointing along $w$ gives the response $M^{-1}w=v/\sigma$, while the Gaussian in Eq.~\eqref{eq:gauss} gives $\langle|w^\dagger\phi|^2\rangle=w^\dagger Qw=\sigma$.
Thus, a small singular value amplifies the response to this fermion source and suppresses fluctuations of the corresponding auxiliary-field component.
\\

\noindent
For the two-site masses $(am_0,am_1)=(0,u)$ and unit forward links in Sec.~\ref{sec:pointsource}, the first-spin block is $M_1=\bigl(\begin{smallmatrix}-1&1\\-1&u-1\end{smallmatrix}\bigr)$.
At $u=2$, its two rows coincide, and its singular values are $2$ and $0$.
Write $\sigma_+(u)\geq\sigma_-(u)$ for its two singular values.
Their product is $|\det M_1|=|2-u|$, so on approaching $u=2$ through invertible matrices,
\begin{align}
\frac{\sigma_-(u)}{|u-2|}
&=\frac{1}{\sigma_+(u)}\longrightarrow\frac12,\nonumber\\
|u-2|\,\|M_1^{-1}\|_2&=\sigma_+(u)\longrightarrow2,
\qquad u\to2,\quad u\in\mathbb R\setminus\{2\} .
\label{eq:softresponse}
\end{align}
Here, $\sigma_+(u)$ tends to $2$ by continuity, and the largest amplification $\|M_1^{-1}\|_2$ of a unit source is $1/\sigma_-(u)$.
The second-spin determinant $2+u$ stays positive in this neighborhood, so the single-flavor weight $4-u^2$ changes sign at $u=2$.
The Gaussian normalization at a nearby invertible point gives $|4-u^2|$, while the sign of the fermion weight distinguishes the two sides.
\\

\noindent
Can a positive determinant stay fixed even as the physical response grows arbitrarily large?
On a massless two-site chain with forward hopping, choose positive link factors $h_0=c$ and $h_1=1/c$ with $c>0$.
Their product is one, so the determinant is $2$ for each spin and $4$ for the single flavor at every $c$.
The spin-one matrix has diagonal entries $-1$ and off-diagonal entries $c$ and $-1/c$, so its eigenvalues obey $(\lambda+1)^2+1=0$ and stay fixed at $-1+\iu$ and $-1-\iu$.
The sizes of its fluctuations, however, depend on how the same winding weight is distributed between the two links.
\\

\noindent
Let $\omega_+\geq\omega_->0$ be the two singular values of this spin block, which give the variances along the two orthonormal directions that diagonalize its auxiliary-field covariance.
Their product is $|\det M_1|=2$, and their squared sum is the trace of $M_1M_1^\dagger$, equal to $2+c^2+c^{-2}$.
Adding or subtracting $2\omega_+\omega_-=4$ gives the squares of $\omega_++\omega_-$ and $\omega_+-\omega_-$.
Taking the nonnegative roots and solving for the two variances gives
\begin{equation}
\omega_\pm(c)=
\frac{\sqrt{(c-c^{-1})^2+8}\ \pm\,|c-c^{-1}|}{2},
\qquad \omega_+(c)\omega_-(c)=2,\quad c>0 .
\label{eq:reciprocalvariances}
\end{equation}
With equal links $c=1$, both variances are $\sqrt2$.
For $c=2$, the same determinant gives unequal variances $(\sqrt{41}+3)/4$ and $(\sqrt{41}-3)/4$.
As $c$ tends to infinity through positive values, $\omega_+/c$ tends to one and $c\omega_-$ tends to two, so the largest response to a unit fermion source, $1/\omega_-$, grows like $c/2$.
Thus, a fixed determinant gives no upper bound on that response when the individual link strengths are free to vary.
\\

\noindent
Hybrid Monte Carlo (HMC) proposes a new auxiliary field by evolving it in an artificial time with a freshly drawn complex momentum $\pi_\phi$.
In the normalization used here, the equations of motion are
\begin{equation}
H=\pi_\phi^\dagger\pi_\phi+\phi^\dagger Q^{-1}\phi,\qquad
\dot\phi=\pi_\phi,\qquad \dot\pi_\phi=-Q^{-1}\phi .
\label{eq:hmc}
\end{equation}
A dot denotes a derivative with respect to fictitious time along an HMC trajectory.
After refreshing the momenta, the algorithm proposes a reversible, volume-preserving trajectory and accepts it with probability $\min\{1,\exp[-(H_{\rm end}-H_{\rm start})]\}$.
An application of the force in Eq.~\eqref{eq:hmc} requires the matrix function $Q^{-1}=A^{-1/2}$ acting on a vector.
\\

\noindent
The force in Eq.~\eqref{eq:hmc} can be obtained from ordinary real Hamilton equations.
Write $\phi=(x+\iu y)/\sqrt2$ and $\pi_\phi=(p_x+\iu p_y)/\sqrt2$, where $x,y,p_x,p_y$ are real vectors of length $\mathcal N$.
The site matrix $Q^{-1}$ is real symmetric because $A=MM^{\mathsf T}$ is real symmetric on this chain and its positive square root is defined in its real orthonormal eigenbasis.
Consequently, the Hamiltonian is the sum of $\tfrac12(p_x^{\mathsf T}p_x+x^{\mathsf T}Q^{-1}x)$ and the same expression with $x,p_x$ replaced by $y,p_y$.
The real equations $\dot x=p_x$ and $\dot p_x=-Q^{-1}x$, together with their $y$ counterparts, give the complex equations in Eq.~\eqref{eq:hmc}.
\\

\noindent
Each run began with $2^6=64$ thermalization sweeps, during which the field was updated before measurements began.
The reported run parameters were $2^{16}=65{,}536$ measurement sweeps and a measurement interval of $2^5=32$ sweeps.
The measurement-sweep count already accounts for this interval.
The runs used $\mh=0.5$, $\muh\in\{-\pi/8,0,\pi/8\}$, and $(\nt,N_{\rm steps})=(16,8),(16,16),(32,32)$.
Here, $N_{\rm steps}$ counts integration steps per trajectory, and the horizontal axis labeled $\mu$ in the figures denotes $\muh$.
At $\nt=16$, changing the number of integration steps changes the proposed trajectory. At the same time, Eq.~\eqref{eq:gauss} gives the same equilibrium prediction for both step counts.
\\

\noindent
For each observable, the plotted point is the arithmetic mean of its recorded values.
The plotted error bar is the naive standard error, the sample standard deviation divided by the square root of the number of recorded values.
Successive measurements in a Monte Carlo run can remain correlated because each update starts from the preceding configuration.
We estimated the autocorrelation time of the measured observables to assess how long those correlations persisted along the run.
That check supported using the naive standard errors at the chosen measurement interval.
The separation between sites in the correlation functions below refers to Euclidean time within a single field configuration.

\subsection{Fourier Prediction for Measured Correlations}\label{sec:cov}
\noindent
For spin $s$ and frequency $q_k$ in Eq.~\eqref{eq:mom1}, define $c_s=\mh-g_s$ and $h=\exp(-\muh)$.
The eigenvalue of $M$ is $c_s+g_s h\exp(\iu q_k)$.
Its modulus is the singular value of $M$ in this channel, or equivalently the eigenvalue of $Q$,
\begin{equation}
\omega_s(q_k)=|c_s+g_s h\exp(\iu q_k)|
=\sqrt{c_s^2+h^2+2c_sg_s h\cos q_k}.
\label{eq:omega}
\end{equation}
On an unwrapped time interval, the real part of the covariance at integer separation $\ell$ is the finite Fourier coefficient
\begin{equation}
C_s(\ell)=\frac{1}{\nt}\sum_{k=0}^{\nt-1}
\omega_s(q_k)\cos(\ell q_k),\qquad s=1,2 .
\label{eq:covraw}
\end{equation}
Conjugate momenta cancel the sine terms, and $\cos[(\ell+\nt)q_k]=-\cos(\ell q_k)$ implies $C_s(\ell+\nt)=-C_s(\ell)$.
\\

\noindent
To see which matrix entry is measured, take sites $j,j'=0,\ldots,\nt-1$ and spins $s,s'=1,2$.
Inserting the complete set of waves in Eq.~\eqref{eq:orthogonal} into the covariance gives
\begin{equation}
\langle\phi_{j,s}\phi_{j',s'}^*\rangle
=Q_{js,j's'}=\frac{\delta_{ss'}}{\nt}\sum_{k=0}^{\nt-1}
\omega_s(q_k)\exp[\iu q_k(j-j')] .
\label{eq:sitecov}
\end{equation}
The Kronecker delta equals one for equal spins and zero otherwise because the two spin blocks are independent.
For two sites separated by $\ell$, the real part selects the cosine in Eq.~\eqref{eq:covraw}.
A displacement across the stored interval changes its representative from $\ell$ to $\ell-\nt$ and reverses the sign of that coefficient.
\\

\noindent
The exact values in the plots are reproduced by averaging pairs of stored field entries with the second site taken modulo $\nt$.
For $0\leq\ell<\nt$, write this estimator and its expectation as
\begin{align}
\widehat{\mathcal O}^{\,ss}_\ell
&=\frac{1}{\nt}\sum_{j=0}^{\nt-1}
\operatorname{Re}\!\left[\phi_{j,s}^{*}
\phi_{(j+\ell)\bmod\nt,s}\right],
\nonumber\\
\mathcal O^{ss}_\ell
&=\langle\widehat{\mathcal O}^{\,ss}_\ell\rangle
=\frac{\nt-\ell}{\nt}C_s(\ell)
+\frac{\ell}{\nt}C_s(\ell-\nt)
=\left(1-\frac{2\ell}{\nt}\right)C_s(\ell).
\label{eq:covwrap}
\end{align}
There are $\nt-\ell$ pairs inside the stored interval and $\ell$ crossing the wrap, whose covariance carries the opposite sign.
On four sites with $\ell=1$, the pairs $(0,1)$, $(1,2)$, and $(2,3)$ each contribute $C_s(1)$ in expectation and the pair $(3,0)$ contributes $-C_s(1)$, giving the average $C_s(1)/2$.
The figure label $\mathcal O^{s,s}_{j,j+\ell}$ refers to this site-averaged quantity.
An estimator that explicitly transports the antiperiodic sign across the wrap would instead measure $C_s(\ell)$.
\\

\noindent
The sign of the equilibrium nearest-neighbor correlation follows directly from its Fourier sum.
At even $\nt$, the two modes $q_k$ and $q_k+\pi$ have opposite cosines, so one contribution to $C_s(1)$ from this pair is proportional to their difference in fluctuation amplitudes.
Define $\tau_s=c_sg_s h=(g_s\mh-1)h$ for $s=1,2$.
Eq.~\eqref{eq:omega} gives $\omega_s(q_k)^2-\omega_s(q_k+\pi)^2=4\tau_s\cos q_k$.
Multiplying and dividing the difference of the two positive square roots by their sum turns Eq.~\eqref{eq:covraw} into
\begin{equation}
C_s(1)=\frac{4\tau_s}{\nt}\sum_{k=0}^{\nt/2-1}
\frac{\cos^2 q_k}{\omega_s(q_k)+\omega_s(q_k+\pi)} .
\label{eq:neighborsign}
\end{equation}
For even $\nt\geq4$, at least one cosine is nonzero, every denominator is positive, and the wrap factor $1-2/\nt$ in Eq.~\eqref{eq:covwrap} is positive.
Thus, the measured nearest-neighbor expectation has the sign of $g_s\mh-1$, including zero when this factor vanishes.
At the measured $\mh=1/2$, both spins have negative correlations at every real chemical potential because the more strongly populated modes favor opposite field values on neighboring sites.
For $\nt=2$, both cosines vanish, and the nearest-neighbor expectation is zero.
\\

\noindent
The same time waves also make the distinction between the two-point functions explicit.
In spin sector $s=1,2$, the dimensionless Dirac eigenvalue on wave $q_k$ is $\lambda^{M}_{k,s}=c_s+g_s h\exp(\iu q_k)$, and its modulus is $\omega_s(q_k)$.
On the uniform even chain, all these eigenvalues are nonzero, so the inverse matrix acts on each wave by multiplying it by $1/\lambda^{M}_{k,s}$.
For stored sites $j,j'=0,\ldots,\nt-1$, summing the wave projectors gives the physical fermion propagator
\begin{equation}
(M_s^{-1})_{jj'}=\langle\psi_{j,s}\bar\psi_{j',s}\rangle
=\frac{1}{\nt}\sum_{k=0}^{\nt-1}
\frac{\exp[\iu q_k(j-j')]}{\lambda^{M}_{k,s}} .
\label{eq:wavepropagator}
\end{equation}
This is the uniform-chain form of the response to a local source derived in Sec.~\ref{sec:pointsource}.
In Eq.~\eqref{eq:sitecov}, the auxiliary-field covariance weights those waves by $\omega_s(q_k)$, giving the observable in the figures.
\\

\noindent
On a two-site chain, the two correlators can be evaluated without any momentum sum.
Choose forward hopping, $\mh=1/2$, $\muh=0$, and spin $s=1$, so $M_1=-\id/2+T$ with the signed shift of Eq.~\eqref{eq:two}.
Since $T^{\mathsf T}=-T$ and $T^2=-\id$, multiplying by $M_1^{\mathsf T}=-\id/2-T$ gives $M_1M_1^{\mathsf T}=5\id/4$.
Taking the positive square root for the auxiliary field and using $M_1^{-1}=4M_1^{\mathsf T}/5$ for the physical response gives
\begin{equation}
(M_1M_1^{\mathsf T})^{1/2}=\frac{\sqrt5}{2}\id,\qquad
M_1^{-1}=\begin{pmatrix}-2/5&-4/5\\[2pt]4/5&-2/5\end{pmatrix}.
\label{eq:twoobservables}
\end{equation}
Thus, a unit fermion source at site $0$ produces a response $4/5$ at site $1$, while the auxiliary-field covariance between the same two sites is zero.
The simulations at $\nt=16$ and $32$ test the corresponding auxiliary-field predictions on their own grids.
\\

\noindent
The middle and right panels of Fig.~\ref{fig:ck} illustrate the boundary effect at $\muh=0$.
For the first spin on $16$ sites, $c_1=-1/2$ and $h=1$ give the unwrapped correlation $C_1(1)=-0.241922$ to six decimal places and the site variance $C_1(0)\simeq1.063545$.
Fifteen nearest-neighbor pairs have expectation $C_1(1)$ and one has $-C_1(1)$, so their average is $(14/16)C_1(1)=-0.211682$ to the shown precision.
On $32$ sites, the same unwrapped correlation agrees to six decimal places, but $31$ pairs avoid the boundary, and one crosses it.
The resulting prediction is $(30/32)C_1(1)=-0.226802$, explaining the separation between the two panels.
\\

\noindent
The same calculation predicts the backward correlations on a uniform chain.
By Eq.~\eqref{eq:backhop}, a backward spin eigenvalue at $\muh$ is the complex conjugate of the forward eigenvalue of the other spin at $-\muh$.
Taking its modulus and inserting it into Eqs.~\eqref{eq:covraw} and \eqref{eq:covwrap} gives
\begin{equation}
\mathcal O_{{\rm b},\ell}^{ss}(\muh)
=\mathcal O_{{\rm f},\ell}^{\,3-s,\,3-s}(-\muh),
\qquad s=1,2,\qquad \ell=0,\ldots,\nt-1 .
\label{eq:backcov}
\end{equation}
For example, at $\muh=0$ and $\nt=16$, the backward nearest-neighbor value for spin $2$ equals the forward spin-$1$ prediction $-0.211682$.
This is an analytic prediction from the uniform matrix, and the plotted simulations in Sec.~\ref{sec:plots} use the forward difference.

\subsection{CPU and GPU Measurements}\label{sec:plots}
\begingroup
\setlength{\intextsep}{6pt plus 1pt minus 1pt}
\captionsetup{skip=6pt}
\noindent
Figs.~\ref{fig:ck}--\ref{fig:csz} give the CPU measurements.
Krylov computes with a small matrix built for the chosen input, Zolotarev approximates the inverse square root by a ratio of polynomials, and Schur denotes elimination of the odd sites.
Each row follows one spin of the same fermion flavor. Hence, comparing rows tests the relative sign of the derivative in the two spin blocks.
From left to right, the panels show the site variance, nearest neighbors at $\nt=16$, and nearest neighbors at $\nt=32$.
The symbols give the measured means at the three chemical potentials, and the connecting lines let the eye follow the exact predictions through those same points.
\\

\noindent
A negative correlation between adjacent sites is compatible with a positive sampling weight.
For example, let a real variable $X$ take the values $-1$ and $1$ with equal probability and put $Y=-X$.
The product $XY$ then equals $-1$ on every draw, although each outcome has probability $1/2$.
In the plots, the sign of the correlation likewise describes how two field values vary together, while the integral over all auxiliary fields gives the positive fermion weight.
\\

\begin{figure}[H]
\centering
\includegraphics[width=\linewidth]{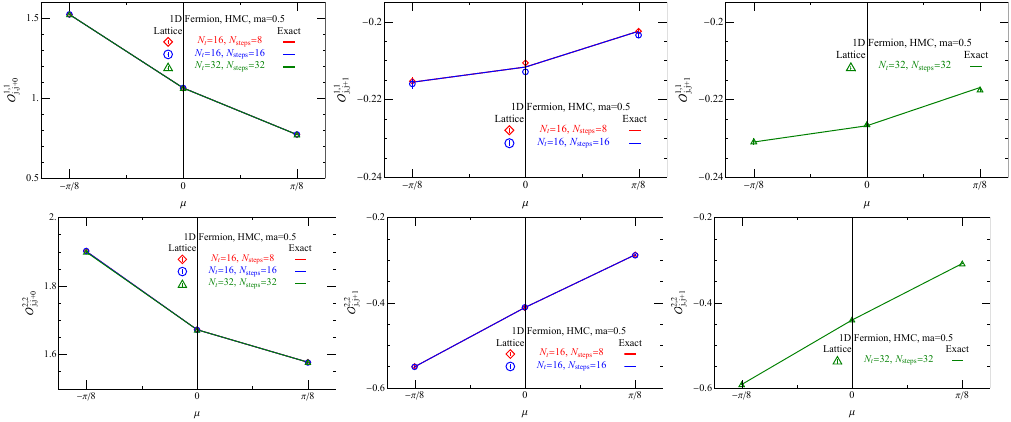}
\caption{CPU Krylov measurements on a uniform time chain.
The upper and lower rows show the first and second spins, and the horizontal axis is the chemical potential $\muh=a\mu$ in lattice units.
Red, blue, and green mark $(\nt,N_{\rm steps})=(16,8),(16,16),(32,32)$, respectively.
The symbols give measured means with naive standard errors, and the lines join exact predictions.}
\label{fig:ck}
\end{figure}
\begin{figure}[H]
\centering
\includegraphics[width=\linewidth]{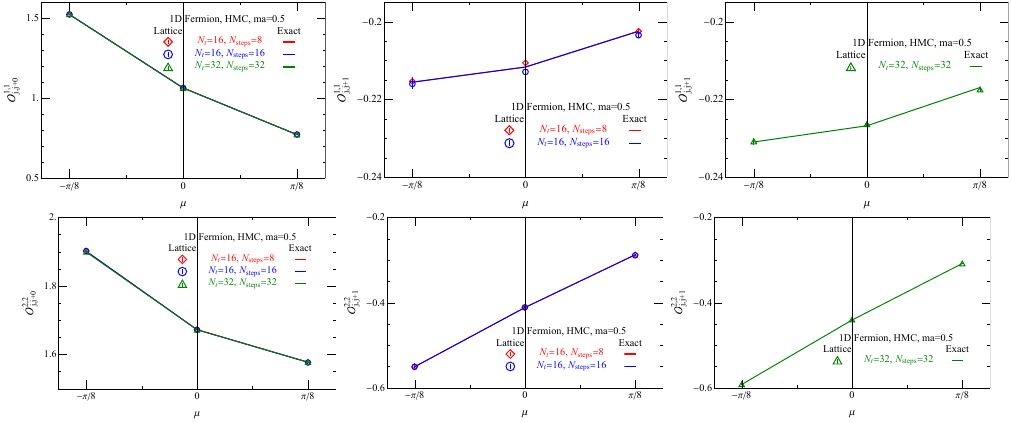}
\caption{CPU Zolotarev measurements at $\mh=0.5$.
In the left panels, the variance of each spin decreases as the chemical potential increases.
In the middle and right panels, the negative values describe anticorrelation between neighboring sites.}
\label{fig:cz}
\end{figure}

\noindent
At $\nt=16$, the exact first-spin variance falls from $1.52348$ to $0.771565$ as $\muh$ increases from $-\pi/8$ to $\pi/8$.
Over the same interval, the exact second-spin correlation between neighbors becomes less negative, moving from $-0.550714$ to $-0.287728$.
Among the rounded CPU values, the largest absolute discrepancy is $0.00184$ at $(\nt,N_{\rm steps},\muh)=(16,8,0)$, with $1.06170$ measured against $1.06354$.
Relative to the displayed exact value, this deviation is $0.173\%$.
\\

\begin{figure}[H]
\centering
\includegraphics[width=\linewidth]{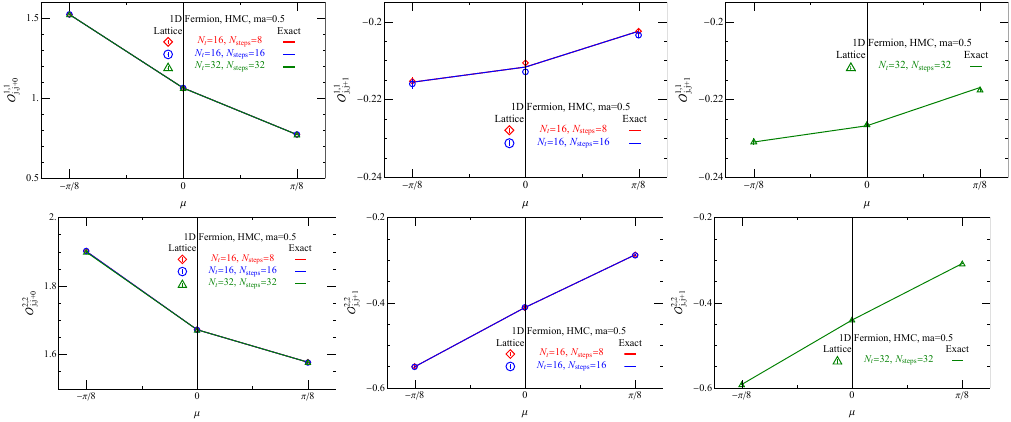}
\caption{CPU Schur--Krylov measurements.
In the middle panels, the red and blue points use the same $16$ sites but different numbers of integration steps per trajectory.
Both sets can be compared with a single exact prediction because the step count does not enter the equilibrium distribution.}
\label{fig:csk}
\end{figure}
\begin{figure}[H]
\centering
\includegraphics[width=\linewidth]{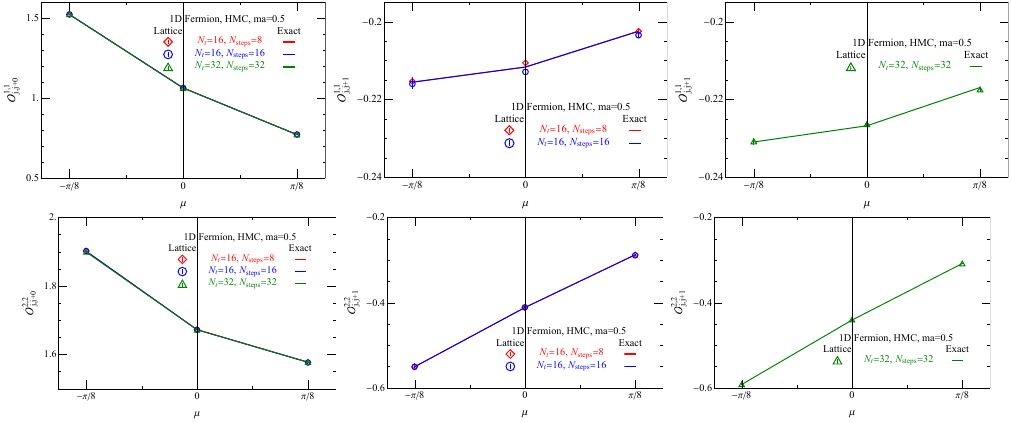}
\caption{CPU Schur--Zolotarev measurements.
The middle and right columns give the neighboring-site correlations on $16$ and $32$ sites, respectively.
The pair that crosses the time boundary enters with the opposite sign, giving the size dependence in Eq.~\eqref{eq:covwrap}.}
\label{fig:csz}
\end{figure}

\noindent
Figs.~\ref{fig:gk}--\ref{fig:gsz} give the GPU measurements.
The largest absolute discrepancy is $0.00264$ for the second-spin variance at $(\nt,N_{\rm steps},\muh)=(16,16,-\pi/8)$.
Here, the measured value is $1.90356$, and the Fourier value is $1.90092$, a relative deviation of $0.139\%$.
Both processors reproduce the signs and the dependence on $\muh$.
\\

\begin{figure}[H]
\centering
\includegraphics[width=\linewidth]{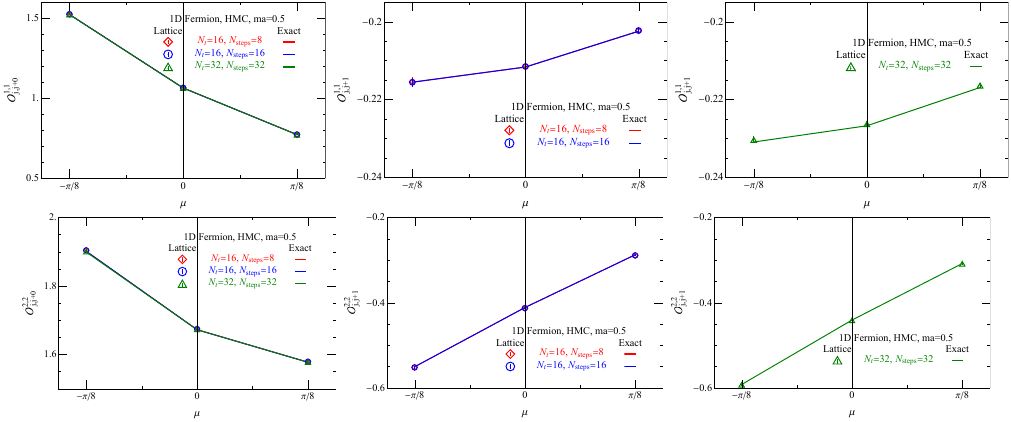}
\caption{GPU Krylov measurements at $\muh=-\pi/8,0,\pi/8$.
For both spins, the variances of the two chain lengths nearly coincide in the left panels.
At one-site separation, the longer chain has a larger correlation magnitude, as predicted by the boundary factor.}
\label{fig:gk}
\end{figure}
\begin{figure}[H]
\centering
\includegraphics[width=\linewidth]{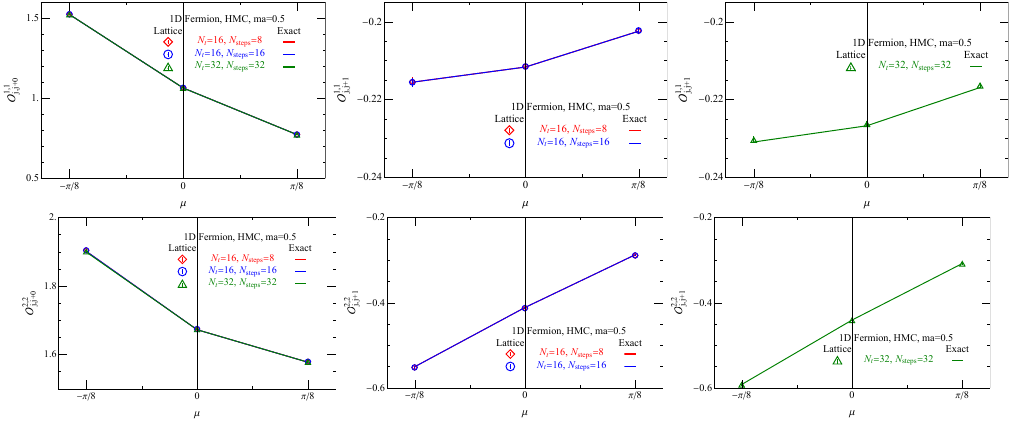}
\caption{GPU Zolotarev measurements at fixed mass.
The lower-middle and lower-right panels show that the second-spin correlation moves toward zero as the chemical potential increases.
The lines join the three predictions of Eq.~\eqref{eq:covwrap}, which are computed independently of the measured points.}
\label{fig:gz}
\end{figure}

\noindent
Within each processor group, the four methods give identical central values to the reported precision.
Each quoted discrepancy is the absolute difference between a reported mean and the exact correlation in Eq.~\eqref{eq:covwrap}.
The plotted error bars describe the sampling uncertainty of those means using the procedure in Sec.~\ref{sec:measurepar}.
The large-volume benchmarks in Sec.~\ref{sec:timing} time two distinct vectors.
Reproducing these small-volume covariances supplies a different test from reconstructing a full vector from its reduced Schur data.

\begin{figure}[H]
\centering
\includegraphics[width=\linewidth]{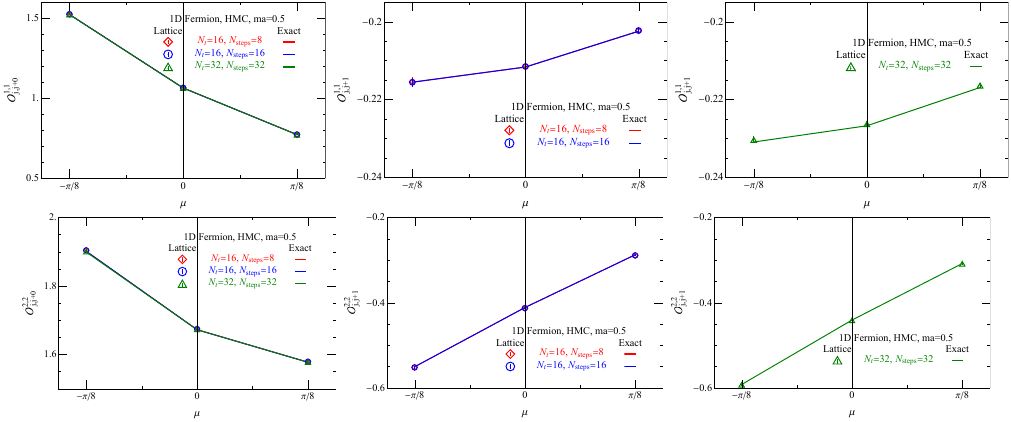}
\caption{GPU Schur--Krylov measurements of the two spin components of one flavor.
The left panels give the mean-squared field magnitude at one site.
The middle and right panels follow the same spin one step along the chain, where the measured correlation is negative at all three chemical potentials.}
\label{fig:gsk}
\end{figure}
\begin{figure}[H]
\centering
\includegraphics[width=\linewidth]{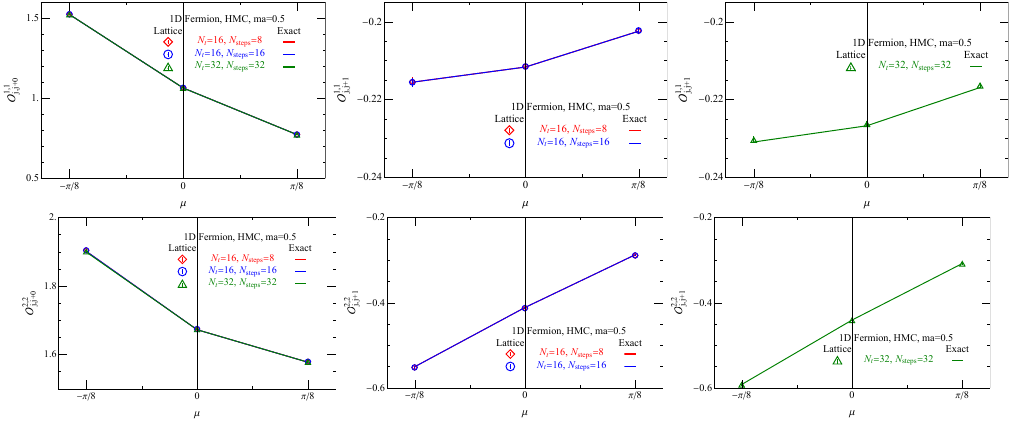}
\caption{GPU Schur--Zolotarev measurements with the run parameters and colors of Fig.~\ref{fig:ck}.
The left column compares the variance for all three choices of chain length and step count.
The two columns on the right separate the shorter and longer chains so that the neighboring-site correlations can be compared at each potential.}
\label{fig:gsz}
\end{figure}
\endgroup

\subsection{Single-Flavor Weight from Two Correlations}\label{sec:twocorr}
\noindent
So far, we have used the lattice matrix to predict the points in Figs.~\ref{fig:ck}--\ref{fig:gsz}.
There is also a converse question.
If we know only the exact variance at one site and the exact correlation with its neighbor for each spin, how much of the one-flavor weight can we recover?
On a uniform chain with an even number $\nt\geq4$ of sites, those two numbers per spin suffice to recover the entire determinant of the dimensionless matrix $M$.
The reason is that uniform nearest-neighbor hopping restricts the variance of every wave to a family with just two parameters.
\\

\noindent
Fix a spin $s\in\{1,2\}$ and start with forward hopping.
Write $\kappa_s=c_s^2+h^2>0$ for the squared scale, where $c_s=\mh-g_s$ and $h=\exp(-\muh)>0$ as in Sec.~\ref{sec:cov}.
The number $\rho_s=2c_sg_sh/\kappa_s$ controls the relative sizes of the wave variances.
Since $c_s^2+h^2\geq 2|c_s|h$, we have $-1\leq\rho_s\leq1$.
With $x_k=\cos q_k$ for $k=0,\ldots,\nt-1$, Eq.~\eqref{eq:omega} reads $\omega_s(q_k)=\sqrt{\kappa_s}\sqrt{1+\rho_s x_k}$.
The antiperiodic grid at even $\nt$ has $|x_k|<1$ for every $k$, so all these square roots are strictly positive, including at $\rho_s=\pm1$.
\\

\noindent
Let $V_s=\mathcal O^{ss}_0=C_s(0)$ and $J_s=\mathcal O^{ss}_1$ denote the two exact expectations with the averaging convention used in the plots.
By Eq.~\eqref{eq:covwrap}, one of the $\nt$ nearest-neighbor pairs crosses the time boundary, so $J_s=(1-2/\nt)C_s(1)$.
Dividing out this known factor and then dividing by $V_s$ removes the unknown scale $\sqrt{\kappa_s}$.
For $-1\leq\rho\leq1$, define the dimensionless functions
\begin{align}
F_{\nt}(\rho)&=\frac{1}{\nt}\sum_{k=0}^{\nt-1}\sqrt{1+\rho x_k},\nonumber\\
R_{\nt}(\rho)&=
\frac{\sum_{k=0}^{\nt-1}x_k\sqrt{1+\rho x_k}}
{\sum_{k=0}^{\nt-1}\sqrt{1+\rho x_k}},\qquad
R_{\nt}(\rho_s)=\frac{J_s}{(1-2/\nt)V_s}.
\label{eq:corrratio}
\end{align}
Here, $R_{\nt}$ is a weighted average of the known numbers $x_k$, and $F_{\nt}$ fixes the overall scale through $V_s=\sqrt{\kappa_s}F_{\nt}(\rho_s)$.
Increasing $\rho$ favors the waves with larger $x_k$, so their weighted average increases.
\\

\noindent
To prove that two different values of $\rho$ cannot give the same ratio, define weights $p_k(\rho)=\sqrt{1+\rho x_k}/\sum_{j=0}^{\nt-1}\sqrt{1+\rho x_j}$, which are positive and sum to one.
The logarithmic derivative of an unnormalized weight is $x_k/[2(1+\rho x_k)]$.
Differentiating the numerator and denominator of $R_{\nt}$ therefore gives the weighted average of $x_k^2/[2(1+\rho x_k)]$ minus the product of the weighted averages of $x_k$ and $x_k/[2(1+\rho x_k)]$.
Writing this difference as a double sum and interchanging the two indices in half the terms gives
\begin{equation}
R_{\nt}'(\rho)=\frac14
\sum_{k=0}^{\nt-1}\sum_{j=0}^{\nt-1}
\frac{p_k(\rho)p_j(\rho)(x_k-x_j)^2}
{(1+\rho x_k)(1+\rho x_j)}>0,\qquad -1\leq\rho\leq1 .
\label{eq:corrmonotone}
\end{equation}
The square arises because $x_k/(1+\rho x_k)-x_j/(1+\rho x_j)=(x_k-x_j)/[(1+\rho x_k)(1+\rho x_j)]$.
For $\nt\geq4$, at least two allowed cosines differ, so at least one term is positive.
The exact ratio from the chain lies between $R_{\nt}(-1)$ and $R_{\nt}(1)$, including the endpoints, and selects a unique $\rho_s$.
For an interior value, one can locate $\rho_s$ by repeatedly halving the interval and keeping the half whose endpoint values of $R_{\nt}$ bracket the target.
\\

\noindent
The monotonicity also gives an explicit range for the exact correlations in the plots.
At even $\nt\geq4$, shifting a momentum by $\pi$ changes the sign of $x_k=\cos q_k$ and permutes the grid.
Consequently, $R_{\nt}(-\rho)=-R_{\nt}(\rho)$, so the largest magnitude occurs at $\rho=1$.
There, $\sqrt{1+\cos q_k}=\sqrt2\cos(q_k/2)$ on the half grid $0<q_k<\pi$, and each conjugate wave has the same weight.
Set $\theta=\pi/(2\nt)$, so $q_k/2=(2k+1)\theta$ for $0\leq k<\nt/2$.
Using $\cos q\cos(q/2)=[\cos(3q/2)+\cos(q/2)]/2$ reduces the ratio to two sums of cosines.
For $b=\theta$ or $3\theta$, adjacent terms cancel on summing $2\sin b\cos[(2k+1)b]=\sin[(2k+2)b]-\sin(2kb)$, giving
\begin{align}
\sum_{k=0}^{\nt/2-1}\cos[(2k+1)b]
&=\frac{\sin(\nt b)}{2\sin b},\nonumber\\
R_{\nt}(1)
&=\frac12\left(1-\frac{\sin\theta}{\sin(3\theta)}\right)
=\frac{\cos(\pi/\nt)}{1+2\cos(\pi/\nt)} .
\label{eq:correndpoints}
\end{align}
The last equality uses $\sin(3\theta)=\sin\theta[1+2\cos(2\theta)]$.
\\

\noindent
Restoring the factor for the boundary-crossing pair in Eq.~\eqref{eq:corrratio} gives the sharp bound for the plotted convention,
\begin{equation}
\frac{|J_s|}{V_s}\leq
\left(1-\frac{2}{\nt}\right)
\frac{\cos(\pi/\nt)}{1+2\cos(\pi/\nt)},\qquad
s=1,2,\quad \nt\geq4\ \text{even}.
\label{eq:corrceiling}
\end{equation}
Here, sharp means that an allowed chain attains equality, which occurs for a given spin at $|\rho_s|=1$, or $|c_s|=h$ for the forward parameters.
The bound is $0.289774$ at $\nt=16$ and $0.311997$ at $\nt=32$, and its limit along even sizes is $1/3$.
It applies to the ratio of equilibrium expectations at one choice of parameters.
Individual field configurations and finite-sample means fluctuate around those expectations.
\\

\noindent
Having determined $\rho_s$, the variance gives $\sqrt{\kappa_s}=V_s/F_{\nt}(\rho_s)$ and hence every $\omega_s(q_k)$.
The positivity proof in Sec.~\ref{sec:uniformmu} pairs the eigenvalues within each spin. Hence, the determinant of that spin block equals the product of the magnitudes of its eigenvalues.
Multiplying both spin factors for the single flavor gives
\begin{equation}
\det M=\prod_{s=1}^{2}
\left[
\left(\frac{V_s}{F_{\nt}(\rho_s)}\right)^{\nt}
\prod_{k=0}^{\nt-1}\sqrt{1+\rho_s x_k}
\right].
\label{eq:corrweight}
\end{equation}
For backward hopping, Eq.~\eqref{eq:backcov} relabels the spins and reverses the source, so the same reconstruction applies to the expectations for that orientation.
At $\nt=2$, all allowed cosines vanish and $J_s=0$, but both variances in that spin block equal $V_s$ and its determinant is $V_s^2$.
The reconstruction uses the dispersion in Eq.~\eqref{eq:omega} and the single-flavor positivity theorem for this chain.
The figures supply finite-sample estimates of $V_s$ and $J_s$, whereas Eq.~\eqref{eq:corrweight} is an identity for their equilibrium expectations.
\\

\noindent
On four time sites, the reconstruction can be done by hand.
There are two waves with cosine $1/\sqrt2$ and two with cosine $-1/\sqrt2$.
Call their variances $\omega_+$ and $\omega_-$, respectively, for the chosen spin.
Then $V_s=(\omega_++\omega_-)/2$ and $J_s=(\omega_+-\omega_-)/(4\sqrt2)$, where the factor $1/2$ from the wrapped average has been included.
Solving these two linear equations and taking the product over the four waves gives
\begin{equation}
\omega_\pm=V_s\pm2\sqrt2\,J_s,\qquad
\det M_s=(\omega_+\omega_-)^2=(V_s^2-8J_s^2)^2 .
\label{eq:corrfour}
\end{equation}
For the massless chain at zero chemical potential, the two variances are $\sqrt{2-\sqrt2}$ and $\sqrt{2+\sqrt2}$.
Their product is $\sqrt2$, so the reconstructed determinant is $2$ per spin and $4$ for the single flavor, the value obtained directly in Sec.~\ref{sec:det0}.
\\

\noindent
For a parameter set used in the plots, take $\mh=1/2$, $\muh=0$, and $\nt=16$.
The first spin has equilibrium expectations $V_1=1.06354453$ and $J_1=-0.21168150$ to the precision shown.
After removing the factor $14/16$, their ratio is $-0.22746741$, in agreement with $R_{16}(-4/5)$.
Using the unrounded expectations gives $\rho_1=-4/5$ and $\kappa_1=5/4$, while the second spin gives $\rho_2=-12/13$ and $\kappa_2=13/4$.
The two determinant factors in Eq.~\eqref{eq:corrweight} are then $1+(1/2)^{16}$ and $1+(3/2)^{16}$, agreeing with the direct winding products in Eq.~\eqref{eq:profiledet}.

\subsubsection{Mass and Chemical Potential from Spin Correlations}\label{sec:inferinputs}
\noindent
The two spin sectors respond differently to a nonzero mass and carry the same temporal hopping factor.
Comparing the two spins therefore lets us infer which mass and chemical potential produced their fluctuations when the hopping direction is known.
Use the uniform chain in lattice units, with $\mh=am$, $\muh=a\mu$, and $\epsilon=1$ for forward or $-1$ for backward hopping.
For $s=1,2$, write $h_\epsilon=r_\epsilon=\exp(-\epsilon\muh)$ for the hopping factor and set $c_{s,\epsilon}=\mh-\epsilon g_s$ as in Sec.~\ref{sec:uniformmu}.
The wave eigenvalue of the dimensionless spin block is $c_{s,\epsilon}+\epsilon g_sh_\epsilon\exp(\iu\epsilon q_k)$ for $k=0,\ldots,\nt-1$.
Its squared magnitude depends on the wave only through $\cos q_k$,
\begin{equation}
\omega_s(q_k)^2=\kappa_s+2\tau_s\cos q_k,\qquad
\kappa_s=(\mh-\epsilon g_s)^2+h_\epsilon^2,\qquad
\tau_s=(\epsilon g_s\mh-1)h_\epsilon .
\label{eq:spincoefficients}
\end{equation}
Thus, $\kappa_s$ sets the mean of the squared magnitudes over the time waves, and $\tau_s$ specifies how much the high- and low-momentum waves differ.
\\

\noindent
For even $\nt\geq4$, the exact site variance $V_s$ and the stored nearest-neighbor correlation $J_s$ determine $\rho_s$ through Eq.~\eqref{eq:corrratio}.
They then give $\kappa_s=[V_s/F_{\nt}(\rho_s)]^2$ and $\tau_s=\rho_s\kappa_s/2$.
Subtracting the two spin values of $\kappa_s$ cancels both the hopping term and the squared mass, leaving $\kappa_2-\kappa_1=4\epsilon\mh$.
Adding the two spin values of $\tau_s$ cancels the mass and leaves $\tau_1+\tau_2=-2h_\epsilon$.
Hence, the mass and chemical potential in lattice units are
\begin{equation}
\mh=\frac{\epsilon}{4}(\kappa_2-\kappa_1),\qquad
h_\epsilon=-\frac{\tau_1+\tau_2}{2},\qquad
\muh=-\epsilon\ln h_\epsilon .
\label{eq:inferinputs}
\end{equation}
The positive hopping weight makes this real logarithm unique.
If the hopping direction is unknown, simultaneously reversing $\epsilon$, $\mh$, and $\muh$ leaves both spin spectra in Eq.~\eqref{eq:spincoefficients} unchanged.
\\

\noindent
The same two spins supply a consistency check on four proposed equilibrium correlations.
Take $V_s>0$ and $J_s/V_s$ in the allowed range of Eq.~\eqref{eq:corrceiling} for each $s$, so both values of $\rho_s$ exist uniquely.
Once Eq.~\eqref{eq:inferinputs} gives $h_\epsilon>0$, the remaining sum and difference of Eq.~\eqref{eq:spincoefficients} require
\begin{equation}
\tfrac12(\kappa_1+\kappa_2)=1+\mh^2+h_\epsilon^2,
\qquad \tau_1-\tau_2=2\epsilon\mh h_\epsilon .
\label{eq:spinconsistency}
\end{equation}
These conditions are also sufficient because the sum and difference fix each of the two $\kappa_s$ and each of the two $\tau_s$ individually.
Substituting those coefficients in the Fourier sums therefore reproduces all four expectations.
\\

\noindent
On two sites, the two on-site variances have a simple geometric meaning that also characterizes which pairs of values are possible.
The allowed momenta are $\pi/2$ and $3\pi/2$, so both cosines in Eq.~\eqref{eq:spincoefficients} vanish and $J_1=J_2=0$.
Each wave in spin sector $s=1,2$ therefore has the same variance $V_s=\sqrt{\kappa_s}$.
Set $X=\epsilon\mh$ and $Y=h_\epsilon>0$.
The relations $V_1^2=(X-1)^2+Y^2$ and $V_2^2=(X+1)^2+Y^2$ identify $V_1$ and $V_2$ as the distances from $(X,Y)$ to $(1,0)$ and $(-1,0)$, respectively.
Since the two centers are two units apart, a point strictly above their connecting line exists exactly when $|V_2-V_1|<2<V_1+V_2$ for $V_1,V_2>0$.
The two circle intersections are mirror images across the horizontal axis, and the positive hopping factor selects the one above it.
\\

\noindent
Subtracting the two squared distances gives $4X=V_2^2-V_1^2$.
Their average equals $1+X^2+Y^2$, so substituting that value of $X$ gives $16Y^2=8(V_1^2+V_2^2)-16-(V_2^2-V_1^2)^2$.
Factoring the right-hand side and taking the positive square root gives the reconstruction
\begin{align}
X&=\frac{V_2^2-V_1^2}{4},&
Y&=\frac14\sqrt{\big[(V_1+V_2)^2-4\big]\big[4-(V_2-V_1)^2\big]},\nonumber\\
\mh&=\epsilon X,& \muh&=-\epsilon\ln Y,\qquad \det M=(V_1V_2)^2 .
\label{eq:twositeradii}
\end{align}
The power of two in the determinant counts the two waves of each spin, both with that spin's measured equilibrium variance.
For the forward example of Eq.~\eqref{eq:twoobservables}, the first-spin variance is $V_1=\sqrt5/2$ and the second-spin variance is $V_2=\sqrt{13}/2$.
The difference of their squares gives $X=1/2$, and their mean square gives $Y=1$, recovering $\mh=1/2$, $\muh=0$, and determinant $65/16$ from the site variances alone.
On longer uniform even chains, the same distances are $\sqrt{\kappa_s}$, which Sec.~\ref{sec:twocorr} obtains from both the site variance and the neighboring-site correlation.
\\

\noindent
For a numerical illustration, use the forward CPU measurements in Fig.~\ref{fig:ck} at $\nt=16$, $N_{\rm steps}=8$, and input $\muh=\pi/8$.
The rounded pairs $(V_1,J_1)$ and $(V_2,J_2)$ reported for this run are $(0.771448,-0.202469)$ and $(1.57739,-0.287847)$, respectively, as estimates of the four expectations.
Using the boundary factor $1-2/16$ in Eq.~\eqref{eq:corrratio} gives $(\kappa_1,\kappa_2)\simeq(0.705771,2.707334)$ and $(\tau_1,\tau_2)\simeq(-0.337571,-1.013504)$.
Eq.~\eqref{eq:inferinputs} then returns $\mh\simeq0.50039$ and $\muh\simeq0.39225$, compared with the prescribed $0.5$ and $\pi/8\simeq0.39270$.
These values illustrate direct substitution of the reported sample means, while the identities in Eq.~\eqref{eq:spinconsistency} describe exact equilibrium expectations.
\\

\noindent
Which additional observation could distinguish the two parameter choices when the hopping direction is unknown?
For a labeled spin $s$, denote its uniform dimensionless Dirac block by $M_s(\epsilon,\mh,\muh)=c_{s,\epsilon}\id+\epsilon g_sh_\epsilon T^\epsilon$.
Simultaneously reversing $\epsilon$, $\mh$, and $\muh$ keeps $h_\epsilon$ fixed, reverses $c_{s,\epsilon}$, and replaces the shift by its transpose.
The resulting block is $-M_s(\epsilon,\mh,\muh)^{\mathsf T}$.
On this uniform chain, $M_s$ commutes with $M_s^{\mathsf T}$ because both are linear combinations of the identity and powers of the same shift.
Consequently, the entire covariance $(M_sM_s^{\mathsf T})^{1/2}$ is identical for the two choices. At the same time, their inverse Dirac matrices are negative transposes of one another.
\\

\noindent
A source applied to one spin at one site supplies the extra information through the response at that same site.
For $0\leq j<\nt$, let $G_{s,jj}=(M_s^{-1})_{jj}$ denote this dimensionless response.
Eq.~\eqref{eq:cycle} and its backward counterpart give the denominator $c_{s,\epsilon}^{\nt}+h_\epsilon^{\nt}>0$ on the even uniform chain.
Deleting site $j$ breaks the only hopping cycle, so the diagonal cofactor is the product of the $\nt-1$ surviving diagonal entries, all equal to $c_{s,\epsilon}$.
The cofactor formula for the inverse therefore gives
\begin{equation}
G_{s,jj}=\frac{c_{s,\epsilon}^{\nt-1}}
{c_{s,\epsilon}^{\nt}+h_\epsilon^{\nt}},\qquad
c_{s,\epsilon}=\mh-\epsilon g_s,\qquad s=1,2 .
\label{eq:localdirectionsign}
\end{equation}
In either parameter choice, the two spin centers satisfy $|c_{2,\epsilon}-c_{1,\epsilon}|=2$, so at least one is nonzero.
Select a spin for which either candidate predicts nonzero $G_{s,jj}$.
Its sign distinguishes the two directions and, through Eq.~\eqref{eq:inferinputs}, the corresponding mass and chemical potential.
\\

\noindent
For example, take $\nt=4$, $\mh=1/2$, $\muh=0$, and forward hopping.
For spin $2$, $c_{2,+}=3/2$ and $h_+=1$, so Eq.~\eqref{eq:localdirectionsign} gives $G_{2,jj}=54/97$.
Backward hopping with $\mh=-1/2$ and $\muh=0$ gives the same auxiliary-field covariances and the opposite response $-54/97$.
The covariance gives the size of a fluctuation, while $G_{2,jj}$ gives the signed response to a specified fermion source.

\section{Numerical Methods for Matrix Functions}\label{sec:methods}
\noindent
For one Monte Carlo update, we need the vector produced when $A^{-1/2}$ acts on the current auxiliary field, with $A=MM^\dagger$.
This operation has a simple meaning on the waves of a uniform chain.
If $A$ has eigenvalues $4$ and $16$ on two waves, applying its inverse square root divides their amplitudes by $2$ and $4$, respectively.
A general input $b$ of length $\mathcal N=2\nt$ contains a combination of waves, and the resulting vector on all sites is $A^{-1/2}b$.
The tables call this vector operation the \emph{full action}, while the fermion action $S_{\mathrm F}$ in Eq.~\eqref{eq:sf} is a scalar in the field integral.
\\

\noindent
We ask for two different outputs and use two algorithms to compute each one.
The Krylov method builds a small matrix adapted to the input.
The Zolotarev method approximates the inverse square root by a ratio of polynomials and reduces its application to ordinary linear solves.
Both algorithms can act on the full matrix $A$.
After eliminating the odd sites, they can also act on the smaller Schur complement, giving Schur--Krylov and Schur--Zolotarev.
Sec.~\ref{sec:schurcheck} illustrates the difference between the two outputs by following an input placed at just one of four sites.
\\

\noindent
Appendix~\ref{app:lanczosdetails} works through a four-site example in which two Lanczos steps give the exact full output.
Appendix~\ref{app:ellipticcoeff} gives the coefficients and normalization of the rational approximation used in the benchmarks.
For an input supported on the even sites, Appendix~\ref{app:cellwaves} derives the fraction of the full output's squared norm carried by the odd sites.

\subsection{Sparse Matrix and Fourier Reference}\label{sec:sparse}
\noindent
In spin sector $s$, the dimensionless Dirac block is $M_s=c_s\id+g_shT$, with $c_s$ and $h$ defined in Sec.~\ref{sec:cov}.
The shift is unitary, so $TT^\dagger=\id$ even on the boundary link.
Multiplication gives the sparse positive matrix
\begin{equation}
A_s=(c_s^2+h^2)\id+c_sg_sh(T+T^\dagger),\qquad s=1,2 .
\label{eq:stencil}
\end{equation}
At the benchmark mass and sizes, each spin row has three nonzero entries, one on the site and one for each temporal neighbor.
The two entries on opposite sides of the temporal boundary have the minus sign prescribed in Eq.~\eqref{eq:shift}.
Compressed sparse row (CSR) storage records the nonzero values, their column indices, and offsets marking the start of each row, so the storage and the work of a matrix--vector product grow linearly with $\mathcal N$.
\\

\noindent
The time waves in Eq.~\eqref{eq:mom1} diagonalize each $A_s$ with eigenvalues $\omega_s(q_k)^2$.
For source entries $b_{j,s}$, the Fourier reference vector is
\begin{align}
\widetilde b_{k,s}
&=\frac{1}{\sqrt{\nt}}\sum_{j=0}^{\nt-1}\exp(-\iu q_kj)b_{j,s},\nonumber\\
(x_{\mathrm F})_{j,s}
&=\frac{1}{\sqrt{\nt}}\sum_{k=0}^{\nt-1}
\exp(\iu q_k j)\frac{\widetilde b_{k,s}}{\omega_s(q_k)},
&x_{\mathrm F}&=A^{-1/2}b .
\label{eq:fft}
\end{align}
We denote the smallest and largest of the $2\nt$ eigenvalues $\omega_s(q_k)^2$ by $\lambda_{\min}$ and $\lambda_{\max}$.
The uniform chain supplies this reference because its waves are known before the computation begins.
The cost of constructing the reference vector is excluded from each timing.
Both full methods are judged by $\|x-x_{\mathrm F}\|_2/\|x_{\mathrm F}\|_2$, with $\|v\|_2=(v^\dagger v)^{1/2}$.
\\

\noindent
The endpoints of the spectral interval used by the algorithms can also be obtained from the grid.
For an allowed wave, $\tau_s=c_sg_s h$ from Sec.~\ref{sec:cov} and $\kappa_s=c_s^2+h^2$ from Sec.~\ref{sec:twocorr} give the eigenvalue $\Lambda_s(q)=\kappa_s+2\tau_s\cos q=\omega_s(q)^2$.
For even $\nt$, the largest and smallest values of $\cos q_k$ are $\cos(\pi/\nt)$ and $-\cos(\pi/\nt)$.
The endpoints in each spin block are consequently
\begin{equation}
\min_{0\leq k<\nt}\Lambda_s(q_k)
=\kappa_s-2|\tau_s|\cos(\pi/\nt),\qquad
\max_{0\leq k<\nt}\Lambda_s(q_k)
=\kappa_s+2|\tau_s|\cos(\pi/\nt).
\label{eq:bounds}
\end{equation}
Taking the smaller lower endpoint and the larger upper endpoint over $s=1,2$ gives $\lambda_{\min}$ and $\lambda_{\max}$.
The ratio $\lambda_{\max}/\lambda_{\min}$ is the spectral condition number of this positive matrix. It measures the range of scales the approximation must cover.

\subsection{Full Krylov Method}\label{sec:krylov}
\noindent
The first multiplication gives $Ab$, the next gives $A^2b$, and each one records how the matrix acts on another field pattern reached from the input.
All linear combinations of $b,Ab,\ldots,A^{k-1}b$ form the Krylov space of order $k$.
For an input consisting of one wave with eigenvalue $\lambda>0$, every multiplication returns a multiple of that same wave, so the projected matrix already has all the information needed to divide by $\sqrt\lambda$.
For an input containing several waves, the Lanczos algorithm constructs mutually orthogonal unit vectors spanning the space, with one sparse matrix--vector multiplication per step.
Set $v_0=0$, $v_1=b/\|b\|_2$, and $\beta_1=0$.
\\

\noindent
For iteration $j=1,\ldots,k$, let $V_j=[v_1,\ldots,v_j]$ and perform the recurrence
\begin{align}
w&=Av_j-\beta_jv_{j-1},& \alpha_j&=v_j^\dagger w,\nonumber\\
w&\leftarrow w-\alpha_jv_j,&
w&\leftarrow w-V_{j-1}(V_{j-1}^\dagger w),\nonumber\\
\beta_{j+1}&=\|w\|_2,& v_{j+1}&=w/\beta_{j+1}.
\label{eq:lanczos}
\end{align}
At the first step, there are no earlier vectors in the projection of the second line.
At later steps, subtracting their components corrects the loss of orthogonality due to finite numerical precision.
If $\beta_{j+1}$ vanishes, the subspace is invariant, and the last division is unnecessary.
The real diagonal entries $\alpha_j$ and off-diagonal entries $\beta_2,\ldots,\beta_k$ form the Hermitian tridiagonal matrix $H_k=V_k^\dagger A V_k$.
\\

\noindent
The approximation replaces $A$ by $H_k$ within the computed space.
If $e_1=(1,0,\ldots,0)^{\mathsf T}$ in $k$ dimensions and $H_k=U\diag(\theta_1,\ldots,\theta_k)U^\dagger$, then
\begin{equation}
x_k=V_k y^{(k)},\qquad
y^{(k)}=\|b\|_2\,U\diag(\theta_1^{-1/2},\ldots,\theta_k^{-1/2})U^\dagger e_1 .
\label{eq:krylov}
\end{equation}
The positivity of $A$ implies positive $\theta_j$, so only a small Hermitian matrix needs diagonalization.
The full benchmark stops at relative error below $10^{-8}$ or at $\beta_{k+1}<10^{-14}$, with at most $100$ basis vectors.
Retaining the basis takes storage proportional to $k\mathcal N$, and orthogonalizing against all earlier vectors takes work proportional to $k^2\mathcal N$ over $k$ steps.
\\

\noindent
In exact arithmetic, the first $k$ Lanczos vectors reproduce the action on $b$ of every polynomial in $A$ of degree at most $k-1$.
If such a polynomial approximates $x^{-1/2}$ with error at most $\delta$ throughout the spectral interval, the triangle inequality bounds the error of the projected vector by $2\delta\|b\|_2$.
Appendix~\ref{app:lanczosdetails} derives that bound and shows why two steps already give the exact answer in a four-site example with two distinct eigenvalues.

\subsection{Full Zolotarev Method}\label{sec:zolo}
\noindent
The Zolotarev method chooses one approximation for a whole interval containing the eigenvalues of $A$.
On each wave, its ratio of polynomials must reproduce the scalar instruction to divide by the square root of that wave's eigenvalue.
In the factorized form of Eq.~\eqref{eq:rational}, each denominator factor requires a linear solve, and its solution becomes the input for the next stage.
Choose a positive spectral interval $[\lambda_-,\lambda_+]$, equal to $[\lambda_{\min},\lambda_{\max}]$ for the full problem, and set $X=A/\lambda_-$, $R=\lambda_+/\lambda_-$.
The dimensionless spectrum is contained in $[1,R]$.
For rational order $p=16$, the implementation uses
\begin{equation}
r_p(x)=C_p\,
\frac{\prod_{j=1}^{p-1}(x+z_j)}
{\prod_{j=1}^{p}(x+\delta_j)},\qquad
A^{-1/2}b\simeq \lambda_-^{-1/2}r_p(X)b .
\label{eq:rational}
\end{equation}
The shifts $\delta_j$ are positive, which keeps each shifted matrix positive definite.
\\

\noindent
The spectral ratio $R$ and the order $p$ fix the poles $-\delta_j$ and zeros $-z_j$.
The implementation chooses the overall scale $C_p$ by balancing the extreme relative errors at $4096$ logarithmically spaced points in $[1,R]$.
Appendix~\ref{app:ellipticcoeff} defines the elliptic functions used to place the poles and zeros and gives the explicit normalization on this grid.
\\

\noindent
For exact shifted solves, the scalar approximation also controls the vector being tested.
Write $\varepsilon_p(x)=\sqrt{x}\,r_p(x)-1$ and let $\operatorname{spec}(X)$ be the finite set of eigenvalues of $X$.
In an eigenbasis of $X$, each component of the rational answer is the exact component multiplied by $1+\varepsilon_p(x)$, so
\begin{equation}
\frac{\|\lambda_-^{-1/2}r_p(X)b-A^{-1/2}b\|_2}
{\|A^{-1/2}b\|_2}
\leq \max_{x\in\operatorname{spec}(X)}|\varepsilon_p(x)| .
\label{eq:ratbound}
\end{equation}
The grid used to select $C_p$ is finite, and Eq.~\eqref{eq:ratbound} evaluates the error at the actual eigenvalues.
In the computation, each shifted solve also has a finite residual, so comparing the output vector to Eq.~\eqref{eq:fft} tests both sources of error together.
\\

\noindent
The factorized form of Eq.~\eqref{eq:rational} avoids storing a large Lanczos basis.
Starting from $v=b$, solve $(X+\delta_j\id)y=v$ for $j=1,\ldots,p$ in order.
After each solve except the last, replace $v$ by $(X+z_j\id)y$.
The final output is $C_p y/\sqrt{\lambda_-}$, with $y$ from the last solve.
Because all the factors are functions of the same $X$, their ordered product gives Eq.~\eqref{eq:rational}.
\\

\noindent
Each shifted equation is solved by conjugate gradients (CG), an iterative method for a Hermitian positive-definite linear system.
For a matrix $G=X+\delta_j\id$ and current right-hand side $v$, start from $y_0=0$ and set the residual and search direction to $r_0=p_0=v$.
With the iteration index $l=0,\ldots,99$ and early termination at convergence, the updates are
\begin{align}
a_l&=\frac{r_l^\dagger r_l}{p_l^\dagger Gp_l},&
y_{l+1}&=y_l+a_lp_l,&
r_{l+1}&=r_l-a_l Gp_l,\nonumber\\
b_l&=\frac{r_{l+1}^\dagger r_{l+1}}{r_l^\dagger r_l},&
p_{l+1}&=r_{l+1}+b_lp_l .
\label{eq:cg}
\end{align}
The inner stopping test is $\|r_{l+1}\|_2/\|v\|_2<10^{-11}$, with at most $100$ updates per shift.
The iteration count reported for the rational method adds the updates over all $16$ solves, which use successive right-hand sides.
\\

\noindent
For each shifted equation, the solver can measure its progress without knowing the exact solution.
For a trial solution of a shifted equation, substituting it back into that equation gives the residual, the difference between its prescribed and computed right-hand sides.
For a nonzero right-hand side $v$, let $y$ solve $Gy=v$ exactly and let $\widetilde y$ be its computed approximation, with $G=X+\delta_j\id$ for $1\leq j\leq p$.
If $r=v-G\widetilde y$, subtracting the two equations gives $y-\widetilde y=G^{-1}r$.
The norm bound $\|y-\widetilde y\|_2\leq\|G^{-1}\|_2\|r\|_2$, together with $\|v\|_2\leq\|G\|_2\|y\|_2$, gives
\begin{equation}
\frac{\|y-\widetilde y\|_2}{\|y\|_2}
\leq\frac{R+\delta_j}{1+\delta_j}
\frac{\|r\|_2}{\|v\|_2}.
\label{eq:shiftresidual}
\end{equation}
The prefactor bounds $\|G\|_2\|G^{-1}\|_2$ because the eigenvalues of $X$ lie in $[1,R]$ and addition of $\delta_j\id$ shifts them all by $\delta_j$.
This bound concerns one linear solve, while Eq.~\eqref{eq:fft} compares the final inverse-square-root vector with its Fourier value after all the solves and products have been performed.

\subsection{Schur--Krylov and Schur--Zolotarev Methods}\label{sec:schur}
\noindent
Reorder the sites so that even time indices come first and odd time indices come second, retaining both spins.
Let $e$ and $o$ denote these two sets, and let $P$ be the permutation matrix implementing the reorder.
The block matrix and its Schur complement are
\begin{equation}
PAP^{\mathsf T}=
\begin{pmatrix} A_{ee}&A_{eo}\\ A_{oe}&A_{oo}\end{pmatrix},
\qquad
S=A_{ee}-A_{eo}A_{oo}^{-1}A_{oe}.
\label{eq:schur}
\end{equation}
To obtain $S$, solve the odd rows of a linear system for the odd components and substitute the result into the even rows, leaving $\mathcal N/2=\nt$ entries on an even chain.
For a nonzero vector $b_S$ on the retained sites, both reduced methods target $S^{-1/2}b_S$.
\\

\noindent
Fix the field on the even sites and allow its values on the odd sites to vary.
The full positive quadratic form then has a minimum over the odd values, and the value at that minimum is the quadratic form of $S$.
Completing the square gives both this interpretation and a proof that $S$ is positive.
Since $A$ is positive definite, $A_{oo}$ is positive definite as well, as seen by evaluating the quadratic form on a vector supported only on odd sites.
For any odd-site vector $w$, set $w_*= -A_{oo}^{-1}A_{oe}v$.
Expanding the block product in Eq.~\eqref{eq:schur} and completing the square gives
\begin{equation}
\binom{v}{w}^{\!\dagger} PAP^{\mathsf T}\binom{v}{w}
=v^\dagger Sv+(w-w_*)^\dagger A_{oo}(w-w_*).
\label{eq:schurminimum}
\end{equation}
The second term is nonnegative and vanishes only at $w=w_*$, so $v^\dagger Sv$ is the minimum over all odd-site vectors.
For $v\ne0$, this minimum is at least $\lambda_{\min}(\|v\|_2^2+\|w_*\|_2^2)$, and evaluating the same quadratic form at $w=0$ bounds the minimum above by $\lambda_{\max}\|v\|_2^2$.
Thus, all eigenvalues of $S$ lie in the positive full spectral interval $[\lambda_{\min},\lambda_{\max}]$.
\\

\noindent
The weight itself also has a simple expression after the odd sites are eliminated.
Subtract $A_{eo}A_{oo}^{-1}$ times the odd block row of Eq.~\eqref{eq:schur} from its even block row.
This row operation preserves the determinant and leaves the upper blocks $S$ and zero, so the determinant of the resulting block triangular matrix is $\det S\,\det A_{oo}$.
For the uniform chain with even $\nt$, every nearest-neighbor hop connects opposite parities, and the odd diagonal block for spin $s$ is $\kappa_s\id$ on $\nt/2$ sites.
Taking the positive square root of the determinant of $A=MM^\dagger$ therefore gives
\begin{equation}
\det M=\sqrt{\det A}
=\left(\prod_{s=1}^{2}\kappa_s^{\,\nt/4}\right)\sqrt{\det S}.
\label{eq:schurweight}
\end{equation}
The power $\nt/4$ comes from the $\nt/2$ eliminated sites in each spin followed by the square root.
This scalar factorization needs only the product of eigenvalues. In contrast, the full vector $A^{-1/2}b$ also depends on how the input projects onto its eigenvectors.
\\

\noindent
A simple identity explains exactly what the reduced inverse square root retains for a source on the even sites.
Write $Y=(PAP^{\mathsf T})^{-1/2}$ and split it into blocks using the same even-odd ordering as in Eq.~\eqref{eq:schur}.
For an even-site source $v$ and zero odd-site source, solving the odd row of $(PAP^{\mathsf T})y=(v,0)^{\mathsf T}$ gives $y_o=-A_{oo}^{-1}A_{oe}y_e$.
Substitution into the even row gives $y_e=S^{-1}v$, so $[(PAP^{\mathsf T})^{-1}]_{ee}=S^{-1}$.
Since $Y^2=(PAP^{\mathsf T})^{-1}$ and $Y_{eo}=Y_{oe}^\dagger$, taking the even block gives
\begin{align}
S^{-1}&=Y_{ee}^2+Y_{oe}^\dagger Y_{oe},\nonumber\\
\|S^{-1/2}v\|_2^2
&=\|Y_{ee}v\|_2^2+\|Y_{oe}v\|_2^2
=\left\|Y\binom{v}{0}\right\|_2^2 .
\label{eq:schurnorm}
\end{align}
For this even-site input, the reduced vector has the same Euclidean norm as the full vector.
Squaring the norm sums the squared magnitudes over all entries, so it loses information about which sites carry them.
The discrepancy between its squared norm and the squared norm on the even sites alone is precisely the contribution of the odd sites.
This calculation applies to any Hermitian positive-definite matrix with the stated partition.
\\

\noindent
For a two-component example, take $A_{ee}=A_{oo}=5$, $A_{eo}=A_{oe}=4$, and $v=1$.
The symmetric and antisymmetric vectors $(1,1)^{\mathsf T}$ and $(1,-1)^{\mathsf T}$ have eigenvalues $9$ and $1$, respectively.
Expanding $(1,0)^{\mathsf T}$ as half the sum of these vectors and multiplying by the respective inverse square roots $1/3$ and $1$ gives the full output $(2/3,-1/3)^{\mathsf T}$.
Eliminating the odd component first gives $S=5-4^2/5=9/5$, so the reduced output is $\sqrt5/3$.
Squaring and adding the two full-output components gives $4/9+1/9=5/9$, exactly the square of the reduced output.
Comparing the even-site amplitudes gives $2/3$ and $\sqrt5/3$, since the full vector also places a nonzero amplitude on the odd site.
\\

\noindent
The matrix-free implementation applies $S$ without assembling its entries.
It does so by multiplying by $A_{oe}$, solving with $A_{oo}$, and subtracting $A_{eo}$ times the solution from $A_{ee}v$.
Each temporal hop connects opposite parities, so $A_{oo}$ in Eq.~\eqref{eq:stencil} is diagonal in these runs.
The CPU prepares a sparse factorization into lower and upper triangular factors (LU), whose successive linear solves apply $A_{oo}^{-1}$.
On the GPU, the diagonal solve divides each vector entry by its corresponding diagonal coefficient.
Both Schur algorithms reuse the same preparation for a given matrix.
\\

\noindent
Schur--Krylov uses Eqs.~\eqref{eq:lanczos} and \eqref{eq:krylov} with $S$ and $b_S$.
For the reduced calculation, the reported stopping quantity is the posterior indicator $\rho_k=\beta_{k+1}|y_k^{(k)}|/\|x_k\|_2$, where $y_k^{(k)}$ is the last projected coefficient.
Schur--Zolotarev applies the rational function to $X=S/\lambda_-$ using the same $16$ successive shifted solves, with $\lambda_-=\max(\lambda_{\min}/4,10^{-12})$ and $\lambda_+=2\lambda_{\max}$ in the reported runs.
Its diagnostic is the largest relative CG residual among the shifts, with residual meaning the norm of the unsatisfied part of a linear equation divided by the norm of its source.
Both methods use an outer threshold of $10^{-8}$.
The rational indicator measures how closely the separate shifted equations were solved.
\\

\noindent
The Lanczos indicator also has a direct geometric meaning.
For the reduced iteration, let $V_k$ be its orthonormal basis and $H_k=V_k^\dagger S V_k$ its projected matrix.
In exact arithmetic, Eq.~\eqref{eq:lanczos} expresses each of the first $k-1$ columns of $S V_k$ using vectors already in $V_k$.
Only the last column can have a component outside this space, equal to $\beta_{k+1}v_{k+1}$.
For a step with $\beta_{k+1}>0$, write $x_k=V_k y^{(k)}\ne0$ and let $e_k$ be the last unit vector in $k$ dimensions.
Multiplying the column identity by $y^{(k)}$ gives its consequence for the iterate,
\begin{align}
S V_k-V_k H_k&=\beta_{k+1}v_{k+1} e_k^{\mathsf T},\nonumber\\
\frac{\|Sx_k-V_k H_k y^{(k)}\|_2}{\|x_k\|_2}
&=\frac{\beta_{k+1}|y_k^{(k)}|}{\|x_k\|_2}=\rho_k .
\label{eq:schurindicator}
\end{align}
If $\beta_{k+1}=0$, the space is invariant, the left side of the second line vanishes, and the recurrence stops.
This identity explains what the reduced Lanczos stopping test measures, namely the component of $Sx_k$ outside the current basis relative to the length of $x_k$.
Testing the error in the reduced output vector itself requires a reference for $S^{-1/2}b_S$, supplied on the uniform chain by the waves in Sec.~\ref{sec:schurcheck}.
\\

\noindent
The distinction between the full and reduced targets can be seen directly from a shifted inverse.
For $t>0$, odd-site elimination gives the even block
\begin{equation}
\big[(PAP^{\mathsf T}+t\id)^{-1}\big]_{ee}
=\big[A_{ee}+t\id-A_{eo}(A_{oo}+t\id)^{-1}A_{oe}\big]^{-1}.
\label{eq:shiftedschur}
\end{equation}
At $t=0$, the right side is $S^{-1}$.
For $t>0$, the shift also enters the eliminated block.
For any positive-definite $A$, spectral diagonalization gives
\begin{equation}
A^{-1/2}=\frac{1}{\pi}\int_0^\infty
t^{-1/2}(A+t\id)^{-1}\,\dd t .
\label{eq:resolvent}
\end{equation}
On a positive scalar eigenvalue $\lambda$, the substitution $t=\lambda u^2$ gives $2\int_0^\infty(1+u^2)^{-1}\dd u=\pi$ after extracting $\lambda^{-1/2}$.
Consequently, taking the even block of the full inverse square root involves all the shifted complements in Eq.~\eqref{eq:shiftedschur}, whereas applying $S^{-1/2}$ involves just $S+t\id$ in the resolvent.

\subsection{Exact Fourier Check for Reduced Target}\label{sec:schurcheck}
\noindent
A source placed only on even sites can produce a full response on odd sites because adjacent sites are coupled.
The reduced operation returns only one amplitude per pair of sites.
A four-site chain first lets us see the two outputs directly in the site basis.
\\

\noindent
If the input is nonzero at just one site, do its two neighbors receive the same sign?
Put a unit input $e_0=(1,0,0,0)^{\mathsf T}$ at site zero of a four-site massless chain at zero chemical potential and choose either spin.
In this case, Eq.~\eqref{eq:stencil} gives $A_s=2\id-C$ with $C=T+T^{\mathsf T}$, where $T$ is the signed forward shift.
Since $T^4=-\id$, we have $T^{-2}=-T^2$ and hence $C^2=2\id$.
Since $C$ is real and symmetric and has trace zero, its eigenvalues are $+\sqrt2$ and $-\sqrt2$, giving $2-\sqrt2$ and $2+\sqrt2$ for $A_s$.
\\

\noindent
Write $A_s^{-1/2}=\alpha\id+\beta C$, since a linear function of $C$ suffices to match the desired values at its two eigenvalues.
Solving $\alpha\pm\sqrt2\,\beta=(2\mp\sqrt2)^{-1/2}$ gives $\alpha=\sqrt{2+\sqrt2}/2$ and $\beta=\sqrt{2-\sqrt2}/(2\sqrt2)$.
In the even--odd ordering, $C$ connects opposite parities and $C^2=2\id$ gives $C_{eo}C_{oe}=2\id$ on the two even sites.
The odd diagonal block of $A_s$ is $2\id$, so eliminating it leaves $S_s=2\id-C_{eo}C_{oe}/2=\id$.
Because $Ce_0=(0,1,0,-1)^{\mathsf T}$ in the original site order, the two exact outputs are
\begin{equation}
A_s^{-1/2}e_0=(\alpha,\beta,0,-\beta)^{\mathsf T},\qquad
S_s^{-1/2}(1,0)^{\mathsf T}=(1,0)^{\mathsf T}.
\label{eq:fourimpulse}
\end{equation}
The full vector places a fraction $2\beta^2=(2-\sqrt2)/4\simeq0.1464$ of its squared norm on the two odd neighbors, with opposite signs because one neighbor lies across the time boundary.
Both vectors have unit norm, but the full vector has amplitude $\alpha\simeq0.9239$ at its starting site, while the reduced vector has amplitude 1 there.
The difference between these two outputs is present before any numerical approximation is made.
\\

\noindent
For any even $\nt$, group sites $2j$ and $2j+1$ into one cell, with $j=0,\ldots,\nt/2-1$.
For $q=q_k$ with $0\leq k<\nt/2$, the two full waves at $q$ and $q+\pi$ agree at every even site and have opposite phases at every odd site.
In spin sector $s=1,2$, their full eigenvalues are $\Lambda_s(q)=\kappa_s+2\tau_s\cos q$ and $\Lambda_s(q+\pi)=\kappa_s-2\tau_s\cos q$, respectively.
Eliminating the odd amplitude leaves the positive eigenvalue
\begin{equation}
\Lambda_s^{\rm red}(q)=\kappa_s-\frac{4\tau_s^2\cos^2q}{\kappa_s}
=\frac{\Lambda_s(q)\Lambda_s(q+\pi)}{\kappa_s}>0 .
\label{eq:schurspectrum}
\end{equation}
A unit wave initially supported on even sites is an equal superposition of the two full waves.
Set $u_s=\Lambda_s(q)^{-1/2}$ and $v_s=\Lambda_s(q+\pi)^{-1/2}$.
The full even-site amplitude is their arithmetic mean $(u_s+v_s)/2$, while the reduced amplitude is their root mean square $\sqrt{(u_s^2+v_s^2)/2}$.
The difference comes from the odd-site component of the full output, whose squared norm is included in Eq.~\eqref{eq:schurnorm}.
\\

\noindent
For spin $1$ at $\nt=2048$, $q=\pi/\nt$, $\mh=1/2$, and $\muh=\pi/16$, the full even-site amplitude is $1.93241$ and the reduced amplitude is $2.26203$ to the displayed precision.
The reduced amplitude is about $17.1\%$ larger, and the odd sites carry $27.02\%$ of the squared norm of the full output.
Appendix~\ref{app:cellwaves} derives both amplitudes and the sharp upper bound on the odd-site fraction for any nonzero even-site source in a fixed spin sector.
\\

\noindent
The shifted systems in Eq.~\eqref{eq:shiftedschur} do allow reconstruction of the full vector if both source parities are retained.
For $t>0$, let $G_o(t)=A_{oo}+t\id$ and $S(t)=A_{ee}+t\id-A_{eo}G_o(t)^{-1}A_{oe}$.
Solving $(PAP^{\mathsf T}+t\id)y=Pb$ with $Pb=(b_e,b_o)^{\mathsf T}$ gives
\begin{align}
y_e&=S(t)^{-1}\big[b_e-A_{eo}G_o(t)^{-1}b_o\big],\nonumber\\
y_o&=G_o(t)^{-1}\big[b_o-A_{oe}y_e\big].
\label{eq:reconstruct}
\end{align}
The second line solves the odd row, and inserting it into the even row gives the first line.
Integrating the two components with the weight in Eq.~\eqref{eq:resolvent} and undoing the permutation returns $A^{-1/2}b$.
The reduced timings in Sec.~\ref{sec:timing} cover application of the unshifted Schur matrix function $S^{-1/2}$ to its own source.

\section{CPU and GPU Benchmarks}\label{sec:timing}
\noindent
The timing study uses $\mh=0.5$ and chemical-potential input $n_\mu=1$, with the benchmark convention $h=\exp(-n_\mu\pi/16)$.
Thus, the hopping factor corresponds to $\muh=\pi/16$, while Sec.~\ref{sec:measure} varied $\muh$ over three points.
All four methods use complex double precision, with $64$ bits each for the real and imaginary parts.
At $\nt=2048,4096,8192,16384$, each comparison uses methods from the same recorded batch.
\\

\noindent
The CPU implementation uses SciPy sparse matrices on a host with about $16$ GiB of memory, and the GPU implementation uses CuPy and cuSPARSE on an NVIDIA RTX 3080 with $10$ GiB of device memory.
A gibibyte (GiB) is $2^{30}$ bytes.
For every entry, the recorded time is $T=T_{\rm setup}+T_{\rm apply}$, in seconds, with the common CSR matrix construction recorded separately and excluded.
The full methods record zero separate setup time.
For Zolotarev, coefficient generation and all shifted solves contribute to the application time.
Each Schur total includes one complete block setup, and both methods are charged the same setup time.
GPU timing includes stream synchronization so that work has finished when the timer stops.
Thus, each reported total charges the stated setup cost once for a single input vector.
\\

\noindent
At a given size, the full task returns one number per spin at every time site, and the reduced task returns one number per spin at every even time site.
The ratios in Tabs.~\ref{tab:full} and \ref{tab:schur} compare processors for the same requested vector, whose entries can differ between the two tasks as Eq.~\eqref{eq:fourimpulse} illustrates.
Appendix~\ref{app:cellwaves} gives the wave amplitudes that distinguish the full and reduced outputs and the reduced eigenvalues used to interpret the iteration counts.

\subsection{Recorded Times by Processor}\label{sec:processors}
\begingroup
\setlength{\intextsep}{6pt plus 1pt minus 1pt}
\captionsetup{skip=5pt}
\noindent
Each row of Tabs.~\ref{tab:cpu} and \ref{tab:gpu} fixes the length of the time chain.
Read the left pair of columns to compare algorithms producing the full vector of $2\nt$ entries, and the right pair to compare algorithms producing the reduced vector of $\nt$ entries.
Within each pair, the shorter time appears in bold.

\begin{table}[H]
\centering
\caption{CPU time in seconds for setup and one application to an input vector.
The two left columns compare methods for the full vector $A^{-1/2}b$, and the two right columns compare methods for the reduced vector $S^{-1/2}b_S$.
At all four sizes, Zolotarev is faster for the full vector, and Krylov is faster for the reduced vector.}
\label{tab:cpu}
\begin{tabular}{r@{\hspace{1.6em}}rr@{\hspace{1.8em}}rr}
\toprule
& \multicolumn{2}{c}{Full action (s)} & \multicolumn{2}{c}{Reduced Schur (s)}\\
\cmidrule(lr){2-3}\cmidrule(l){4-5}
$\nt$ & Krylov & Zolotarev & Krylov & Zolotarev\\
\midrule
2048  & 0.1057 & \textbf{0.08154} & \textbf{0.02179} & 0.08803\\
4096  & 0.2191 & \textbf{0.1252}  & \textbf{0.03867} & 0.1256\\
8192  & 0.4981 & \textbf{0.1897}  & \textbf{0.07113} & 0.2005\\
16384 & 3.008  & \textbf{0.4956}  & \textbf{0.3473}  & 0.4260\\
\bottomrule
\end{tabular}
\end{table}
\begin{table}[H]
\centering
\caption{GPU time (seconds) for setup and one application on an RTX 3080.
For the full vector, Krylov is faster at the first three sizes, and Zolotarev is faster at $\nt=16384$.
For the reduced vector, Schur--Krylov gives the shorter time in every row.}
\label{tab:gpu}
\begin{tabular}{r@{\hspace{1.6em}}rr@{\hspace{1.8em}}rr}
\toprule
& \multicolumn{2}{c}{Full action (s)} & \multicolumn{2}{c}{Reduced Schur (s)}\\
\cmidrule(lr){2-3}\cmidrule(l){4-5}
$\nt$ & Krylov & Zolotarev & Krylov & Zolotarev\\
\midrule
2048  & \textbf{0.1327} & 0.3328 & \textbf{0.05133} & 0.3081\\
4096  & \textbf{0.1340} & 0.3336 & \textbf{0.05235} & 0.3086\\
8192  & \textbf{0.1367} & 0.3498 & \textbf{0.05303} & 0.3124\\
16384 & 0.5354 & \textbf{0.3349}  & \textbf{0.06357} & 0.3146\\
\bottomrule
\end{tabular}
\end{table}
\endgroup

\subsection{Comparisons at Fixed Computational Target}\label{sec:winners}
\begingroup
\setlength{\intextsep}{6pt plus 1pt minus 1pt}
\captionsetup{skip=5pt}
\noindent
Tab.~\ref{tab:full} gives the shortest full-action time on each processor.
Zolotarev leads on the CPU at every selected size.
On the GPU, Krylov leads through $\nt=8192$, then takes $0.5354$ s at $\nt=16384$ compared with $0.3349$ s for Zolotarev.
Krylov takes $60$ steps at each size, so the timing increase occurs at a fixed number of iterations.
To read the last column, hold the vector fixed and divide the shorter CPU time by the shorter GPU time.
A ratio of one would be a tie, and a ratio above one favors the GPU.
For example, at $\nt=8192$, the same full vector takes $0.1897$ s on the faster CPU method and $0.1367$ s on the faster GPU method, giving a ratio of $1.388$ after rounding.
\\

\begin{table}[H]
\centering
\caption{Shortest recorded time in seconds to compute the full vector $A^{-1/2}b$ on each processor.
The ratio divides the CPU time by the GPU time, so a value above one means that the GPU finished first.
The faster processor changes between $\nt=4096$ and $\nt=8192$ for these runs.}
\label{tab:full}
\begin{tabular}{r@{\hspace{1.25em}}lr@{\hspace{1.2em}}lr@{\hspace{1em}}r}
\toprule
& \multicolumn{2}{c}{CPU} & \multicolumn{2}{c}{GPU} & \\
\cmidrule(lr){2-3}\cmidrule(lr){4-5}
$\nt$ & Method & $T$ (s) & Method & $T$ (s) & Ratio\\
\midrule
2048  & Zolotarev & 0.08154 & Krylov    & 0.1327 & 0.614\\
4096  & Zolotarev & 0.1252  & Krylov    & 0.1340 & 0.934\\
8192  & Zolotarev & 0.1897  & Krylov    & 0.1367 & 1.388\\
16384 & Zolotarev & 0.4956  & Zolotarev & 0.3349 & 1.480\\
\bottomrule
\end{tabular}
\end{table}

\noindent
Tab.~\ref{tab:schur} gives the corresponding times for the reduced vector.
Schur--Krylov leads on both processors at all four sizes.
The CPU is quicker at $\nt=2048$ and $4096$, and the GPU is quicker at $\nt=8192$ and $16384$.
At $\nt=16384$, dividing $0.3473$ s on the CPU by $0.06357$ s on the GPU gives a time ratio of $5.46$ for the same reduced target.
\\

\begin{table}[H]
\centering
\caption{Shortest recorded time in seconds to compute the reduced vector $S^{-1/2}b_S$ on each processor.
Schur--Krylov gives both times in every row.
At $\nt=16384$, the CPU time divided by the GPU time is $5.463$ for this reduced vector.}
\label{tab:schur}
\begin{tabular}{r@{\hspace{1.25em}}lr@{\hspace{1.2em}}lr@{\hspace{1em}}r}
\toprule
& \multicolumn{2}{c}{CPU} & \multicolumn{2}{c}{GPU} & \\
\cmidrule(lr){2-3}\cmidrule(lr){4-5}
$\nt$ & Method & $T$ (s) & Method & $T$ (s) & Ratio\\
\midrule
2048  & Schur--Krylov & 0.02179 & Schur--Krylov & 0.05133 & 0.425\\
4096  & Schur--Krylov & 0.03867 & Schur--Krylov & 0.05235 & 0.739\\
8192  & Schur--Krylov & 0.07113 & Schur--Krylov & 0.05303 & 1.341\\
16384 & Schur--Krylov & 0.3473  & Schur--Krylov & 0.06357 & 5.463\\
\bottomrule
\end{tabular}
\end{table}
\endgroup

\noindent
For the full vector, the Fourier decomposition gives an independent reference with which to compare each output.
The full Krylov calculation takes $60$ Lanczos steps at each size on both processors, and its relative Fourier errors range from $9.747\times10^{-9}$ to $9.938\times10^{-9}$.
The full Zolotarev calculation takes $657$ CG updates in total, with relative Fourier errors from $2.417\times10^{-11}$ to $2.465\times10^{-11}$.
The reduced Krylov runs take $31$ Lanczos steps, while the reduced rational runs take $433$ shifted CG updates at $\nt=2048$ and $434$ at the other three sizes.
For Schur--Krylov, the reported indicator measures the part of a projected matrix operation that leaves the chosen basis.
For Schur--Zolotarev, it is the largest relative residual among the shifted linear solves.
The reported indicators are below $8.0\times10^{-9}$ and $1.0\times10^{-11}$, respectively, at all four sizes.
An iteration of a full Lanczos projection and an update of an individual shifted system involve different work, so elapsed time supplies the direct performance comparison.
\\

\noindent
The free-chain spectrum provides additional context for the iteration counts.
All four benchmark sizes are divisible by four, so the largest $\cos^2 q$ on the cell grid is $\cos^2(\pi/\nt)$ and the smallest is $\sin^2(\pi/\nt)$.
These extrema follow because the allowed angles closest to $0$ and $\pi/2$ are each a distance $\pi/\nt$ from those points.
Inserting the extrema into Eq.~\eqref{eq:schurspectrum} gives the smallest and largest reduced eigenvalues for each spin.
Taking the extrema over both spins and dividing the largest eigenvalue by the smallest gives a condition number of $14.97$ to two decimal places for the reduced matrix at each reported size.
For the full matrix, Eq.~\eqref{eq:bounds} gives $52.08$ to the same precision.
The reduced matrix therefore covers a narrower eigenvalue range. At the same time, the reported times also depend on the stopping tests, setup costs, and work performed at each step.

\section{Discussion and Conclusion}\label{sec:discussion}
\noindent
A single fermion flavor can have positive statistical weight even when its lattice Dirac matrix has complex eigenvalues.
A fermion field must return with a minus sign after one circuit of Euclidean time, and this determines which waves fit on a uniform grid.
With an even number of sites, every wave pairs with a distinct wave of opposite momentum in the same spin component.
Multiplying their eigenvalues gives a positive squared magnitude for every real mass and chemical potential, with either forward or backward hopping.
On an odd chain, one wave at momentum $\pi$ is its own partner, and the two spin contributions of that wave decide the sign.
On a circle of fixed circumference $L$, the smallest allowed time frequency is $\pi/L$.
At $|m|=|\mu|$, the smallest singular value on the even chain approaches this frequency as the lattice spacing tends to zero.
\\

\noindent
When the mass changes from site to site, the sign can be found without assigning momenta.
In each spin sector, the determinant is the sum of just two terms, the product of all on-site amplitudes and the weight of one circuit around time.
The product of the two spin sums gives a quadratic polynomial in the winding weight by Eq.~\eqref{eq:monicchain}.
A simple positive root of this polynomial separates opposite signs. In contrast, a double root gives zero with positive weight on both sides.
With unrestricted real site masses, four exact magnitudes at distinct winding weights determine the signed weight everywhere, and three need not suffice.
For masses that all have the same sign, three exact magnitudes suffice.
If the masses are nonnegative and only their sum is fixed, Eq.~\eqref{eq:massallocationthreshold} gives the first sum at which any distribution can have zero weight.
At zero chemical potential, that sum is two in lattice units for every even chain length, and every larger sum admits both a positive-weight and a negative-weight distribution.
\\

\noindent
At fixed circumference, reducing the lattice spacing distinguishes the information contained in a determinant from that contained in a two-point function.
After dividing by the massless determinant at the same source, the continuum answer depends only on the integrals of the mass and temporal source around the circle, as Eq.~\eqref{eq:profilecontinuum} shows.
A local disturbance carries more information because the path from the source to the observer samples only the intervening arc.
Already at finite spacing, the change in the signed response across one link for each spin determines that link's strength and the mass at its starting site whenever the two spin inverses exist.
In continuous time, the same information appears in the sum and difference of the two logarithmic slopes of the response.
At finite spacing, the leading difference between the forward and backward normalized weights depends on the integral of the squared mass, and changes sign when the temporal source is reversed.
For a mass that changes sign halfway around the circle, averaging the two orientations still leaves a correction linear in the spacing.
\\

\noindent
Adding a spatial direction changes what a pair of opposite waves can guarantee.
On a uniform grid with even temporal size, each pair still gives a nonnegative weight. However, the time and space contributions to its spin determinant can cancel exactly.
On the massless two-by-four grid at zero chemical potential and equal hopping strengths, adding a dimensionless mass $u$ at one site changes the weight to $-160u^2$.
If a positive total mass is shared between the two time sites of the same spatial column, Eq.~\eqref{eq:eightimbalance} gives the exact fraction that can be moved before the sign reverses.
Spreading a sufficiently small fraction of either allocation over all eight sites preserves its strict sign and gives every site a positive mass.
For forward hopping, placing two equal masses on the same time slice two spatial steps apart gives negative weight when those masses are sufficiently small and nonzero.
For general weak mass patterns on two time slices with the spatial size divisible by four under these same conditions, the difference between the total masses on the two alternating sets of sites decides whether the leading term is negative.
When the totals agree, propagation through intermediate waves gives a positive fourth-order term for every nonzero pattern.
\\

\noindent
On larger grids, it matters which zero waves a mass profile can reach.
If a linear combination of zero waves vanishes at every site where a mass is added, that combination remains a zero wave at every mass amplitude.
On a twelve-by-twelve grid with two zero modes, a modulation can couple one pair of waves directly and a second pair through intermediate waves.
This mechanism makes the determinant negative even while the mass remains positive at every site.
A separate way to follow the sign is to propagate a full spatial slice once around time.
The negative real eigenvalues of the resulting matrix locate the chemical potentials at which the determinant vanishes, and a sign reversal occurs when the corresponding root has odd multiplicity.
On the four-site example of Eq.~\eqref{eq:foursign}, varying only the chemical potential changes the weight from $65$ to $-35$.
\\

\noindent
Repeating a pattern at fixed spacing and refining a grid at fixed physical size answer different questions.
Repeating the pattern an even number of times at fixed spacing lengthens the time circle and gives nonnegative weight in the two-dimensional model of Sec.~\ref{sec:return}.
The second operation adds more sampling points to the same mass and source profiles.
If both bounded profiles vary only in time, sufficiently fine even-time grids have nonnegative weight at fixed physical lengths and fixed positive spatial hopping strength in time-lattice units.
For the smooth positive mass of Eq.~\eqref{eq:coarseprofile}, forward time hopping gives negative weight on the two-by-two and six-by-six grids but positive weight on the four-by-four grid.
Backward time hopping gives negative weight only on the six-by-six grid in this sequence, and all four choices of hopping directions give nonnegative weight on every even square grid of size eight or larger.
\\

\noindent
The uniform-chain simulations measure fluctuations of an auxiliary field whose Gaussian normalization equals the single-flavor determinant.
At the simulated mass, neighboring field values have a negative correlation in each spin sector, and the antiperiodic boundary fixes how that correlation changes with lattice size.
Across the eight figures, the largest absolute differences between the reported means and the exact predictions are $0.00184$ on the CPU and $0.00264$ on the GPU.
The same fluctuations can be used in reverse to recover the determinant and, for a specified hopping direction, the mass and chemical potential in lattice units.
On two sites, the on-site variances are distances to two fixed points, and the position where the circles of those radii intersect above the horizontal axis gives the mass and hopping factor.
On longer even chains, the variance and the neighboring-site correlation first determine the relative sizes of the wave fluctuations.
Applied to rounded CPU measurements at inputs $0.5$ and $\pi/8\simeq0.39270$, the inversion gives $0.50039$ and $0.39225$, respectively.
If the hopping direction is unknown, the sign of a nonzero local fermion response distinguishes the two choices.
\\

\noindent
The numerical comparison asks how quickly each method returns a specified vector, either on every site or on the even sites after eliminating the odd ones.
On a four-site massless chain, a unit source placed on one even site sends about $14.6\%$ of the squared full output norm to its two odd neighbors. At the same time, the reduced operation returns the input on the two even sites.
For the lowest wave of the first spin at $\nt=2048$ and the benchmark parameters, the odd sites carry $27.02\%$ of the squared output norm, and the reduced amplitude exceeds the full even-site amplitude by $17.1\%$.
Full Zolotarev is fastest on the CPU at all four tested sizes. In contrast, the fastest full GPU method changes from Krylov at $\nt=8192$ to Zolotarev at $\nt=16384$.
Schur--Krylov gives the shortest reduced times on both processors at all four sizes.
At $\nt=16384$, the fastest CPU time divided by the fastest GPU time is $1.480$ for the full vector and $5.463$ for the reduced vector.
\\

\noindent
The fixed-volume result leaves open what happens when a smooth positive mass varies in space and time.
Spatial variation couples the opposite spatial waves that could be treated independently in the refinement proof.
At fixed real chemical potential, physical lengths, and positive relative hopping strength, can such a fixed profile have negative weight on arbitrarily fine grids with an even number of time sites?
The finite-grid examples identify which waves to examine. At the same time, a conclusion about the continuum requires control of those waves as both spacings decrease.
\\

\noindent
The time circle and the eight-site grid show how the allowed paths of one fermion flavor determine the sign of its weight.
On the uniform even time circle, two opposite waves within that flavor supply a positive contribution, and the resulting weight can be recovered from fluctuations at one site and its neighbor.
On a nonuniform chain, following a response between neighboring sites reveals which mass and hopping strength the field encounters there, even when the total weight alone leaves those values undetermined.
Coupling chains in space also makes the sign sensitive to where mass is placed.
For example, on the eight-site grid with zero chemical potential and equal hopping strengths, one unit of total mass shared equally over all sites gives a determinant of about $0.311$ in lattice units.
Giving one site $9/16$ and each of the other seven sites $1/16$ gives about $-39.50$ by directly substituting these masses into the diagonal of the matrix in Eq.~\eqref{eq:masslesssite}.
The same flavor can therefore give opposite weights at fixed hopping and fixed total mass, and the sign records how its waves sample the mass at individual sites.

\section*{Acknowledgments}
\noindent
HZ acknowledges the National Natural Science Foundation of China (Grants No. 12635009 and 12675175). 
CTM thanks Nan-Peng Ma for his encouragement.

\appendix
\numberwithin{equation}{section}
\renewcommand{\theHequation}{appendix.\Alph{section}.\arabic{equation}}

\section{Zero Modes and Stability on Chains and Grids}\label{app:uniform}
\noindent
On a uniform grid, each allowed momentum gives a small matrix acting on spin.
Its smallest singular value is the least possible length of the output for an input of unit length.
A perturbation with operator norm smaller than this value keeps the matrix invertible.
We first compute the minimum stretch on a uniform time chain and then use the minimum for independent chains to control the effect of spatial hopping.
The following calculations give that scale near the eight-site zero, identify which finite grids contain a zero, and bound the site masses that preserve positive weight at real chemical potential.

\subsection{Spectral Gap on Uniform Time Chains}\label{app:chaingap}
\noindent
Consider the uniform even time chain of Sec.~\ref{sec:uniformmu}, with spacing $a$, spin signs $g_1=1$, $g_2=-1$, and momenta $q_k=(2k+1)\pi/\nt$ for $0\leq k<\nt$.
Write $B_\epsilon$ for the uniform time-chain matrix, with $\epsilon=1$ for forward and $\epsilon=-1$ for backward hopping, and set $r_\epsilon=\exp(-\epsilon a\mu)$.
For spin $s=1,2$ on wave $k=0,\ldots,\nt-1$, the imaginary part of its eigenvalue is $g_s r_\epsilon\sin q_k/a$ in both cases.
The allowed momenta on an even chain stay at least $\pi/\nt$ away from a multiple of $\pi$, so $|\sin q_k|\geq\sin(\pi/\nt)$.
The waves and spins give an orthonormal basis, and the smallest factor by which $B_\epsilon$ stretches a unit vector, called its smallest singular value, obeys
\begin{equation}
\sigma_{\min}(B_\epsilon)\geq
\frac{r_\epsilon}{a}\sin\!\left(\frac{\pi}{\nt}\right),
\qquad \nt\geq2\ \text{even},\qquad \epsilon\in\{-1,1\}.
\label{eq:chaingap}
\end{equation}
Indeed, in this basis the squared output length is a sum of squared input amplitudes weighted by squared eigenvalue moduli, each at least the square of the displayed bound.
At fixed real $\mu$ and circumference $L=a\nt$, the lower bound can be written as $(\pi/L)\,r_\epsilon\sin(\pi/\nt)/(\pi/\nt)$.
As $\nt$ tends to infinity through even integers, the last ratio and $r_\epsilon$ both tend to one, giving the limiting bound $\pi/L$.
\\

\noindent
For a specified mass, the distance to zero can be found exactly.
For spin $s\in\{1,2\}$, define $c_{s,\epsilon}=am-\epsilon g_s$ and let $\sigma_{s,\epsilon}$ be the smallest singular value of that spin block of $B_\epsilon$.
Multiplying the spin block by $a$ puts it in lattice units, where its wave eigenvalues are $c_{s,\epsilon}+\epsilon g_s r_\epsilon\exp(\iu\epsilon q_k)$ for $k=0,\ldots,\nt-1$.
They lie on a circle of radius $r_\epsilon$ centered at the real number $c_{s,\epsilon}$.
The squared distance from the origin is $c_{s,\epsilon}^2+r_\epsilon^2+2\epsilon g_s c_{s,\epsilon}r_\epsilon\cos q_k$.
On an even time grid, the two extremes of $\cos q_k$ are $\pm\cos(\pi/\nt)$, so minimizing the last term and completing a square gives
\begin{equation}
a^2\sigma_{s,\epsilon}^2=
\big[|c_{s,\epsilon}|-r_\epsilon\cos(\pi/\nt)\big]^2
+r_\epsilon^2\sin^2(\pi/\nt) .
\label{eq:spingapexact}
\end{equation}
Thus, varying the real mass reaches the lower bound in Eq.~\eqref{eq:chaingap} in this spin sector precisely at $|c_{s,\epsilon}|=r_\epsilon\cos(\pi/\nt)$.
\\

\noindent
At fixed $m,\mu,L$, take $a=L/(2n)$ with $n\in\mathbb N$.
For sufficiently small $a$, $|c_{s,\epsilon}|=1-\epsilon g_sam$, while $r_\epsilon\cos(\pi/\nt)=1-\epsilon a\mu+O(a^2)$.
Dividing the two squares in Eq.~\eqref{eq:spingapexact} by $a^2$ gives $(m-g_s\mu)^2$ from the first and $(\pi/L)^2$ from the second in the limit.
Taking the smaller result over the two spins then gives
\begin{align}
\lim_{n\to\infty}\sigma_{s,\epsilon}
&=\sqrt{(m-g_s\mu)^2+(\pi/L)^2},\nonumber\\
\lim_{n\to\infty}\sigma_{\min}(B_\epsilon)
&=\sqrt{\big(|m|-|\mu|\big)^2+(\pi/L)^2},
\qquad a=L/(2n),\quad n\in\mathbb N .
\label{eq:chaingaplimit}
\end{align}
In physical units, $\pi/L$ is the lowest magnitude of the allowed time momenta on the antiperiodic circle.
Even when $|m|=|\mu|$, this contribution keeps the continuum gap open at finite circumference for either hopping direction.

\subsection{Positivity under Weak Spatial Hopping}\label{app:weakchains}
\noindent
{At zero spatial hopping, each time chain can be treated separately.
If every chain starts with positive weight, turning on a real spatial hopping can change the sign of their combined determinant only by passing through zero.
To bound how large that hopping can be before a zero is possible, we ask how close the uncoupled matrix is to annihilating a field.
Consider a two-dimensional grid with even temporal size $\nt$, $N_1\geq2$ spatial sites, and the spin matrices of Eq.~\eqref{eq:weakgamma}.
At each spatial site $x=0,\ldots,N_1-1$, allow its own temporal profiles $m_{j,x},\mu_{j,x}$ for $j=0,\ldots,\nt-1$.
Use the time spacing $a_0$ and evaluate each chain determinant with Eq.~\eqref{eq:profiledet} or Eq.~\eqref{eq:backprofile}, according to its temporal orientation.
Suppose the chosen profiles and orientations give a strictly positive single-flavor determinant on every chain.
The matrix $\mathcal D_0$ for independent chains is block diagonal in $x$, so its determinant is the product of these positive numbers.
\\

\noindent
Let $T_1$ translate one spatial site with periodic boundary conditions, and introduce a dimensionless strength $0\leq\xi\leq1$ for the spatial derivative.
In units of $a_0$, the full operator is $\mathcal D(\xi)=\mathcal D_0+\xi V$, where $V=(a_0/a_1)\gamma_1\epsilon_1(T_1^{\epsilon_1}-\id)$ acts as the identity on the time label and $\epsilon_1=\pm1$ is fixed throughout space.
For a vector $v$ with $2\nt N_1$ entries, write $\|v\|_2=(v^\dagger v)^{1/2}$, where the dagger denotes conjugate transpose.
The smallest singular value $\sigma_{\rm t}=\min_{\|v\|_2=1}\|\mathcal D_0 v\|_2$ is the smallest factor by which $\mathcal D_0$ can stretch a unit vector.
It is positive because each chain is invertible, and it is the smallest of the corresponding values on the individual chains.
\\

\noindent
The operator norm $\|V\|_2=\max_{\|v\|_2=1}\|Vv\|_2$ can be obtained from the periodic spatial shift even when the chain masses depend on $x$.
On a spatial wave of momentum $2\pi k/N_1$ with $0\leq k<N_1$, the spatial difference without its spacing factor has eigenvalue $\epsilon_1[\exp(2\pi\iu\epsilon_1 k/N_1)-1]$.
Its modulus is the same for both orientations, and $\gamma_1$ preserves the spin norm.
Since the spatial waves form an orthonormal basis, the largest modulus gives
\begin{equation}
\nu_{\rm x}\equiv\|V\|_2
=\frac{2a_0}{a_1}\max_{k=0,\ldots,N_1-1}
\left|\sin\!\left(\frac{\pi k}{N_1}\right)\right| .
\label{eq:spnorm}
\end{equation}
For every unit vector $v$, the triangle inequality gives $\|\mathcal D(\xi)v\|_2\geq\|\mathcal D_0v\|_2-\xi\|Vv\|_2\geq \sigma_{\rm t}-\xi \nu_{\rm x}$.
Thus, the matrix stays invertible all the way from zero spatial hopping to any strength obeying
\begin{equation}
\boxed{\displaystyle 0\leq\xi\leq1,\quad \xi \nu_{\rm x}<\sigma_{\rm t}
\quad\Longrightarrow\quad \det\mathcal D(\xi)>0 .}
\label{eq:weakpositive}
\end{equation}
Its determinant is real because every matrix entry is real, and a continuous real determinant starting from a positive value can change sign only by passing through zero.
The bound applies to the specified profiles through $\sigma_{\rm t}$.
If a family of chain profiles has a common positive lower bound on $\sigma_{\rm t}$ at fixed $a_0/a_1$, Eq.~\eqref{eq:weakpositive} gives an interval valid for the whole family.
\\

\noindent
For the massless grid with $\nt=2$, $N_1=4$, $\mu=0$, and equal spacings in Sec.~\ref{sec:higherpair}, each uncoupled chain has $\sigma_{\rm t}=\sqrt2$ because the two temporal phases are $\pm\iu$.
Eq.~\eqref{eq:spnorm} gives $\nu_{\rm x}=2$, so the bound guarantees positivity for $0\leq\xi<1/\sqrt2$.
To find the exact first zero in the all-forward convention, take the representatives with $q_0=\pi/2$ and write $a=a_0=a_1$.
The four spatial momenta $q_1=0,\pi/2,\pi,3\pi/2$ give $a^2d_1^2=0,-2\iu,4,2\iu$, respectively, while $a^2d_0^2=-2\iu$.
Since the spatial derivative is multiplied by $\xi$, the cancellation $d_0^2+\xi^2d_1^2=0$ first occurs at $\xi=1$, for $q_1=3\pi/2$.
This example quantifies the difference between the guaranteed interval, which also applies to nonuniform profiles, and the sharp result available from momenta on a uniform grid.}

\subsection{Singular Values near Zero Modes}\label{app:stretch}
\noindent
The source response in Eq.~\eqref{eq:nilsource} depends on the direction in which the spin matrix is probed.
An eigenvalue gives the factor multiplying an eigenvector, while a singular value measures how strongly the matrix stretches an input direction.
For the two-component spin representation in two dimensions, we can compute both singular values of a uniform momentum block from its trace and determinant.
Use either hopping orientation on each axis and let $d_\nu=d_{\nu,\boldsymbol\epsilon}(q;\mu)$ for $\nu=0,1$, $B=m\id+\gamma_0d_0+\gamma_1d_1$, and $\Delta=d_0^2+d_1^2$ at the chosen momentum.
The eigenvalues of $B^\dagger B$ are the squared singular values $\sigma_-(q)^2\leq\sigma_+(q)^2$.
For different indices $\nu,\rho\in\{0,1\}$, interchanging the two spin matrices leaves the trace of their product invariant by cyclicity. It reverses sign under anticommutation, so the trace is zero.
Using $\operatorname{tr}\gamma_\nu=0$ and $\gamma_\nu^2=\id$ thus gives $\operatorname{tr}(B^\dagger B)=2(m^2+|d_0|^2+|d_1|^2)$, while $\det(B^\dagger B)=|\det B|^2$.
Hence, with $H(q)=m^2+|d_0|^2+|d_1|^2$, its characteristic polynomial in the squared stretch $t$ is $t^2-2H(q)t+|m^2-\Delta|^2$, and its roots give
\begin{equation}
\sigma_\pm(q)^2=H(q)\pm\sqrt{H(q)^2-|m^2-\Delta|^2},
\qquad \sigma_+(q)\sigma_-(q)=|m^2-\Delta| .
\label{eq:spinorstretch}
\end{equation}
The square roots are real because $B^\dagger B$ is Hermitian and has nonnegative eigenvalues.
\\

\noindent
At $q=(\pi/2,3\pi/2)$ on the all-forward eight-site grid of Sec.~\ref{sec:spinor}, with equal spacings $a$, unit hopping strengths, and $\mu=0$, $\Delta=0$ and $H(q)=m^2+4/a^2$ for a real uniform mass.
The massless block squares to zero, so both eigenvalues of $B$ are $m$.
Substitution in Eq.~\eqref{eq:spinorstretch} gives its two stretches, including the small one written without a subtraction,
\begin{equation}
\sigma_+(q)=\sqrt{m^2+2/a^2}+\sqrt{2}/a,\qquad
\sigma_-(q)=\frac{m^2}{\sqrt{m^2+2/a^2}+\sqrt{2}/a}.
\label{eq:singularsmallmass}
\end{equation}
For $m=0$, one singular value is zero, and the other is $2\sqrt2/a$, so a nonzero spin block annihilates one input direction.
For $0<|am|\ll1$ at fixed $a$, the denominator in $\sigma_-$ approaches $2\sqrt2/a$, and the smallest stretch is approximately $am^2/(2\sqrt2)$.
Thus, the uniform mass shifts both eigenvalues linearly even though the matrix becomes invertible with a smallest stretch quadratic in that mass.
The inverse amplifies a source in its most sensitive direction by $1/\sigma_-(q)$.

\subsection{Lattice Sizes and Zero Modes}\label{sec:gridsizes}
\noindent
A zero at a particular momentum affects a finite uniform grid only if that wave fits its boundary conditions.
Changing the number of sites changes which momenta are available, even at the same hopping strength.
For equal spacings and equal hopping strengths, the extra poles of the two-dimensional massless propagator occur at $(q_0,q_1)=(\pi/2,-\pi/2)$ and its opposite~\cite{Ma:2024zbl}.
At such a pole, entries of the propagator grow without bound as the continuous momentum approaches that point.
We now determine which finite grids contain such a wave and how the answer changes as the strength of spatial hopping varies.
Let $\kappa=\xi a_0/a_1$ be the dimensionless coefficient of the spatial derivative, and set $h=\exp(-a_0\mu)$ for forward time hopping.
For forward differences along both axes, the eigenvalue of the site matrix $\mathcal K$ on a wave $q=(q_0,q_1)$ is
\begin{equation}
z(q;h,\kappa)=h\exp(\iu q_0)-1
+\iu\kappa[\exp(\iu q_1)-1],\qquad
0\leq\kappa\leq a_0/a_1 .
\label{eq:gridcomplex}
\end{equation}
The time component belongs to the antiperiodic grid and the space component to the periodic grid defined in Sec.~\ref{sec:masswaves}.
\\

\noindent
First take $\mu=0$, so $h=1$, and choose both angles in $[0,2\pi)$.
For $\kappa>0$, a zero has $q_1\ne0$, since $q_1=0$ would require the forbidden time momentum $q_0=0$.
Using $\exp(\iu q)-1=2\iu\exp(\iu q/2)\sin(q/2)$ in the equation $z=0$ gives
\begin{equation}
\exp[\iu(q_0-q_1)/2]\,
\frac{\sin(q_0/2)}{\sin(q_1/2)}=-\iu\kappa .
\label{eq:chordphase}
\end{equation}
Both sines are positive, so the complex phase on the left is $-\iu$, forcing $q_1=q_0+\pi$ and $0<q_0<\pi$.
Taking the absolute value then gives $\kappa=\tan(q_0/2)$ because $\sin[(q_0+\pi)/2]=\cos(q_0/2)$.
For any fixed $\kappa>0$, these conditions pick at most one zero of $\mathcal K$.
The full real spin matrix also contains the conjugate wave through Eq.~\eqref{eq:masslesssite}.
\\

\noindent
At $\kappa=1$, the required angles are $q_0=\pi/2$ and $q_1=3\pi/2$.
The time condition reads $2(2k_0+1)=\nt$, and the space condition reads $4k_1=3N_1$, with $0\leq k_0<\nt$ and $0\leq k_1<N_1$.
Consequently, on an even time circle with real unit links, the massless determinant vanishes at $\kappa=1$ exactly when $\nt$ leaves remainder two upon division by four and $N_1$ is divisible by four.
For example, the $2\times4$ grid has this zero, while the $4\times4$ grid has strictly positive massless weight.
\\

\noindent
The same calculation gives every spatial strength with a massless zero on a given grid.
If $N_1$ is odd, the condition $q_1=q_0+\pi$ would require the odd integer $N_1(\nt+2k_0+1)$ to be divisible by the even integer $2\nt$, which is impossible.
If $N_1$ is even, adding $\pi$ permutes its spatial momenta, so the time momentum $q_0=(2k_0+1)\pi/\nt$ must itself lie on the spatial grid.
Write $G=\gcd(2\nt,N_1)$ for the greatest common divisor of the two integers and set $b_{\rm g}=2\nt/G$.
The condition $2\nt\mid N_1(2k_0+1)$, where the vertical bar denotes divisibility, reduces to $b_{\rm g}\mid (2k_0+1)$.
For even $b_{\rm g}$, there are no solutions, while for odd $b_{\rm g}$, the allowed odd multiples below $\nt$ give
\begin{equation}
q_0=\frac{2\pi(2\ell+1)}{G},\qquad
\kappa_\ell=\tan\!\left(\frac{\pi(2\ell+1)}{G}\right),
\qquad \ell=0,\ldots,G/4-1 .
\label{eq:gridstrengths}
\end{equation}
Here, $G$ is divisible by four because $2\nt$ is divisible by four and $b_{\rm g}$ is odd.
If $b_{\rm g}$ is odd, $2k_0+1$ is $b_{\rm g}$ times an odd integer $2\ell+1<G/2$, which gives exactly the displayed range.
Only the values in the hopping range of Eq.~\eqref{eq:gridcomplex} occur in the specified lattice model.
At zero source, reflecting each momentum along its hopping direction and, for opposite orientation signs, conjugating the site symbol preserves all its moduli, as in Sec.~\ref{sec:eight}.
Thus, the same list applies to all four orientations.
\\

\noindent
For equal spacings and $N_1=2\nt$, Eq.~\eqref{eq:gridstrengths} gives the first massless zero at $\xi=\tan[\pi/(2\nt)]$.
An isolated massless chain has smallest dimensionless singular value $2\sin[\pi/(2\nt)]$, since its wave moduli are $2|\sin(q_0/2)|$.
The spatial norm is $2$, so Eq.~\eqref{eq:weakpositive} guarantees positivity up to, but excluding, $\xi=\sin[\pi/(2\nt)]$.
The ratio of the exact first strength to this guaranteed value is $1/\cos[\pi/(2\nt)]$, which tends to one as $\nt$ increases through even integers.
At the exact massless zero, precisely one site wave vanishes, so the diagonal cofactor at any site equals the product of the other eigenvalues divided by $N_{\rm site}$, by the differentiation argument of Eq.~\eqref{eq:eightminor}.
This cofactor is nonzero, and Eq.~\eqref{eq:localdet} gives negative weight for every nonzero mass placed at just one site. 
Hence, even a fixed local mass $0<|a_0m_p|<1$, which leaves every isolated time chain positive, produces negative weight at strengths tending to zero along this sequence of grids.
\\

\noindent
On the $2\times4$ grid with dimensionless mass $u$ at one site, continuity in $\xi$ and the opposite endpoint signs in Eq.~\eqref{eq:eightendpoints} require a first zero $\xi_{\rm c}(u)$ strictly between $0$ and $1$ for $0<|u|<2$.
Its location at small $|u|$ follows from the one wave that vanishes in the massless problem.
Eq.~\eqref{eq:eightsymbol} gives $z(q_*;\xi)=(1-\iu)(\xi-1)$, while $H(\xi)=\prod_{q\in\mathcal P\setminus\{q_*\}}z(q;\xi)$ stays nonzero near $\xi=1$.
In this neighborhood, $\det\mathcal K=z(q_*;\xi)H(\xi)$ and Eq.~\eqref{eq:eightminor} gives $\det\mathcal K_{\widehat p}=H(1)/8+O(|1-\xi|)$.
For $\xi\leq1$ approaching one, the ratio $|\det\mathcal K|/|\det\mathcal K_{\widehat p}|$ is therefore $8\sqrt2(1-\xi)+O((1-\xi)^2)$.
Setting this ratio equal to $|u|$ in Eq.~\eqref{eq:localdet} gives
\begin{equation}
\xi_{\rm c}(u)=1-\frac{|u|}{8\sqrt2}+O(u^2),
\qquad u\to0,\quad u\in\mathbb R\setminus\{0\}.
\label{eq:eightonset}
\end{equation}
To see why this is the first crossing, fix any $0<\delta<1$ and recall that the massless determinant has a positive minimum on $0\leq\xi\leq1-\delta$ because none of the eight wave factors in Eq.~\eqref{eq:eightsymbol} vanishes there.
The $u^2$ correction in Eq.~\eqref{eq:localdet} tends uniformly to zero on that interval because its coefficient is a polynomial in $\xi$ there.
Near $\xi=1$ on its left, the ratio is $1-\xi$ times a smooth positive function with value $8\sqrt2$ at one, so a sufficiently small $|u|$ produces a unique crossing there.

\subsection{Mass Bound at Real Chemical Potential}\label{sec:realgap}
\noindent
A massless zero requires the temporal and spatial contributions to cancel at the same momentum.
We can test whether cancellation is possible before listing the individual momenta.
As each momentum varies continuously, a complex contribution traces a circle, and a positive distance between the two circles leaves a finite margin for adding a mass.
The zero condition in Eq.~\eqref{eq:gridcomplex} equates two complex numbers,
\begin{equation}
h\exp(\iu q_0)=(1+\iu\kappa)-\iu\kappa\exp(\iu q_1).
\label{eq:twocircles}
\end{equation}
As the angles vary continuously, the left side traces a circle of radius $h$ about zero, while the right side traces a circle of radius $\kappa$ about $1+\iu\kappa$.
For a finite grid, only points with allowed angles enter the determinant.
If the circles are separated, even the closest pair of allowed points has a nonzero distance.
\\

\noindent
The distance between the circle centers is $c_\kappa=|1+\iu\kappa|=\sqrt{1+\kappa^2}$.
As $q_0$ varies, the distance from $h\exp(\iu q_0)$ to the second center ranges from $|h-c_\kappa|$ to $h+c_\kappa$.
For each such distance, its difference in absolute value from $\kappa$ is the closest distance to the second circle.
Since $h+c_\kappa>\kappa$, the minimum over both continuous angles is
\begin{equation}
\delta(h,\kappa)=\max\{0,\ |h-c_\kappa|-\kappa\},\qquad
\delta(h,\kappa)>0
\quad\Longleftrightarrow\quad |\sinh(a_0\mu)|>\kappa .
\label{eq:chemclearance}
\end{equation}
Here, $\sinh y=[\exp(y)-\exp(-y)]/2$ is the hyperbolic sine.
Indeed, the circles are separated if $h<c_\kappa-\kappa$ or $h>c_\kappa+\kappa$, and the two endpoints are reciprocals since $c_\kappa^2-\kappa^2=1$.
At either endpoint, $|h-h^{-1}|/2=\kappa$, giving Eq.~\eqref{eq:chemclearance}.
\\

\noindent
For a time orientation $\epsilon_0=\pm1$, use $h=\exp(-\epsilon_0a_0\mu)$ in this bound.
To see this directly, reflect $q_\nu$ to $\epsilon_\nu q_\nu$ for $\nu=0,1$ in Eq.~\eqref{eq:directions}.
Up to an overall sign, the resulting site symbol is Eq.~\eqref{eq:gridcomplex}, with the spatial term multiplied by $\epsilon_0\epsilon_1$.
Changing that sign conjugates the symbol at the opposite momentum and therefore preserves the full set of moduli.
The map $w\mapsto\mathcal K\overline w$ in Sec.~\ref{sec:localmass} preserves lengths in its conjugation step, and the orthonormal site waves diagonalize $\mathcal K$.
Thus, the smallest singular value of the massless Dirac matrix is the smallest allowed $|z|$, which is at least $\delta(h,\kappa)$.
\\

\noindent
Now assign an arbitrary real mass $m_{j,x}$ to each site, keeping the hopping uniform.
Let $U$ be the full diagonal mass matrix with entries $a_0m_{j,x}$ on both spins, and denote the largest absolute entry by $u_{\max}=\max_{0\leq j<\nt,\,0\leq x<N_1}|a_0m_{j,x}|$.
For any unit vector $v$ and $0\leq\tau\leq1$, the triangle inequality gives $\|(\mathcal D_{\rm kin}+\tau U)v\|_2\geq\delta(h,\kappa)-\tau u_{\max}$.
The determinant starts positive when $\delta>0$ by Eq.~\eqref{eq:masslessfactor}, and it stays real along this path, so
\begin{equation}
\boxed{\displaystyle u_{\max}<\delta(h,\kappa)
\quad\Longrightarrow\quad \det(\mathcal D_{\rm kin}+U)>0 .}
\label{eq:chemprotection}
\end{equation}
The bound is independent of the number of sites when $a_0\mu$ and $\kappa$ are fixed.
For example, with $a_0\mu=\ln 2$ and $\kappa=1/2$, the forward and backward time bounds are $(\sqrt5-2)/2$ and $(3-\sqrt5)/2$, respectively.
Every profile below the smaller bound therefore gives positive weight in all four orientations, including profiles that change on every time slice.
When the circles intersect, the allowed finite momenta and the placement of the masses determine the sign.
\\

\noindent
On a specified finite grid, Eq.~\eqref{eq:spinorstretch} also gives a test around any uniform real background mass $m$ in this two-dimensional model.
Keep the same uniform links and set $\sigma_{\rm grid}(m)=\min_{q\in\mathcal P_{\rm grid}}\sigma_-(q)$, using the dimensionful differences with $d_1$ multiplied by the chosen spatial strength $\xi$.
The Fourier change of basis preserves vector lengths, so this is the smallest singular value of the complete uniform matrix.
If $\sigma_{\rm grid}(m)>0$ and $\nt$ is even, the determinant is positive by Eq.~\eqref{eq:detd}.
Adding site masses $\delta m_{j,x}$ changes the dimensionful matrix by a diagonal operator of norm $\max_{0\leq j<\nt,\,0\leq x<N_1}|\delta m_{j,x}|$.
If that maximum is smaller than $\sigma_{\rm grid}(m)$, the triangle inequality used in Eq.~\eqref{eq:chemprotection} keeps the matrix invertible along the whole interpolation, so its real determinant stays positive.
This sufficient bound uses the actual momenta of the finite lattice and applies even when the two continuous circles intersect.

\section{Coupling of Mass Profiles to Zero Modes}\label{app:mass}
\noindent
A mass profile affects a zero wave through its values on the sites that the wave visits.
With one zero wave, a vanishing direct coupling makes propagation through intermediate waves decisive.
With several independent zero waves, a mass at a given set of sites can lift all of them only if those sites distinguish their wave functions.
\\

\noindent
In the twelve-by-twelve example below, two distinct waves solve the massless equation.
For each wave, the temporal and spatial hopping terms cancel at an allowed momentum.
Appendix~\ref{sec:realgap} expresses this cancellation as an intersection of two circles in the complex plane and gives the condition used to select the two momenta.

\subsection{Mass Profiles with Vanishing Alternating Sum}\label{sec:balanced}
\noindent
In Sec.~\ref{sec:masswaves}, a mass profile couples a zero wave directly to its conjugate with amplitude $\eta b_*$.
If this amplitude vanishes, the mass can still send the wave into a different wave and then bring it back.
To calculate this two-step contribution, consider a uniform two-dimensional lattice with even $\nt$ and exactly one zero of the massless site matrix $\mathcal K$.
On two time slices at zero chemical potential and equal hopping strengths, this calculation determines the sign for each fixed nonzero mass profile at sufficiently small amplitude when the spatial size is divisible by four.
\\

\noindent
Write $\mathcal P_{\ne0}=\mathcal P_{\rm grid}\setminus\{q_*\}$ for the momenta with nonzero eigenvalues $z(q)$.
For every $q\in\mathcal P_{\rm grid}$, the normalized wave is $v_q(j,x)=\exp[\iu(q_0j+q_1x)]/\sqrt{N_{\rm site}}$, and $b_q=v_*^\dagger F\overline v_q$ measures how the fixed real profile $F$ connects the zero wave to the conjugate of wave $q$.
In the upper group of Eq.~\eqref{eq:masswaveblocks}, use the basis $v_q$, and in the lower group, use $\overline v_q$.
Use the label $0$ for the pair of zero waves and $R$ for all remaining waves in both groups, with $\mathcal H_{0R}$ denoting the block with rows in $0$ and columns in $R$.
At $\eta=0$, the diagonal entries of $\mathcal H_{RR}$ are $z(q)$ and $\overline{z(q)}$ for $q\in\mathcal P_{\ne0}$, so its determinant is $|Z_*|^2>0$.
Complex conjugation followed by exchanging the two groups leaves this block invariant, so its determinant is real and stays positive for sufficiently small $|\eta|$ by continuity.
\\

\noindent
Subtracting $\mathcal H_{0R}\mathcal H_{RR}^{-1}$ times the remaining rows from the zero-wave rows eliminates the upper-right block without changing the determinant.
The resulting matrix is block triangular, so only a two-by-two matrix $E$ still determines the sign,
\begin{align}
E&=\mathcal H_{00}-\mathcal H_{0R}\mathcal H_{RR}^{-1}\mathcal H_{R0}
=\begin{pmatrix}\alpha&\beta\\ \overline\beta&\overline\alpha\end{pmatrix},
\nonumber\\
\det\mathcal D(\eta F)&=\det\mathcal H_{RR}
\bigl(|\alpha|^2-|\beta|^2\bigr).
\label{eq:balanceelim}
\end{align}
The conjugate entries in $E$ follow from the same exchange of groups, and changing the sign of one group on both input and output sends $\eta$ to $-\eta$.
Consequently, the diagonal entry $\alpha$ is even in $\eta$, and the off-diagonal entry $\beta$ is odd.
The direct path between the zero waves gives $\beta=\eta b_*+O(\eta^3)$.
For the leading return path in $\alpha$, the two mass entries are $\eta b_q$ and $\eta\overline b_q$, and the inverse matrix between them contributes $1/\overline{z(q)}$.
Summing over the intermediate waves gives
\begin{equation}
\alpha=-\eta^2\chi_*+O(\eta^4),\qquad
\chi_*=\sum_{q\in\mathcal P_{\ne0}}\frac{|b_q|^2}{\overline{z(q)}},
\qquad \eta\to0,\quad \eta\in\mathbb R .
\label{eq:balancechi}
\end{equation}
All remainders here refer to a fixed lattice and profile.
\\

\noindent
When $b_*=0$, the square $|\beta|^2$ starts at order six or higher, while $|\alpha|^2$ has a fourth-order coefficient $|\chi_*|^2$.
The prefactor in Eq.~\eqref{eq:balanceelim} is even in $\eta$ by the same sign change of one group and equals $|Z_*|^2+O(\eta^2)$.
Thus, the first possible term in the weight after direct coupling cancels is
\begin{equation}
\det\mathcal D(\eta F)=\eta^4 |Z_*|^2 |\chi_*|^2+O(\eta^6),
\qquad b_*=0,\quad \eta\to0,\quad \eta\in\mathbb R .
\label{eq:balanceweight}
\end{equation}
If $\chi_*\ne0$, the determinant is strictly positive for sufficiently small nonzero $|\eta|$.
Even when both coefficients vanish, Eq.~\eqref{eq:balanceelim} explains what decides the sign at higher order.
The inverse of $\mathcal H_{RR}$ has a convergent power series near zero because its determinant there is nonzero.
The first nonzero power in the two entries decides the sign because their parities differ.
If it occurs in $\alpha$, the weight is positive, and if it occurs in $\beta$, the weight is negative.
When both entries vanish identically, the weight stays zero.
\\

\noindent
Now take $\nt=2$, $N_1=4k$ with integer $k\geq1$, equal spacings, real unit links, $\mu=0$, and full spatial hopping $\kappa=1$.
For time and space orientations $\epsilon_0,\epsilon_1\in\{-1,1\}$, the two time momenta $q_0=\pi/2,3\pi/2$ have $\cos q_0=0$, so the site eigenvalue simplifies to
\begin{equation}
z(q)=-\epsilon_0-\sin q_1
+\iu\bigl[\sin q_0+\epsilon_1(\cos q_1-1)\bigr],
\qquad q_1=2\pi\ell/N_1,\quad \ell=0,\ldots,N_1-1 .
\label{eq:balancesymbol}
\end{equation}
For forward time hopping, every real part is nonpositive. For backward time hopping, every real part is nonnegative, since $\epsilon_0\operatorname{Re} z(q)=-1-\epsilon_0\sin q_1\leq0$.
It is zero only at the one space momentum with $\sin q_1=-\epsilon_0$, where one time wave gives $z(q_*)=0$ and the other gives $z=-2\iu\epsilon_1$.
For each nonzero wave, $1/\overline{z(q)}=z(q)/|z(q)|^2$ has a real part of the same sign as that of $z(q)$.
Consequently, the nonnegative weights $|b_q|^2$ in Eq.~\eqref{eq:balancechi} either give a nonzero real part or, if only the purely imaginary wave contributes, a nonzero imaginary part.
\\

\noindent
To see why at least one such weight contributes when $F\ne0$ and $b_*=0$, expand $Fv_*$ in the complete orthonormal basis of conjugate waves $\overline v_q$.
The sum of its squared amplitudes is its squared length, and each component of $v_*$ has magnitude $1/\sqrt{N_{\rm site}}$.
Both components of $2q_*$ equal $\pi$ modulo $2\pi$, so the direct amplitude is the difference between the total mass profiles on the two sets of alternating sites,
\begin{align}
\sum_{q\in\mathcal P_{\rm grid}}|b_q|^2
&=\frac{1}{N_{\rm site}}\sum_{j=0}^{1}\sum_{x=0}^{N_1-1} f_{j,x}^2,
\nonumber\\
f_{\rm alt}=N_{\rm site}b_*&=\sum_{j=0}^{1}\sum_{x=0}^{N_1-1}(-1)^{j+x}f_{j,x}.
\label{eq:balancealternation}
\end{align}
If $f_{\rm alt}=0$ and the profile is nonzero, some weight on $q\ne q_*$ survives, so $\chi_*\ne0$ and Eq.~\eqref{eq:balanceweight} gives a positive fourth-order coefficient.
If $f_{\rm alt}\ne0$, Eq.~\eqref{eq:masswavesign} gives a negative quadratic coefficient.
These two cases determine the sign for every fixed nonzero real profile on this family of grids and for either orientation on each axis, at sufficiently small nonzero $|\eta|$.
\\

\noindent
For an example that distinguishes small and large amplitudes, use forward hopping on the $2\times4$ lattice and take $f_{0,0}=2$, $f_{1,0}=f_{0,1}=1$, with every other entry zero.
The even and odd sites each carry a total mass profile two, although the mass changes between time slices.
Here, $q_*=(\pi/2,3\pi/2)$, and the three occupied sites give $8b_q=2+\exp[-\iu(q_{*,0}+q_0)]+\exp[-\iu(q_{*,1}+q_1)]$.
In spatial momentum order $0,\pi/2,\pi,3\pi/2$, the numbers $64|b_q|^2$ are $(2,4,2,0)$ for $q_0=\pi/2$ and $(10,16,10,4)$ for $q_0=3\pi/2$.
Inserting these weights and Eq.~\eqref{eq:balancesymbol} into Eq.~\eqref{eq:balancechi} gives $\chi_*=-7(1+\iu)/32$.
Using $|Z_*|^2=10240$ from Eq.~\eqref{eq:eightminor}, we obtain the fourth-order coefficient $980$.
\\

\noindent
The determinant is an even polynomial of degree at most six because the three masses each enter two spin rows.
Its sixth-order term uses all six mass entries, leaving the massless determinant on the remaining five sites.
Deleting both sites at $x=0$ opens the spatial circle, and deleting one site at $x=1$ leaves one diagonal entry $-(1+\iu)$ and two intact time blocks $T-(1+\iu)\id$ in the triangular site matrix.
Each intact block has determinant $1+2\iu$ as in Sec.~\ref{sec:masswaves}, so the squared modulus of the site determinant is $2\cdot5^2=50$.
The massless spin determinant on five sites carries the sign $(-1)^5$ in Eq.~\eqref{eq:masslessfactor}, and the squared product of the three masses supplies $4\eta^6$.
Combining the two surviving terms gives the exact result
\begin{equation}
\det\mathcal D(\eta F)=980\eta^4-200\eta^6
=20\eta^4(49-10\eta^2),\qquad \eta\in\mathbb R .
\label{eq:balancethree}
\end{equation}
This profile gives positive weight for $0<|\eta|<7/\sqrt{10}$, zero at $\eta=0$ and $|\eta|=7/\sqrt{10}$, and negative weight above that magnitude.

\subsection{Masses at Several Sites}\label{sec:multizero}
\noindent
When the massless equation has two independent zero waves, a mass placed at one site tests their values at only that location.
A linear combination that vanishes at every site carrying mass is still annihilated after those masses are added.
The relevant question is whether the values of the waves on the chosen sites distinguish all their independent combinations.
\\

\noindent
Write $\nzero=\dim_{\mathbb C}\ker\mathcal K$ for the number of independent complex site vectors sent to zero by $\mathcal K$, with $1\leq\nzero\leq N_{\rm site}$.
By Eq.~\eqref{eq:masslesssite}, the two real spin components of the massless Dirac equation obey $\mathcal K\overline w=0$ when written as one complex vector $w$.
Each complex zero amplitude contains two independent real numbers.
The real spin matrix therefore has $2\nzero$ null directions and rank $2N_{\rm site}-2\nzero$, the number of independent columns.
This count holds for arbitrary real time- and space-hopping matrices of the form in Eq.~\eqref{eq:masslesssite}.
\\

\noindent
Let $\mathcal S\subseteq\{0,\ldots,N_{\rm site}-1\}$ be a set of sites carrying dimensionless real masses $u_p=a_0m_p$, with all other masses zero.
Write $|\mathcal S|$ for the number of these sites and $\mathcal D_{\mathcal S}$ for the resulting spin matrix.
In the determinant expansion, selecting $k$ mass entries with $0\leq k\leq2|\mathcal S|$ deletes $k$ rows and the same $k$ columns, leaving a massless minor of size $2N_{\rm site}-k$.
For $k<2\nzero$, this size exceeds the rank of the massless Dirac matrix, so the minor vanishes.
Only $2|\mathcal S|$ mass entries are available, so a surviving term at $|\mathcal S|=\nzero$ must select both spin entries at every site in $\mathcal S$.
Writing $\mathcal K_{\widehat{\mathcal S}}$ for the site matrix with the rows and columns in $\mathcal S$ deleted, Eq.~\eqref{eq:masslessfactor} on the remaining $N_{\rm site}-\nzero$ sites gives
\begin{equation}
\boxed{\displaystyle
\det\mathcal D_{\mathcal S}=
\begin{cases}
0, & |\mathcal S|<\nzero,\\[2pt]
(-1)^{\nzero}\left(\displaystyle\prod_{p\in\mathcal S}u_p^2\right)
|\det\mathcal K_{\widehat{\mathcal S}}|^2, & |\mathcal S|=\nzero ,
\end{cases}
\qquad N_{\rm site}\ \text{even}.}
\label{eq:minimalsites}
\end{equation}
The empty matrix has determinant one.
Thus, at least $\nzero$ mass sites are necessary, and $\nzero$ are sufficient precisely when their masses and the deleted determinant are all nonzero.
When they are sufficient, an odd $\nzero$ gives negative weight and an even $\nzero$ gives positive weight, at any magnitude of those local masses.
\\

\noindent
For a weak mass spread over more sites, the wave basis gives another way to determine the sign on a uniform lattice.
Let $\mathcal Z=\{q^{(1)},\ldots,q^{(\nzero)}\}$ be the distinct null momenta of $\mathcal K$, with normalized site waves $v_1,\ldots,v_{\nzero}$.
For a site $\boldsymbol n=(j,x)$, the phase of wave $\alpha$ is $q^{(\alpha)}\cdot\boldsymbol n=q_0^{(\alpha)}j+q_1^{(\alpha)}x$, with $1\leq\alpha\leq \nzero$.
As in Sec.~\ref{sec:masswaves}, write $\eta F$ for the site mass matrix, where $F$ is real diagonal with entries $f_{j,x}$ and $\eta$ is a real amplitude.
Define $Z_{\ne0}=\prod_{q\in\mathcal P_{\rm grid}\setminus\mathcal Z}z(q)$ and the $\nzero$ by $\nzero$ matrix $\mathsf B$ which couples the null waves to their conjugates,
\begin{equation}
\mathsf B_{\alpha\beta}=v_\alpha^\dagger F\overline{v_\beta}
=\frac{1}{N_{\rm site}}\sum_{j=0}^{\nt-1}\sum_{x=0}^{N_1-1} f_{j,x}
\exp[-\iu(q^{(\alpha)}+q^{(\beta)})\cdot\boldsymbol n] .
\label{eq:zeromixing}
\end{equation}
For $1\leq\alpha,\beta\leq \nzero$, each entry is one Fourier component of the mass profile, and exchanging the two labels gives $\mathsf B_{\alpha\beta}=\mathsf B_{\beta\alpha}$.
For $\nzero=1$, it is exactly the amplitude in Eq.~\eqref{eq:masswaveamp}.
\\

\noindent
Place the $2\nzero$ null waves first in the block matrix of Eq.~\eqref{eq:masswaveblocks}.
At the lowest possible order $2\nzero$, every null row must use a mass entry, and together these rows must fill all null columns because any entry into a null column also comes from the mass.
The block on these rows and columns is $\bigl(\begin{smallmatrix}0&\eta \mathsf B\\\eta \mathsf B^\dagger&0\end{smallmatrix}\bigr)$, while the other waves supply $|Z_{\ne0}|^2$.
Exchanging its two groups of $\nzero$ columns costs $(-1)^{\nzero^2}=(-1)^{\nzero}$ and leaves a block diagonal determinant.
The full determinant is even in $\eta$ by Sec.~\ref{sec:masswaves}, so
\begin{equation}
\det\mathcal D(\eta F)
=(-1)^{\nzero}\eta^{2\nzero}|Z_{\ne0}|^2|\det \mathsf B|^2+O(\eta^{2\nzero+2}),
\qquad \eta\to0,\quad \eta\in\mathbb R .
\label{eq:multisign}
\end{equation}
If $\det \mathsf B\ne0$, the determinant for this fixed mass profile has sign $(-1)^{\nzero}$ for all sufficiently small nonzero amplitudes.
If the direct coupling leaves one combination of two zero waves untouched, Appendix~\ref{sec:mixedzero} computes the next contribution by following that combination through the nonzero waves.
\\

\noindent
There is an exact way to decide where to place the minimum number of masses on a uniform grid.
Choose $\nzero$ distinct sites $\mathcal S=\{p_1,\ldots,p_{\nzero}\}$ and form the square matrix $W_{\ell\alpha}=v_\alpha(p_\ell)$, with $1\leq\ell,\alpha\leq\nzero$.
Each row records the values of all the zero waves at one mass site.
In Eq.~\eqref{eq:zeromixing}, take the fixed profile to have values $u_{p_\ell}$ there and zero elsewhere, and write $D_{\mathcal S}=\diag(u_{p_1},\ldots,u_{p_{\nzero}})$.
Restricting the site sum to these rows gives $\mathsf B=W^\dagger D_{\mathcal S}\overline W$ and hence $|\det\mathsf B|^2=(\prod_{\ell=1}^{\nzero}u_{p_\ell}^2)|\det W|^4$.
Scaling all masses by $\eta$ gives a polynomial of degree at most $2\nzero$ because each mass enters only two spin rows.
All lower powers vanish by the rank argument leading to Eq.~\eqref{eq:minimalsites}, so the coefficient in Eq.~\eqref{eq:multisign} gives the exact answer at $\eta=1$,
\begin{equation}
\det\mathcal D_{\mathcal S}
=(-1)^{\nzero}|Z_{\ne0}|^2
\left(\prod_{\ell=1}^{\nzero}u_{p_\ell}^{\,2}\right)|\det W|^4,
\qquad |\mathcal S|=\nzero .
\label{eq:sampledwaves}
\end{equation}
For nonzero masses on those sites, the waves must therefore give linearly independent columns of $W$ to lift all the zeros.
If the columns are dependent, choose complex coefficients $c_\alpha$, not all zero, such that $v=\sum_{\alpha=1}^{\nzero}c_\alpha v_\alpha$ vanishes on every mass site.
Then $\mathcal K v=0$ and the mass also annihilates $\overline v$, so the nonzero field $w=\overline v$ still solves the full zero-mode equation.
This last argument works for any number of mass sites whose wave values have deficient column rank.
\\

\noindent
For an example with two zero waves at real chemical potential, take $\nt=N_1=12$, equal spacings $a_0=a_1=a$, and $\kappa=1$.
Use forward hopping and choose $h=\exp(-a\mu)=2\sin(\pi/12)$, so $\mu>0$.
Two allowed momenta solve Eq.~\eqref{eq:twocircles},
\begin{equation}
q_A=(\pi/12,11\pi/6),\qquad q_B=(5\pi/12,5\pi/3).
\label{eq:twelvewaves}
\end{equation}
Indeed, the real and imaginary parts on the right of Eq.~\eqref{eq:twocircles} are $1+\sin q_1$ and $1-\cos q_1$.
They are $(1/2,1-\sqrt3/2)$ for $q_A$ and $(1-\sqrt3/2,1/2)$ for $q_B$, just the components of $h\exp(\iu q_0)$ for the two time angles.
Since two circles with distinct centers have at most two intersection points and each point fixes both angles, these are all the zero waves.
Consequently, a mass of any size placed at any single site leaves the determinant zero.
\\

\noindent
Place dimensionless masses $u$ and $v$ at $(j,x)=(0,0)$ and $(1,0)$, one time step apart, and keep all the other sites massless.
The matrix $W$ of the two normalized null waves evaluated at those sites has rows $(1,1)/\sqrt{144}$ and $(\exp(\iu q_{A,0}),\exp(\iu q_{B,0}))/\sqrt{144}$.
Subtracting the two products in this two-by-two determinant gives $|\det W|=|\exp(\iu q_{B,0})-\exp(\iu q_{A,0})|/144$.
The two unit phases differ in angle by $\pi/3$, so their distance is $2\sin(\pi/6)=1$ and $|\det W|=1/144$.
Substitution in Eq.~\eqref{eq:sampledwaves} gives the exact one-flavor weight for any real amplitudes,
\begin{equation}
\det\mathcal D_{\{0,1\}}
=\frac{u^2v^2}{144^4}|Z_{\ne0}|^2 ,
\qquad \nt=N_1=12 .
\label{eq:twelvesign}
\end{equation}
Thus, either mass alone leaves zero weight, and both together give strictly positive weight whenever $uv\ne0$.
\\

\noindent
For two distinct mass sites at any positions on the forward lattice, their separation directly tests whether the weight is positive.
Write $\Delta j=j_2-j_1$ and $\Delta x=x_2-x_1$, with $j_1,j_2,x_1,x_2\in\{0,\ldots,11\}$.
Factoring common phases from the two rows of $W$ leaves only the relative phase between the null waves, so Eq.~\eqref{eq:twelvewaves} gives
\begin{equation}
|\det W|=\frac{1}{144}\left|1-\exp[\iu(q_B-q_A)\cdot(\Delta j,\Delta x)]\right|
=\frac{2}{144}\left|\sin\!\left(\frac{\pi(2\Delta j-\Delta x)}{12}\right)\right| .
\label{eq:twelveplacement}
\end{equation}
The mass determinant for this pair is $u^2v^2|Z_{\ne0}|^2|\det W|^4$ by the preceding calculation.
For $uv\ne0$, it is positive exactly when $2\Delta j-\Delta x$ is not divisible by twelve.
Thus, masses on $(0,0)$ and $(1,0)$ lift both modes, while masses on $(0,0)$ and $(1,2)$ leave zero weight for any strengths because the two waves have the same relative phase at those sites.
For any fixed first site, each of the twelve possible time displacements has exactly one spatial displacement satisfying $2\Delta j-\Delta x=0$ modulo twelve.
These twelve choices include the first site itself, leaving eleven distinct placements that preserve a zero and $143-11=132$ that lift both modes.
Thus, choosing a distinct second site uniformly on this forward grid lifts both modes with probability $132/143=12/13$ for any nonzero values of the two added masses.
\\

\noindent
At the same $\mu$ with backward time hopping, the relabeled forward symbol has $h^{-1}=2\cos(\pi/12)$ and zero momenta $(\pi/12,\pi/3)$ and $(5\pi/12,7\pi/6)$.
After reflection, the absolute separation of the two time momenta is again $\pi/3$.
Two sites separated by one time step therefore distinguish the two waves in every orientation.
The positive adjacent-time result in Eq.~\eqref{eq:twelvesign} uses $Z_{\ne0}$ evaluated for the chosen orientation.
\\

\noindent
A uniform mass on the same forward $12\times12$ lattice shows what can happen when the direct couplings between zero waves all vanish.
Take $F=\id$ and let $u$ be the common dimensionless mass.
In Eq.~\eqref{eq:zeromixing}, the sum over sites is zero for all four entries because none of $2q_A$, $q_A+q_B$, or $2q_B$ is zero modulo $2\pi$ in both components.
For this uniform mass, each momentum still gives a separate spin block, so we can follow the effect of $u$ even when $\mathsf B=0$.
In lattice units, the identity $a^2\Delta(q)=z(q)\overline{z(-q)}$ follows by multiplying $a(d_0+\iu d_1)$ by $a(d_0-\iu d_1)$, with the symbols of Eqs.~\eqref{eq:components} and \eqref{eq:gridcomplex} at $\kappa=1$.
The two zero waves $q_A,q_B$ both lie in the representative set $\mathcal P_+$ of Sec.~\ref{sec:higherpair}, and their distinct partners lie in the opposite half of the grid.
Each of the two zero pairs therefore contributes $|u^2|^2=u^4$ to the one-flavor product of Eq.~\eqref{eq:detd}, giving
\begin{equation}
\det\mathcal D(u\id)=u^8
\prod_{q\in\mathcal P_+\setminus\{q_A,q_B\}}
|u^2-a^2\Delta(q)|^2 .
\label{eq:uniformtwozeros}
\end{equation}
Every factor left in the product is positive at $u=0$, so the weight is positive and proportional to $u^8$ to leading order for small nonzero $u$.
On the same grid, concentrating the mass at the two neighboring time sites of Eq.~\eqref{eq:twelvesign} gives a positive weight proportional to $u^4$ when both masses equal $u$.

\subsubsection{Direct and Indirect Coupling of Two Zero Modes}\label{sec:mixedzero}
\noindent
A uniform mass on the grid of Eq.~\eqref{eq:twelvewaves} gives positive weight at small amplitude.
We now ask what happens if a spatially and temporally varying mass couples just one of the two zero waves directly to its conjugate.
One pair then contributes a negative factor at second order in the mass, just as in Eq.~\eqref{eq:masswavesign}.
The other pair can contribute a positive factor at fourth order by visiting a nonzero wave and returning.
Together these paths give a negative term at sixth order, which we derive before applying it to a mass that is positive at every site.
\\

\noindent
Consider a uniform two-dimensional massless matrix with two null momenta $\mathcal Z=\{q_A,q_B\}$ and an even number of time sites.
Let $\eta F$ be a real diagonal mass profile as in Eq.~\eqref{eq:zeromixing}, and suppose that the two-by-two symmetric matrix $\mathsf B$ has rank one, meaning that its columns span one independent direction.
Choose orthonormal linear combinations $p,r$ of the two upper null waves such that $r$ has no direct coupling to either lower null wave.
This is possible because the coefficient vector of $r$ can be chosen in the null space of $\mathsf B^\dagger$.
The symmetry $\mathsf B^{\mathsf T}=\mathsf B$ puts the conjugate coefficient vector in the null space of $\mathsf B$, so the coupling also vanishes in the reverse placement.
In the upper basis $p,r$ and the conjugate lower basis $\overline p,\overline r$, the only nonzero direct matrix element is $b=p^\dagger F\overline p$.
\\

\noindent
To follow the second pair, let $v_q$ be the unit site wave for each $q\in\mathcal P_{\rm grid}\setminus\mathcal Z$, so that $z(q)\ne0$ for each intermediate wave.
In Eq.~\eqref{eq:masswaveblocks}, split the field into the four null directions and all the other directions.
The block on the others is invertible for sufficiently small $|\eta|$, since at $\eta=0$ its determinant is $|Z_{\ne0}|^2>0$.
Solving these rows and substituting into the four null rows subtracts the product of the outgoing mass coupling, the inverse on the other directions, and the returning mass coupling.
For the upper wave $r$, one insertion takes it to $\overline v_q$, the inverse contributes $1/\overline{z(q)}$, and the second insertion returns it to $r$.
The resulting diagonal entry is $-\eta^2\chi_r+O(\eta^4)$, with conjugate entry for $\overline r$, where
\begin{equation}
 \chi_r=\sum_{q\in\mathcal P_{\rm grid}\setminus\mathcal Z}
       \frac{|r^\dagger F\overline v_q|^2}{\overline{z(q)}} .
 \label{eq:tworeturn}
\end{equation}
Each mass insertion switches the two groups in Eq.~\eqref{eq:masswaveblocks}, so returning to the original group requires an even number of insertions.
The direct path between $r$ and $\overline r$ vanishes by construction, so their off-diagonal entries start at third order or higher.
\\

\noindent
On $p,\overline p$, the first-order block has off-diagonal entries $\eta b,\eta\overline b$ and zero diagonal, giving determinant $-\eta^2|b|^2$ at leading order.
The couplings from that pair to $r,\overline r$ start at order $\eta^2$, because their first-order matrix elements vanish.
Eliminating $p,\overline p$ uses an inverse of order $1/|\eta|$, so the correction to the remaining pair is at most of order $|\eta|^2|\eta|^{-1}|\eta|^2=|\eta|^3$.
Its two diagonal entries at order $\eta^2$ therefore survive and contribute $\eta^4|\chi_r|^2$ to its determinant.
Multiplying by the first pair and by the nonzero waves gives
\begin{equation}
 \det\mathcal D(\eta F)
   =-\eta^6|Z_{\ne0}|^2|b|^2|\chi_r|^2+O(\eta^8),
   \qquad \eta\to0,\quad \eta\in\mathbb R .
 \label{eq:twosixth}
\end{equation}
The full determinant is even in $\eta$ by Eq.~\eqref{eq:masswaveblocks}, which excludes a seventh-order term.
For $\chi_r\ne0$, the sign is negative at every sufficiently small nonzero amplitude on this fixed grid.

\subsubsection{Sign Reversal with Positive Site Masses}\label{sec:positivemod}
\noindent
Return to the forward $12\times12$ grid with equal spacings, equal hopping strengths, and $h=\exp(-a\mu)=2\sin(\pi/12)$ from Eq.~\eqref{eq:twelvewaves}.
The uniform mass on this grid gives positive weight when it is small and nonzero.
We now vary its value by a single cosine while requiring the mass to stay positive at every site.
The calculation locates the amplitude at which that spatial and temporal variation first changes the sign near zero mass.
For a site $\boldsymbol n=(j,x)$ with $0\leq j,x<12$, take
\begin{equation}
a m_{j,x}=\eta f_{j,x}(\delta),\qquad
f_{j,x}(\delta)=1+\delta\cos(2q_A\cdot\boldsymbol n),
\qquad \eta>0,\quad |\delta|<1 .
\label{eq:positivemod}
\end{equation}
Here, $\delta$ is the relative amplitude of the variation, and $F_\delta$ denotes the diagonal matrix of these $f_{j,x}(\delta)$.
Every site mass is at least $\eta(1-|\delta|)/a>0$.
The uniform piece of $f$ has wave momentum zero, and its cosine supplies equal Fourier components $\delta/2$ at $2q_A$ and $-2q_A$, with momenta understood modulo $2\pi$ in each coordinate.
\\

\noindent
The direct couplings in Eq.~\eqref{eq:zeromixing} sample the profile at the three momentum sums $2q_A$, $q_A+q_B$, and $2q_B$.
Their time components are $\pi/6,\pi/2,5\pi/6$, respectively, so only the first sum matches any of the three Fourier components of the profile.
For $\delta\ne0$, we can therefore take $p=v_{q_A}$, $r=v_{q_B}$, and $b=\delta/2$ in Eq.~\eqref{eq:twosixth}.
For $r=v_{q_B}$, a path through $\overline v_q$ has nonzero amplitude only when $q_B+q$ equals $0$, $2q_A$, or $-2q_A$.
All three intermediate waves lie outside $\mathcal Z$, so Eq.~\eqref{eq:tworeturn} becomes
\begin{equation}
\chi_B(\delta)=\frac{1}{\overline{z(-q_B)}}+
\frac{\delta^2}{4}
\left[\frac{1}{\overline{z(2q_A-q_B)}}+
\frac{1}{\overline{z(-2q_A-q_B)}}\right].
\label{eq:threevisits}
\end{equation}
For this forward grid, $z(q)=h\exp(\iu q_0)-1+\iu[\exp(\iu q_1)-1]$.
Its real part $h\cos q_0-1-\sin q_1$ at the three displayed arguments is $-\sqrt3$, $(\sqrt3-3)/2$, and $-2$, respectively.
Since $1/\overline z=z/|z|^2$ for $z\ne0$, all three terms have the same sign of real part when $\delta\ne0$, so $\chi_B(\delta)$ cannot vanish.
At any fixed $0<|\delta|<1$, Eq.~\eqref{eq:twosixth} now gives a negative determinant for sufficiently small $\eta>0$.
At $\delta=0$, Eq.~\eqref{eq:uniformtwozeros} instead gives a positive determinant proportional to $\eta^8$ at small $\eta>0$.
When $\eta(1+|\delta|)<1$, every site also satisfies $0<am_{j,x}<1$, so each isolated time chain has positive weight by Eq.~\eqref{eq:profilecriterion}.
For a fixed nonzero modulation and sufficiently small positive mean mass, turning the spatial hopping continuously from zero to full strength must therefore pass through at least one zero of the determinant.
\\

\noindent
How small a relative variation suffices to change the sign as the uniform mass approaches zero?
Set $\delta=\zeta\eta$, with real $\zeta$ fixed, so that the modulation of the dimensionless site mass itself is of order $\eta^2$.
The direct coupling of $v_{q_A}$ to its conjugate is now $\zeta\eta^2/2$, of the same order as a return path with two uniform mass insertions.
The uniform mass sends $v_{q_\alpha}$ only to the conjugate wave labeled by $-q_\alpha$, for each $\alpha\in\{A,B\}$.
These intermediate labels differ, so the uniform mass gives no two-step mixing between the two pairs at this order.
Writing $\chi_\alpha^{(0)}=1/\overline{z(-q_\alpha)}$, the leading pair blocks after division by $\eta^2$ are
\begin{equation}
E_A^{(2)}=
\begin{pmatrix}-\chi_A^{(0)}&\zeta/2\\
\zeta/2&-\overline{\chi_A^{(0)}}\end{pmatrix},
\qquad
E_B^{(2)}=
\begin{pmatrix}-\chi_B^{(0)}&0\\0&-\overline{\chi_B^{(0)}}\end{pmatrix}.
\label{eq:competingblocks}
\end{equation}
This scaling retains both paths even at $\zeta=0$, where the assumption of a fixed nonzero direct coupling in Eq.~\eqref{eq:twosixth} no longer applies.
\\

\noindent
The determinants of these two blocks are $|\chi_A^{(0)}|^2-\zeta^2/4$ and $|\chi_B^{(0)}|^2$.
From the explicit symbol, $z(-q_A)=-1+\iu(\sqrt3-2)$ and $z(-q_B)=-\sqrt3-\iu$, giving $|\chi_A^{(0)}|^2=(2+\sqrt3)/4$ and $|\chi_B^{(0)}|^2=1/4$.
Restoring one factor $\eta^2$ for each of the four null directions gives the sign near the uniform profile,
\begin{equation}
\frac{\det\mathcal D(\eta F_{\zeta\eta})}{|Z_{\ne0}|^2}
=\frac{\eta^8}{16}\bigl(2+\sqrt3-\zeta^2\bigr)+O(\eta^{10}),
\qquad \eta\to0^+,\quad \zeta\in\mathbb R\ \text{fixed}.
\label{eq:modedge}
\end{equation}
Translating six time sites reverses the cosine in Eq.~\eqref{eq:positivemod} while preserving the kinetic operator and the determinant.
The weight is therefore even in $\delta$ and also even in the overall mass amplitude, so substituting $\delta=\zeta\eta$ allows only even powers of $\eta$.
For fixed $|\zeta|<\sqrt{2+\sqrt3}$, the leading term is positive, and for fixed $|\zeta|>\sqrt{2+\sqrt3}$, it is negative.
Thus, a relative variation $\delta=\eta$ preserves positive weight for sufficiently small $\eta>0$. At the same time, $\delta=2\eta$ gives negative weight with the mass still positive at every site.
After division by $\eta^8$, the expression is a polynomial in $\eta,\zeta$ with a simple positive root in $\zeta$ at $\eta=0$.
Its nonzero slope at that root and the $O(\eta^2)$ correction give the nearby positive boundary $\delta_{\rm c}(\eta)=\sqrt{2+\sqrt3}\,\eta+O(\eta^3)$ as $\eta\to0^+$, with a second boundary at its negative.

\section{Temporal Propagation on Finite Grids}\label{app:propagation}
\noindent
The return matrix of Sec.~\ref{sec:return} propagates one spatial slice around the time circle.
Repeating a pattern at fixed spacing raises its return matrix to a power, whereas refinement changes every step in the product.
The same product gives a polynomial in the temporal winding factor whose sign can be recovered from exact determinant magnitudes.
For the reconstruction from magnitudes, we first treat the quadratic on one chain and then the higher-degree polynomial for a spatial slice.
\\

\noindent
For the repeated patterns, Appendix~\ref{sec:gridsizes} gives the condition on the time and space momenta for a massless zero.
Appendix~\ref{sec:positivemod} supplies the positive mass profile whose determinant changes sign on a single twelve-by-twelve grid.
Repeating this profile tests whether its sign persists when the time circle is lengthened at fixed spacing.

\subsection{Profiles Repeated in Time}\label{sec:repeated}
\noindent
On the eight-site grid, a mass on just one time slice distinguishes that slice from the other.
Suppose the entire pattern of real masses and hopping coefficients instead repeats after half a time circle.
A shift by half the circle then preserves those coefficients, and a second such shift takes a fermion across the boundary with its minus sign.
The two possible factors for the half-circle shift are therefore $+\iu$ and $-\iu$.
Real matrix entries pair the two sectors by complex conjugation even when neighboring spatial sites carry different masses.
\\

\noindent
Set $H=\nt/2$ and assume that each mass and each oriented link coefficient at $(j+H,x)$ equals the corresponding value at $(j,x)$ before the antiperiodic boundary sign is inserted.
Here, $0\leq j<H$, $0\leq x<N_1$, and both time and space orientations are allowed.
Order a vector into two halves $(v_1,v_2)$, each with $n_H=2HN_1$ entries for the times, spatial sites, and two spins in that half.
On this vector, the signed translation $J_H=T^H$ acts as $J_H(v_1,v_2)=(v_2,-v_1)$, so two applications give $J_H^2=-\id$.
The repeated coefficients commute with this translation, as do the time and space shifts, and hence $\mathcal D J_H=J_H\mathcal D$ for the full dimensionless Dirac matrix $\mathcal D$.
Writing this equality in four blocks gives
\begin{equation}
J_H=\begin{pmatrix}0&\id\\-\id&0\end{pmatrix},\qquad
\mathcal D=\begin{pmatrix}C&E\\-E&C\end{pmatrix},
\qquad C,E\in\mathbb R^{n_H\times n_H}.
\label{eq:halfblock}
\end{equation}
The upper left and upper right blocks of the equality $\mathcal D J_H=J_H\mathcal D$ give $\mathcal D_{21}=-\mathcal D_{12}$ and $\mathcal D_{22}=\mathcal D_{11}$, respectively, with block indices $1,2$ labeling the time halves.
\\

\noindent
For each complex column $v$ of length $n_H$, the columns $(v,\iu v)^{\mathsf T}$ and $(v,-\iu v)^{\mathsf T}$ belong to the two distinct eigenspaces of $J_H$ with eigenvalues $\iu$ and $-\iu$.
Every column on the full lattice is a sum of columns in these two spaces, and $\mathcal D$ acts on their first components as $C+\iu E$ and $C-\iu E$, respectively.
The entries of $C$ and $E$ are real, so the product of the two determinants is
\begin{equation}
\boxed{\displaystyle
\det\mathcal D=\det(C+\iu E)\det(C-\iu E)
=|\det(C+\iu E)|^2 .}
\label{eq:halfpositive}
\end{equation}
This gives strict positivity exactly when the matrix $C+\iu E$ on one time half is invertible.
If a shorter temporal pattern occurs an even number of times, its two halves also match, and the same conclusion follows.
Thus, even a strong spatial variation of the mass is compatible with nonnegative weight when the time pattern repeats.
\\

\noindent
What changes if the same time pattern is used three times, or any specified number of times?
Take a pattern of $P\geq1$ successive time slices with real masses and real oriented link coefficients, repeat it $R\geq1$ times, and set $\nt=RP$ even, with $P,R$ integers.
Only the link closing the full time circle carries the antiperiodic boundary sign.
A field can acquire a phase $\lambda$ when translated by one pattern, so on its antiperiodic extension it obeys $v_{j+P,x}=\lambda v_{j,x}$ for $0\leq j<P$ and $0\leq x<N_1$ in both spin components.
After $R$ such translations, it has gone around the whole circle and must satisfy $\lambda^R=-1$.
Thus, even and odd numbers of repetitions allow different phases on one copy.
\\

\noindent
Write $\mathcal D_P(\lambda)$ for the matrix on one copy with this phase on its closing forward link and inverse phase on a backward link, using the chosen hopping direction.
For $k=0,\ldots,R-1$, the allowed phases are $\lambda_k=\exp[\iu(2k+1)\pi/R]$.
Across the copies indexed by $c=0,\ldots,R-1$, the $R$ patterns $\lambda_k^c/\sqrt R$ are orthonormal by the same finite geometric sum as in Eq.~\eqref{eq:orthogonal}.
They span the copy index, and the repeated coefficients preserve each such pattern, so the full determinant is the product of the one-copy determinants over these phases.
Reality of the original coefficients pairs the factors at $\lambda_k$ and $\overline{\lambda_k}$ by complex conjugation.
Writing $\lfloor R/2\rfloor$ for the greatest integer at most $R/2$, one obtains
\begin{align}
\det\mathcal D_{RP}
&=H_R\prod_{k=0}^{\lfloor R/2\rfloor-1}
|\det\mathcal D_P(\lambda_k)|^2,\nonumber\\
H_R&=\begin{cases}
1,&R\ \text{even},\\
\det\mathcal D_P(-1),&R\ \text{odd}.
\end{cases}
\label{eq:repeatphase}
\end{align}
The empty product is one, so $R=1$ gives the original pattern with its antiperiodic boundary.
For even $R$, all phases have distinct partners, which recovers Eq.~\eqref{eq:halfpositive}.
For odd $R$, the phase $-1$ is its own partner and gives exactly the original one-copy weight, multiplied by nonnegative factors.
A nonzero odd-copy weight therefore has the single-copy sign. At the same time, a zero in any additional phase sector makes the full weight zero.
\\

\noindent
A massless grid shows why an additional phase can matter even when one copy has strictly positive weight.
Take $P=2$, $N_1=12$, forward differences, equal spacings, unit temporal links, and spatial strength $\xi=\tan(\pi/12)$.
The massless zero condition of Eq.~\eqref{eq:chordphase} then selects the time and space angles $(\pi/6,7\pi/6)$ for one spin factor and their negatives for the conjugate factor.
On one copy, the two allowed time angles are $\pi/2$ and $3\pi/2$, so neither zero occurs, and the determinant is positive.
On three copies, the time angle $\pi/6$ is allowed and its phase over two time steps is $\exp(\iu\pi/3)$.
Its conjugate belongs to the other nonreal sector, so the three-copy determinant is zero even though the factor at phase $-1$ stays positive.
\\

\noindent
For the four-site example in Eq.~\eqref{eq:foursign}, the dimensionless masses on the two slices are $0$ and $3$, the unshifted time links are unity, and the spatial hopping strength is $1/2$.
At equal spacings and with forward hopping in both directions, the two allowed spatial momenta are $0$ and $\pi$.
Before the chemical-potential shift, $C_\ell=\gamma_0$ on each wave, giving the one-step matrices
\begin{equation}
R_\ell(0)=\id-\widehat m_\ell\gamma_0,\qquad
R_\ell(\pi)=\id-\widehat m_\ell\gamma_0+\gamma_0\gamma_1,
\qquad \ell=0,1 .
\label{eq:foursteps}
\end{equation}
Using Eq.~\eqref{eq:weakgamma} in the ordered product $R_1R_0$ gives $\diag(-2,4)$ on the constant spatial wave and $\bigl(\begin{smallmatrix}-3&-1\\-5&3\end{smallmatrix}\bigr)$ on the alternating wave.
Adding $z\id$ and taking these two determinants gives $(z-2)(z+4)$ and $(z-3)(z+3)-5=z^2-14$, respectively.
With $z=\exp(-2a_0\delta\mu)$ and unit unshifted prefactor, their product gives Eq.~\eqref{eq:foursign}.
\\

\noindent
This two-slice product can now be used for any number of repetitions at the original spacing.
Repeat these two time slices $R\geq1$ times at the same $a_0$ and the same shift $\delta\mu$, with integer $R$ and $z=\exp(-2a_0\delta\mu)>0$ now denoting the factor for one copy.
The zero-shift return matrix for the full circle is the $R$th power of the two-slice return matrix, since the same two steps are multiplied $R$ times.
Its one-copy eigenvalues are $-2$, $4$, $-\sqrt{14}$, and $\sqrt{14}$ from Eq.~\eqref{eq:foursteps}, and the shifted winding factor for the entire circle is $z^R$.
Eq.~\eqref{eq:returnshift} therefore yields
\begin{equation}
\det\mathcal D_{2R}(\delta\mu)=
\begin{cases}
(z^R-2^R)(z^R+4^R)(z^{2R}-14^R),& R\ \text{odd},\\[2pt]
(z^R+2^R)(z^R+4^R)(z^R+14^{R/2})^2,& R\ \text{even}.
\end{cases}
\label{eq:repeatwindow}
\end{equation}
For every even $R$, all the factors are strictly positive.
For every odd $R$, $z^R$ increases with $z>0$, so the two zeros remain at $z=2$ and $z=\sqrt{14}$, with negative weight between them.
Thus, one, three, or five copies have the very same interval in physical chemical potential, even though their determinant magnitudes differ.
\\

\noindent
The positive cosine mass on the forward $12\times12$ grid of Appendix~\ref{sec:positivemod} gives a second example in which an odd number of copies preserves a one-copy sign boundary.
Keep the spacing, the temporal link $h$, and the twelve spatial sites fixed, and repeat the twelve time slices a fixed integer $R\geq1$ times.
At zero mass, a one-copy sector with phase $\lambda$ has time waves satisfying $\exp(12\iu q_0)=\lambda$.
The two circle intersections of Eq.~\eqref{eq:twelvewaves} exhaust the zeros of $z(q)$ even for continuously varying time momentum, and the other spin factor has its zeros at the opposite momenta.
All four have $\exp(12\iu q_0)=-1$, since $12q_0$ equals $\pm\pi$ or $\pm5\pi$.
Thus, every sector in the product of squared magnitudes in Eq.~\eqref{eq:repeatphase} is invertible at zero mass.
\\

\noindent
For each fixed $R$, those finitely many determinants vary continuously with the site masses and stay nonzero in a neighborhood of zero mass.
With an even number of copies, the full determinant is strictly positive in that neighborhood and is nonnegative at all amplitudes.
With an odd number, the one-copy sector at $\lambda=-1$ is present, so every sufficiently small positive mass profile of Eq.~\eqref{eq:positivemod} has the same determinant sign as on one copy, including zeros.
In particular, its local sign boundary in $\delta$ is the same curve as in Eq.~\eqref{eq:modedge} for each fixed odd $R$.
Adding copies increases the physical circumference to $12Ra$ at fixed spacing, and the neighborhood in this argument can depend on $R$.

\subsection{Refinement for Smooth Positive Mass}\label{app:refinement}
\noindent
For the smooth positive mass in Eq.~\eqref{eq:coarseprofile}, use a square of side $L$, spatial hopping strength $\xi=1/2$, forward differences, and $\mu=\ln(2)/L$.
At $N_t=N_1=2$, the time link is $h=1/\sqrt2$, the dimensionless site masses on the two slices are $u_0=1$ and $u_1=4$, and the spatial difference is $b(q)=[\exp(\iu q)-1]/2$ for $q=0,\pi$.
For each spatial wave, define the two-by-two spin matrix $R_u(q)=\id-u\gamma_0-b(q)\gamma_0\gamma_1$ for a dimensionless site mass $u$.
Multiplying each of the two time rows in spin-block form by $\gamma_0$ preserves the determinant because $(\det\gamma_0)^2=1$.
The two diagonal blocks become $-R_{u_0}$ and $-R_{u_1}$, while the two hopping blocks are $h\id$ and $-h\id$ because the last time hop crosses the boundary.
\\

\noindent
Swap the two groups of spin columns, an even permutation, and use the resulting first block $h\id$ to eliminate the lower left block.
The last diagonal block is $-h\id-R_{u_1}R_{u_0}/h$, so multiplying the two diagonal determinants gives
\begin{equation}
\det\mathcal D(q)=\det\!\left(z\id+R_{u_1}(q)R_{u_0}(q)\right),\qquad
R_u(q)=\begin{pmatrix}1-u&-b(q)\\ b(q)&1+u\end{pmatrix},\qquad z=h^2 .
\label{eq:twoedgereturn}
\end{equation}
For a two-by-two matrix $V$, the polynomial $\det(z\id+V)$ equals $z^2+z\operatorname{tr}V+\det V$.
Here, putting $y=b(q)^2$ gives $\operatorname{tr}(R_{u_1}R_{u_0})=2(1+u_0u_1-y)$ and $\det R_u=1-u^2+y$.
For $u_0=1$, $u_1=4$, and $z=1/2$, substitution yields
\begin{equation}
\det\mathcal D(q)=y^2-16y+\frac{21}{4},\qquad
y=\tfrac14[\exp(\iu q)-1]^2 .
\label{eq:coarsespatial}
\end{equation}
The constant spatial wave has $y=0$ and determinant $21/4$, while the alternating wave has $y=1$ and determinant $-39/4$.
Their product gives the exact one-flavor weight $-819/16$ on four sites.
\\

\noindent
Changing the spatial length and refining the grid give two different ways to use this calculation.
At the same coarse spacings and with two time slices, take any $N_1\geq2$ spatial sites, so the spatial length is now $N_1 L/2$.
The roots $y=(16\pm\sqrt{235})/2$ of Eq.~\eqref{eq:coarsespatial} are real, while $\operatorname{Im}y=(\cos q-1)\sin q/2$ is nonzero for every allowed $q$ other than $0$ or $\pi$ modulo $2\pi$.
Every conjugate pair therefore has a strictly positive product, so this coarse pattern gives positive weight for every odd $N_1$ and negative weight for every even $N_1$.
To refine the original physical square, take $\nt=N_1=N$ even and $a_0=a_1=L/N$ with the same $m(t)$ and $\mu$.
Then $u_{\max}=8/N$ and the two possible values of $h_{\epsilon_0}$ are $2^{1/N}$ and $2^{-1/N}$.
At $N=22$, $8/N<\sqrt2-2^{1/N}$, and increasing $N$ decreases the left side and increases the right side.
Eq.~\eqref{eq:spacefine} therefore guarantees nonnegative weight for every even $N\geq22$ in either time or space orientation.
\\

\noindent
The time return matrix also shows that the sign need not change monotonically as the spacing decreases.
Keep the positive mass and real chemical potential of Eq.~\eqref{eq:coarseprofile} on the same physical square, with forward differences and $N=\nt=N_1$ even.
On a wave of spatial momentum $q=2\pi k/N$ with $0\leq k<N$, set $b(q)=[\exp(\iu q)-1]/2$ and use the two-by-two matrix $R_u(q)$ of Eq.~\eqref{eq:twoedgereturn} for each dimensionless mass $u_j=[5-3\cos(2\pi j/N)]/N$, $0\leq j<N$.
To apply Eq.~\eqref{eq:returnshift}, start with temporal links of unit weight and shift the chemical potential by $\ln(2)/L$, which makes the winding weight $z=1/2$ at every size.
Starting from $V_0=\id$, compute $V_{j+1}=R_{u_j}(q)V_j$ for $j=0,\ldots,N-1$.
The determinant $d_N(q)$ on this spatial wave is then
\begin{equation}
d_N(q)=\tfrac14+\tfrac12\operatorname{tr}V_N
+\prod_{j=0}^{N-1}\big[1-u_j^2+b(q)^2\big] .
\label{eq:coarserecur}
\end{equation}
The three terms are $z^2$, $z\operatorname{tr}V_N$, and $\det V_N$, respectively, so only two spin components are propagated at each step.
\\

\noindent
For $N=4$, the mass list is $(1/2,5/4,2,5/4)$.
Eq.~\eqref{eq:coarserecur} gives $d_4(0)=11175/1024$, $d_4(\pi)=1161/512$, and $\operatorname{Im}d_4(\pi/2)=7193/2048$.
Both real-wave factors are positive, and the remaining two waves have a nonzero squared magnitude in Eq.~\eqref{eq:spacepair}, so the four-by-four grid has positive weight.
For $N=6$, the mass list becomes $(1/3,7/12,13/12,4/3,13/12,7/12)$, and the two remaining representatives are $q=\pi/3,2\pi/3$.
At those two angles, $b(q)^2$ is $(-1-\iu\sqrt3)/8$ and $(3-3\iu\sqrt3)/8$, respectively.
With these values, $b(0)=0$, and $b(\pi)=-1$, the four factors satisfy
\begin{align}
17&<d_6(0)<18, & -6&<d_6(\pi)<-5,\nonumber\\
9&<\operatorname{Im} d_6(\pi/3)<10, &
17&<\operatorname{Im} d_6(2\pi/3)<18 .
\label{eq:coarsesigns}
\end{align}
The two nonreal pairs again contribute positive factors, but the alternating wave now makes the full weight negative.
Thus, the same smooth physical mass gives negative, positive, and negative weights in succession on the $2\times2$, $4\times4$, and $6\times6$ grids.
\\

\noindent
To cover backward hopping, write $d_{N,z}(q)=\det(z\id+V_N(q))$ and replace $1/4$ and $1/2$ in Eq.~\eqref{eq:coarserecur} by $z^2$ and $z$, respectively.
With backward time hopping, $z=2$ and the circuit runs in reverse.
At unit temporal link, each backward step equals $\gamma_1 R_u(q)\gamma_1$ because conjugation by $\gamma_1$ reverses the signs of $\gamma_0$ and $\gamma_0\gamma_1$.
For this cosine mass, $u_{N-j}=u_j$ for $1\leq j<N$, so reversing the circuit starting at $j=0$ visits the same sequence of masses.
The conjugations therefore leave the trace and determinant of the return matrix fixed.
For fixed $u$, changing the sign of $b$ in the step matrix conjugates it by $\gamma_0$, as Eq.~\eqref{eq:twoedgereturn} shows.
Reversing the spatial direction replaces $b(q)$ by $-\overline{b(q)}$, so it complex conjugates each wave determinant and preserves the full weight.
At $N=2$, the two backward-time factors are $24$ and $6$, and at $N=4$, both real factors are positive and $18<\operatorname{Im}d_{4,2}(\pi/2)<19$ for forward space.
At $N=6$, the same recurrence gives $71<d_{6,2}(0)<72$, $-23<d_{6,2}(\pi)<-22$, and imaginary parts in $(38,39)$ and $(70,71)$ at $\pi/3$ and $2\pi/3$, respectively.
Thus, backward time hopping gives positive weight on the first two grids and negative weight on the third.
\\

\noindent
It remains to decide whether a negative sign can return on a finer grid.
For every even $N\geq8$, the largest site mass in lattice units is $8/N\leq1$, so the constant spatial wave has strictly positive determinant.
For the alternating wave, we can take $b=-1$ and evaluate $\det V_N$ and $\operatorname{tr}V_N$ just once for both temporal orientations.
Indeed, $\det V_N-2|\operatorname{tr}V_N|>0$ suffices for $d_{N,z}(\pi)=z^2+z\operatorname{tr}V_N+\det V_N>0$ for both $z=1/2$ and $z=2$.
For $N=8,10,12,14$, respectively, lower bounds for $\det V_N-2|\operatorname{tr}V_N|$ are $10,50,700,2700$.
These four small calculations require only real two-by-two matrices, and the following recurrence gives the inputs and the products explicitly.
\\

\noindent
Put $c=2\cos(2\pi/N)$ and $c_j=2\cos(2\pi j/N)$, so $c_0=2$, $c_1=c$, and $c_{j+1}=c c_j-c_{j-1}$ for $1\leq j<N-1$ by the cosine addition formula.
With $u_j=(5-3c_j/2)/N$ and $0\leq j<N$, start with $V_0=\id$ and compute
\begin{equation}
V_{j+1}=\begin{pmatrix}1-u_j&1\\-1&1+u_j\end{pmatrix}V_j,
\qquad \det V_N=\prod_{j=0}^{N-1}(2-u_j^2).
\label{eq:coarsecert}
\end{equation}
For the four sizes in increasing order, $c$ lies in $[1.4,1.5]$, $[1.6,1.7]$, $[1.7,1.8]$, and $[1.8,1.9]$, respectively.
These enclosures follow, for example, by bounding $\cos x$ between its Taylor polynomials through powers six and four at $x=2\pi/N$.
Use the cosine recurrence only up to $j=\lfloor N/4\rfloor$, setting $c_{N/4}=0$ when $N$ is divisible by four.
The remaining values follow from $c_{N/2-j}=-c_j$ for $0\leq j\leq N/2$ and $c_{N-j}=c_j$ for $1\leq j<N$.
At each step, add interval endpoints in order and take the smallest and largest of the four endpoint products when multiplying intervals.
Using the lower endpoint of $\det V_N$ and the larger absolute endpoint of $\operatorname{tr}V_N$ in the preceding difference gives the stated lower bounds.
\\

\noindent
For all even $N\geq16$, a single inequality replaces the finite calculation.
At $b=-1$, the eigenvalues of $R_u^{\mathsf T}R_u$ are $(\sqrt2+u)^2$ and $(\sqrt2-u)^2$, as follows from their sum $4+2u^2$ and product $(2-u^2)^2$.
Here, $2/N\leq u_j\leq8/N$ and the average of the $u_j$ is $5/N$, since the cosine sums to zero over a period.
Each step stretches every vector by a factor of at least $\sqrt2-u_j$, so multiplying these lower bounds gives the first inequality in
\begin{equation}
\sigma_{\min}(V_N)\ \geq\ \prod_{j=0}^{N-1}(\sqrt2-u_j)
\ \geq\ \big[(\sqrt2-2/N)(\sqrt2-8/N)\big]^{N/2}>2 .
\label{eq:coarselarge}
\end{equation}
For the second inequality, $\ln(\sqrt2-u)$ is concave in $u<\sqrt2$, so it lies above the straight line joining its values at $2/N$ and $8/N$.
The mean mass is the midpoint of these endpoints, so averaging that line gives the arithmetic mean of the two endpoint logarithms.
The quantity in square brackets exceeds one at $N=16$, its eighth power exceeds two, and both factors and the exponent increase with $N$.
\\

\noindent
At zero winding factor, $\det V_N>0$ because each factor $2-u_j^2$ is positive in this range of sizes.
As $z$ increases from zero to two, Eq.~\eqref{eq:coarselarge} prevents $V_N+z\id$ from acquiring a zero eigenvalue, so its real determinant stays positive.
Together with the four finite bounds and the conjugate products in Eq.~\eqref{eq:spacepair}, this proves nonnegative weight on every even square grid from $8\times8$ onward in all four hopping orientations.
For this fixed mass and chemical potential, the negative sizes are therefore exactly $N=2,6$ with forward time hopping and $N=6$ with backward time hopping, for either choice of spatial direction.

\subsection{Sign from Magnitudes on One Time Chain}\label{app:chainmagnitudes}
\noindent
For the even time chain of Sec.~\ref{sec:windrecover}, vary the positive winding weight $w$ at fixed real masses.
The spin factors give the monic quadratic $D(w)=(w+P_-)(w+P_+)=w^2+s_1w+s_0$ in Eq.~\eqref{eq:monicchain}.
Knowing only its magnitude at one $w$ leaves the sign ambiguous, but all test points share the same two coefficients.
\\

\noindent
Four exact magnitudes $|D(w_i)|$ at distinct positive $w_i$, $i=1,\ldots,4$, determine the signed weight at every real chemical potential on this same chain.
To see how, subtract the known leading term $w_i^4$ from the square of each magnitude.
The remainder has degree at most three, so we look for the polynomial of that degree or lower through the four exact points, a procedure called interpolation.
It is unique because the difference of two candidates would have four distinct zeros and degree at most three.
Expanding the square in Eq.~\eqref{eq:monicchain} gives the coefficients explicitly,
\begin{align}
D(w)^2-w^4&=b_1w^3+b_2w^2+b_3w+b_4,\nonumber\\
b_1&=2s_1,\qquad b_2=s_1^2+2s_0,\qquad
b_3=2s_1s_0,\qquad b_4=s_0^2 .
\label{eq:fourmagnitudes}
\end{align}
The coefficients of $w^3$ and $w^2$ give $s_1=b_1/2$ and $s_0=(b_2-s_1^2)/2$, including when a supplied magnitude is zero.
For the two-site masses $(0,3)$ in lattice units, the magnitudes at $w=1,3,4,5$ are $5,7,16,27$, respectively.
The cubic $4w^3-12w^2-32w+64$ takes the four required values after subtracting the leading term, so the signed weight is $w^2+2w-8$, and its value at $w=1$ is $-5$.
\\

\noindent
Three magnitudes can leave the sign undetermined even when both candidate weights come from this lattice action.
For the two-site mass lists $(-5,1)$ and $(-5,2)$ in lattice units, Eq.~\eqref{eq:monicchain} gives $D_1(w)=w(w-8)$ and $D_2(w)=(w-6)(w-12)$, respectively.
Their difference is $10w-72$, while their sum is $2(w-4)(w-9)$.
Thus, the two weights agree at $w=36/5$ and are opposites at $w=4$ and $w=9$.
All three magnitudes coincide between the two chains, yet at $w=4$ one has $D_1=-16$ and $D_2=16$.
This example proves that four is the smallest number of arbitrary distinct positive winding weights that always suffices when the real site masses are unrestricted.
\\

\noindent
In fact, one can build an ambiguous pair for any three distinct positive test values $w_a,w_b,w_c$.
Consider the two polynomials $(w-w_b)(w-w_c)\pm\eta(w-w_a)$ with a sufficiently small nonzero real $\eta$.
They agree at $w_a$ and give nonzero opposite values at $w_b$ and $w_c$.
Both retain two distinct positive roots because the unperturbed roots are simple and positive and the real coefficients vary continuously.
To realize any such roots $B,C>0$ on two sites, prescribe the dimensionless masses $x,y$ by $x+y=(C-B)/2$ and $xy=-1-(B+C)/2$.
Real masses with this sum and product exist because the discriminant $(x+y)^2-4xy$ is positive.
They give $P_+=(1+x)(1+y)=-B$ and $P_-=(1-x)(1-y)=-C$, so the ambiguity occurs within the stated fermion model for every choice of three test values.
\\

\noindent
An additional condition reduces the required number to three.
If every site mass is nonnegative, then $|1-am_j|\leq 1+am_j$ at every site, so $|P_-|\leq P_+$ and $s_1\geq0$.
If every mass is nonpositive, exchanging $P_-$ and $P_+$ gives the same conclusion.
Whenever $s_1\geq0$, $D'(w)=2w+s_1>0$ for $w>0$, so the signed weight increases strictly with the winding weight.
If two different monic quadratics of this kind have equal magnitudes, their values must be equal or opposite at each supplied point.
Equality occurs at most once because the difference is a nonzero polynomial of degree at most one, and opposite values occur at most once because the sum is strictly increasing.
Three distinct positive points therefore determine the signed quadratic uniquely.
\\

\noindent
One can carry out the three-point reconstruction by assigning signs to the magnitudes at the first two points and calling the resulting trial values $d_1,d_2$.
For each assignment, put $r_i=d_i-w_i^2$ for $i=1,2$ and solve the two linear equations $r_i=s_1w_i+s_0$.
They give $s_1=(r_2-r_1)/(w_2-w_1)$ and $s_0=r_1-s_1w_1$.
Keep the polynomial with $s_1\geq0$ that gives the third prescribed magnitude, which is unique for exact data from this class.
For an example showing why two values can be ambiguous even with strictly positive masses, take the two-site lists $(1/2,7)$ and $(1,3/2)$ in lattice units.
Their weights are $(w-3)(w+12)$ and $w(w+5)$, which both equal $126$ at $w=9$ but give $-14$ and $14$ at $w=2$.
\\

\noindent
Information about the sizes of the masses gives another way to choose the test points.
For known bounds $|am_j|\leq U_j$ at $0\leq j<\nt$, both $|P_-|$ and $|P_+|$ are at most $W_{\rm b}=\prod_{j=0}^{\nt-1}(1+U_j)$.
At any $w>W_{\rm b}$, both factors in Eq.~\eqref{eq:monicchain} are positive, so the magnitude already gives the signed value there.
Two distinct points in that region suffice because subtracting $w^2$ leaves a straight line, whose slope and intercept determine the weight at all other sources.

\subsection{Sign from Magnitudes on Coupled Chains}\label{sec:slicemagnitudes}
\noindent
The reconstruction in Sec.~\ref{sec:windrecover} extends to masses that vary in both time and space on the two-dimensional grid.
Hold the entire background fixed and add the same real shift $\delta\mu$ to every temporal source, as in Eq.~\eqref{eq:returnshift}.
Let $d_{\rm sl}=2N_1$ be the number of field components on a time slice, and write $K=K_{\rm hop}^{(0)}>0$ for the known product of unshifted link factors from that equation.
The signed determinant divided by $K$ is the real monic polynomial $p(z)=\det(z\id+\mathcal T_0)$ of degree $d_{\rm sl}$ in $z=\exp(-\epsilon L\delta\mu)>0$.
The coefficient of its highest power is one, because that term takes the diagonal entry $z$ from every row.
Knowing this coefficient supplies the sign information needed to reconstruct a polynomial from exact magnitudes at different chemical potentials.
Thus, increasing the number of time slices can change its coefficients, while the number of components on a spatial slice fixes the degree.
\\

\noindent
Any $2d_{\rm sl}=4N_1$ exact magnitudes at distinct real shifts suffice to reconstruct the signed determinant at every real shift on this background.
For an explicit construction, denote the corresponding winding factors by $z_i$ and the magnitudes divided by $K$ by $y_i=|p(z_i)|$, with $1\leq i\leq 2d_{\rm sl}$.
Subtracting the monomial $z^{2d_{\rm sl}}$ leaves a polynomial of degree at most $2d_{\rm sl}-1$, which is determined by its values $y_i^2-z_i^{2d_{\rm sl}}$.
In the interpolation formula, the product multiplying the $i$th value is one at $z=z_i$ and zero at every other input point, giving
\begin{equation}
 p(z)^2=z^{2d_{\rm sl}}+
 \sum_{i=1}^{2d_{\rm sl}}\big(y_i^2-z_i^{2d_{\rm sl}}\big)
 \prod_{\substack{1\leq j\leq 2d_{\rm sl}\\ j\ne i}}
 \frac{z-z_j}{z_i-z_j} .
 \label{eq:squareinterpolate}
\end{equation}
The formula returns the same polynomial at all $z$ because a difference of degree at most $2d_{\rm sl}-1$ cannot vanish at $2d_{\rm sl}$ distinct points unless it vanishes identically.
\\

\noindent
To recover the signs, write $p(z)=\sum_{k=0}^{d_{\rm sl}}c_k z^{d_{\rm sl}-k}$ with $c_0=1$ and let $b_\ell$ denote the coefficient of $z^{2d_{\rm sl}-\ell}$ in Eq.~\eqref{eq:squareinterpolate}.
For $1\leq\ell\leq d_{\rm sl}$, multiplication pairs terms whose indices sum to $\ell$, giving $b_\ell=\sum_{k=0}^{\ell}c_kc_{\ell-k}$.
The first and last terms each equal $c_\ell$, so the coefficients are determined successively by
\begin{equation}
 c_\ell=\frac12\left(b_\ell-\sum_{k=1}^{\ell-1}c_kc_{\ell-k}\right),
 \qquad 1\leq\ell\leq d_{\rm sl},\qquad c_0=1 .
 \label{eq:signcoefficients}
\end{equation}
The sum is empty and equals zero when $\ell=1$.
The known positive leading coefficient fixes the sign choice once for the polynomial, so $Kp(z)$ gives the signed weight on both sides of each zero.
The inputs here are exact determinant magnitudes for one fixed background at several source values.
The simulations in Sec.~\ref{sec:measure} instead measure normalized two-point correlations on uniform chains, for which Sec.~\ref{sec:twocorr} gives a separate reconstruction from local data.
\\

\noindent
If an upper bound on the size of the return matrix is available, fewer magnitudes suffice at suitably chosen shifts.
Write $R_\ell^{(0)}$ for the unshifted step matrices in Eq.~\eqref{eq:returnmap} and let $B_{\rm ret}=\prod_{\ell=0}^{\nt-1}\|R_\ell^{(0)}\|_2$, where the operator norm is the largest length of the image of a unit vector.
Successive multiplication gives $\|\mathcal T_0\|_2\leq B_{\rm ret}$, so every eigenvalue $\lambda$ of $\mathcal T_0$ obeys $|\lambda|\leq B_{\rm ret}$.
For $z>B_{\rm ret}$, each real factor $z+\lambda$ is positive and the nonreal eigenvalues occur in conjugate pairs with positive product.
At such points $|p(z)|=p(z)$, and subtracting $z^{d_{\rm sl}}$ leaves a polynomial of degree at most $d_{\rm sl}-1$.
Thus, $d_{\rm sl}=2N_1$ distinct points in this known positive range determine the signed polynomial everywhere, just as two large winding weights suffice on one chain.

\section{Matrix-Function Approximations and Fourier Checks}\label{app:numerics}
\noindent
Sec.~\ref{sec:methods} applies two approximations to the full matrix and to its Schur complement on even sites.
The polynomial calculation below explains when the Krylov basis is large enough to give the exact vector, and the elliptic formulas specify the rational function applied by the shifted solves.
The last calculation compares the exact full and reduced outputs for a common even-site source, before either algorithm introduces a numerical error.

\subsection{Lanczos Projection and Four-Site Example}\label{app:lanczosdetails}
\noindent
Use the Lanczos basis $V_k$ of Sec.~\ref{sec:krylov}, whose first vector is $b/\|b\|_2$ for nonzero $b$, and the projected matrix $H_k=V_k^\dagger A V_k$.
In exact arithmetic, if $p$ is a polynomial of degree at most $k-1$, repeated Lanczos steps give
\begin{equation}
p(A)b=\|b\|_2 V_k p(H_k)e_1 .
\label{eq:kpol}
\end{equation}
Indeed, $A^j b$ belongs to the first $j+1$ basis vectors for $j=0,\ldots,k-1$, and compression with $V_k^\dagger$ represents each preceding multiplication without loss.
Adding the monomials with their polynomial coefficients proves Eq.~\eqref{eq:kpol}.
If $p(x)$ approximates $x^{-1/2}$ on the spectral interval, this identity controls the error of the projected answer because both $A$ and $H_k$ have spectra in that interval.
Indeed, subtracting the common polynomial vector from the full and projected answers and applying the triangle inequality bounds their distance by $2\|b\|_2\max_{\lambda_{\min}\leq x\leq\lambda_{\max}}|x^{-1/2}-p(x)|$.
\\

\noindent
Four sites give an example in which one can follow both Lanczos steps explicitly.
Take $\mh=1/2$, $\muh=0$, and spin $s=1$, and use the unit source $b=e_0$ supported at time site $0$, with $(e_j)_i=\delta_{ij}$ for $i,j=0,\ldots,3$.
Eq.~\eqref{eq:stencil} gives $A_1 e_0=5e_0/4-e_1/2+e_3/2$, where the positive coefficient at site $3$ comes from the antiperiodic closing link.
The first projected matrix is the scalar $e_0^\dagger A_1e_0=5/4$, so the first approximation $2e_0/\sqrt5$ still has support only at the source.
At the second step, the basis also contains the direction $e_3-e_1$, the new part of $A_1e_0$.
\\

\noindent
Why are these two directions enough for the exact inverse square root in this example?
By Eq.~\eqref{eq:bounds}, the four waves have just two distinct eigenvalues $\ell_-=5/4-1/\sqrt2$ and $\ell_+=5/4+1/\sqrt2$, each with multiplicity 2.
The straight line through the two points $(\ell_-,\ell_-^{-1/2})$ and $(\ell_+,\ell_+^{-1/2})$ gives the exact scalar function on this spectrum.
Applying that line to the matrix gives
\begin{equation}
A_1^{-1/2}e_0=\ell_-^{-1/2}e_0+
\frac{\ell_+^{-1/2}-\ell_-^{-1/2}}{\ell_+-\ell_-}
(A_1-\ell_-\id)e_0 .
\label{eq:twostepforce}
\end{equation}
Each of the two eigenspaces contributes a nonzero component of $e_0$, and $A_1e_0$ multiplies those components by the two different eigenvalues.
Their span is therefore exactly the two-dimensional invariant space on which Lanczos computes the matrix function, giving Eq.~\eqref{eq:twostepforce} at the second step in exact arithmetic.

\subsection{Elliptic Coefficients and Normalization}\label{app:ellipticcoeff}
\noindent
For the dimensionless spectral interval $[1,R]$ and order $p=16$ of Eq.~\eqref{eq:rational}, the poles and zeros are obtained from real elliptic functions.
For the parameter $\eta=1-1/R$, define the incomplete and complete elliptic integrals of the first kind by
\begin{equation}
F(\vartheta\mid\eta)=\int_0^\vartheta
\frac{\dd\alpha}{\sqrt{1-\eta\sin^2\alpha}},\qquad
K(\eta)=F(\pi/2\mid\eta).
\label{eq:elliptic}
\end{equation}
For $0\leq u\leq K(\eta)$, the Jacobi elliptic sine $\sn(u\mid\eta)$ is $\sin\vartheta$ at the unique $\vartheta\in[0,\pi/2]$ satisfying $F(\vartheta\mid\eta)=u$.
These definitions fix the elliptic parameter convention in the coefficient formula
\begin{align}
u_l&=\frac{l K(\eta)}{2p},\qquad
t_l=\frac{\sn^2(u_l\mid\eta)}{1-\sn^2(u_l\mid\eta)},
\qquad l=1,\ldots,2p-1,\nonumber\\
\delta_j&=t_{2j-1}\quad (j=1,\ldots,p),\qquad
z_j=t_{2j}\quad(j=1,\ldots,p-1).
\label{eq:poles}
\end{align}
The implementation normalizes $C_p$ on $4096$ logarithmically spaced points of $[1,R]$.
\\

\noindent
To set the overall scale of the rational approximation, let $P_p(x)$ denote the ratio of the two products in Eq.~\eqref{eq:rational} with unit prefactor.
For each integer $l=0,\ldots,4095$, set $x_l=\exp[(l/4095)\ln R]$ and form $G_l=\sqrt{x_l}P_p(x_l)$.
If $G_{\min}$ and $G_{\max}$ are the smallest and largest of these numbers, balancing the two extreme relative errors gives
\begin{equation}
1-C_pG_{\min}=C_pG_{\max}-1,\qquad
C_p=\frac{2}{G_{\min}+G_{\max}} .
\label{eq:scale}
\end{equation}
This choice minimizes the largest relative error on the specified grid.
The Fourier test in Eq.~\eqref{eq:fft} also includes errors from the linear solves used to apply the rational function.

\subsection{Fourier Amplitudes on Even and Odd Sites}\label{app:cellwaves}
\noindent
For an even chain, take the stencil of Eq.~\eqref{eq:stencil} in its two spin sectors and group neighboring sites into pairs.
Write $j=2u$ or $2u+1$, with the cell index $u=0,\ldots,\nt/2-1$.
For $q=q_k$ with $k=0,\ldots,\nt/2-1$, the momenta $q$ and $q+\pi=q_{k+\nt/2}$ give identical phases on the even sites and opposite phases on the odd sites.
This pairing reflects the loss of half the sites and differs from complex conjugation, which sends $q$ to $-q$ in the determinant proof.
\\

\noindent
Choose a wave proportional to $\exp(2\iu q u)$ in each cell and let its even and odd amplitudes be independent.
An even site couples to odd sites in its own cell and the preceding cell, so their relative phases add to $1+\exp(-2\iu q)$.
An odd site couples to even sites in its own cell and the next one, giving the complex conjugate phase sum.
On these amplitudes, Eq.~\eqref{eq:stencil} becomes
\begin{equation}
\mathcal A_s(q)=
\begin{pmatrix}
\kappa_s & \tau_s[1+\exp(-2\iu q)]\\
\tau_s[1+\exp(2\iu q)] & \kappa_s
\end{pmatrix},\qquad s=1,2 .
\label{eq:cellA}
\end{equation}
The cell wave acquires the required minus sign on crossing the circle because $\exp(\iu q\nt)=-1$.
\\

\noindent
The odd diagonal entry of Eq.~\eqref{eq:cellA} is the positive number $\kappa_s$.
Eliminating the odd amplitude gives a scalar Schur eigenvalue, since $|1+\exp(2\iu q)|^2=4\cos^2q$.
Subtracting the squared coupling $4\tau_s^2\cos^2 q$ divided by $\kappa_s$ from the even diagonal entry $\kappa_s$ gives the Schur eigenvalue in Eq.~\eqref{eq:schurspectrum}.
On this cell wave, the reduced diagnostic multiplies its input by $\Lambda_s^{\rm red}(q)^{-1/2}$.
The integer range for $k$ covers every even-site wave exactly once.
\\

\noindent
A unit cell wave supported on even sites is the sum of the two normalized full waves at $q$ and $q+\pi$, each with coefficient $1/\sqrt2$.
On site $2j$, their phases agree, while on site $2j+1$ their phases have opposite signs, for $0\leq j<\nt/2$.
Applying the full inverse square root first multiplies their coefficients by $u_s=\Lambda_s(q)^{-1/2}$ and $v_s=\Lambda_s(q+\pi)^{-1/2}$, respectively.
In units of the normalized cell wave $\exp(2\iu qj)/\sqrt{\nt/2}$ on each set of sites, the resulting even amplitude is $F_s(q)=(u_s+v_s)/2$ and the odd amplitude is $\exp(\iu q)(u_s-v_s)/2$.
Thus, summing the squares of the two output amplitudes gives $(u_s^2+v_s^2)/2$, in agreement with the norm identity in Eq.~\eqref{eq:schurnorm}.
The reduced and even-to-even multipliers consequently obey
\begin{align}
F_s(q)&=\tfrac12(u_s+v_s),
&\Lambda_s^{\rm red}(q)^{-1/2}&=\sqrt{\tfrac12(u_s^2+v_s^2)},\nonumber\\
\Lambda_s^{\rm red}(q)^{-1}-F_s(q)^2&=\tfrac14(u_s-v_s)^2 .
\label{eq:schurdifference}
\end{align}
Equivalently, $\Lambda_s(q)+\Lambda_s(q+\pi)=2\kappa_s$ in Eq.~\eqref{eq:schurspectrum} gives the same reduced multiplier directly.
Even with an input supported only on even sites, the two outputs agree on this mode exactly when $\tau_s\cos q=0$.
For example, with $\nt=4$, $\mh=1/2$, $\muh=0$, and $s=1$, the wave $q=\pi/4$ has $\Lambda_1(q)=5/4-1/\sqrt2$ and $\Lambda_1(q+\pi)=5/4+1/\sqrt2$.
Its reduced multiplier is $\sqrt{20/17}$, strictly larger than the arithmetic mean $F_1(\pi/4)$.
\\

\noindent
The size of the difference between targets can be read directly from two numbers.
For $u_s,v_s>0$ in Eq.~\eqref{eq:schurdifference}, divide the squared reduced multiplier by the squared full even-to-even multiplier and expand $(u_s+v_s)^2$.
This gives the exact ratio
\begin{equation}
\frac{\Lambda_s^{\rm red}(q)^{-1/2}}{F_s(q)}
=\sqrt{1+\left(\frac{u_s-v_s}{u_s+v_s}\right)^2},
\qquad 1\leq\frac{\Lambda_s^{\rm red}(q)^{-1/2}}{F_s(q)}<\sqrt2 .
\label{eq:schurratio}
\end{equation}
At the benchmark values $\mh=1/2$, $\muh=\pi/16$, $\nt=2048$, and $q=\pi/\nt$, the two full spin-$1$ multipliers are approximately $3.10823$ and $0.75659$.
Their arithmetic mean is $1.93241$, and their root mean square is $2.26203$.
For this single input wave, odd-site elimination therefore changes the exact even-site amplitude by about $17.1\%$, before any iterative solver is used.
This is the difference between the two defined vectors, and Tabs.~\ref{tab:full} and \ref{tab:schur} show the time methods separately for each vector.
\\

\noindent
How much of the full output ends up on the odd sites that were eliminated?
For spin $s=1,2$ and a unit wave initially supported on even sites, let $f_{o,s}(q)$ be the squared norm on odd sites divided by the squared norm of the entire output.
The odd amplitude and the total norm in Eq.~\eqref{eq:schurdifference} express this fraction in terms of $u_s$ and $v_s$.
To connect it directly to a measured correlation, set $x=\rho_s\cos q$, where $\rho_s=2\tau_s/\kappa_s$ is determined by the exact data in Eq.~\eqref{eq:corrratio} for even $\nt\geq4$.
Since $u_s^{-2}=\kappa_s(1+x)$ and $v_s^{-2}=\kappa_s(1-x)$, one finds $2u_sv_s/(u_s^2+v_s^2)=\sqrt{1-x^2}$, which gives
\begin{equation}
f_{o,s}(q)=\frac{(u_s-v_s)^2}{2(u_s^2+v_s^2)}
=\frac{1-\sqrt{1-\rho_s^2\cos^2 q}}{2},\qquad
q=q_k,\quad 0\leq k<\nt/2 .
\label{eq:oddoutputshare}
\end{equation}
The fraction measures the part of the output norm that is present in the reduced norm but carried by odd sites in the full vector.
\\

\noindent
The largest fraction at a fixed spin occurs at $|\cos q|=\cos(\pi/\nt)$, since Eq.~\eqref{eq:oddoutputshare} increases with $|\rho_s\cos q|$.
An arbitrary even-site source is a sum of these orthogonal cell waves, so its odd-site fraction is a weighted average of their fractions, with weights equal to their individual full squared output norms.
Thus, the largest single-wave fraction is also the sharp upper bound for every nonzero source in that spin sector.
Since $|\rho_s|\leq1$, at most $[1-\sin(\pi/\nt)]/2$ of the full squared norm can reside on odd sites.
For $\nt=2$, the only representative has $\cos q=0$ and the odd-site fraction is zero for either spin.
For the spin-$1$ benchmark wave just considered, $\rho_1\simeq-0.88813$ and Eq.~\eqref{eq:oddoutputshare} gives $f_{o,1}\simeq0.27020$.
Thus, $27.02\%$ of the squared norm lies on the odd sites, and the ratio of the reduced amplitude to the full even-site amplitude is $1/\sqrt{1-f_{o,1}}\simeq1.17057$.

\end{document}